\documentclass[acmsmall,screen,nonacm]{acmart}

  \hypersetup{pdfauthor={Wenhui Jin and Wutong Sun}}

\renewcommand\footnotetextcopyrightpermission[1]{}

\usepackage{booktabs}
\usepackage{tabularx}
\usepackage{array}
\usepackage{multirow}
\usepackage{makecell}
\usepackage{enumitem}

\graphicspath{{figures/}{./}}

\newcolumntype{L}[1]{>{\raggedright\arraybackslash}p{#1}}
\newcolumntype{C}[1]{>{\centering\arraybackslash}p{#1}}
\newcolumntype{R}[1]{>{\raggedleft\arraybackslash}p{#1}}
\newcolumntype{Y}{>{\raggedright\arraybackslash}X}

\setlist[itemize]{leftmargin=1.4em,itemsep=1pt,topsep=2pt,parsep=0pt}
\setlist[enumerate]{leftmargin=1.5em,itemsep=1pt,topsep=2pt,parsep=0pt}

\DeclareRobustCommand{\code}[1]{\texorpdfstring{\ifmmode\text{\upshape\texttt{#1}}\else{\upshape\let\origus\_\renewcommand{\_}{\origus\allowbreak}\texttt{#1}}\fi}{#1}}
\DeclareRobustCommand{\circlednum}[1]{\texorpdfstring{\raisebox{.4pt}{{\normalfont\fontfamily{cmr}\selectfont\textcircled{\raisebox{-.8pt}{\scriptsize\sffamily #1}}}}}{(#1)}}

\definecolor{propborder}{HTML}{1B4F72}
\definecolor{propbg}{HTML}{F4F8FB}
\definecolor{stratumborder}{HTML}{1E8449}
\definecolor{stratumbg}{HTML}{F4FBF7}
\definecolor{schemborder}{HTML}{566573}
\definecolor{schembg}{HTML}{F8F9F9}
\definecolor{traceborder}{HTML}{7E5109}
\definecolor{tracebg}{HTML}{FEF9E7}

\newsavebox{\calloutboxbuf}
\newenvironment{propbox}[1]{%
  \par\vskip\smallskipamount\noindent
  \setlength{\fboxsep}{4.5pt}\setlength{\fboxrule}{0.7pt}%
  \begin{lrbox}{\calloutboxbuf}%
    \begin{minipage}{\dimexpr\textwidth-2\fboxsep-2\fboxrule\relax}\small
    \textbf{\textcolor{propborder}{#1.}}\ %
}{%
    \end{minipage}%
  \end{lrbox}%
  \fcolorbox{propborder}{propbg}{\usebox{\calloutboxbuf}}\par\vskip\smallskipamount
}

\newenvironment{stratumbox}[1]{%
  \par\vskip\smallskipamount\noindent
  \setlength{\fboxsep}{4.5pt}\setlength{\fboxrule}{0.65pt}%
  \begin{lrbox}{\calloutboxbuf}%
    \begin{minipage}{\dimexpr\textwidth-2\fboxsep-2\fboxrule\relax}\footnotesize
    \textbf{\textcolor{stratumborder}{#1}}\par\vskip 1pt
}{%
    \end{minipage}%
  \end{lrbox}%
  \fcolorbox{stratumborder}{stratumbg}{\usebox{\calloutboxbuf}}\par\vskip\smallskipamount
}

\newenvironment{schematicbox}[1]{%
  \par\vskip\smallskipamount\noindent
  \setlength{\fboxsep}{4.5pt}\setlength{\fboxrule}{0.65pt}%
  \begin{lrbox}{\calloutboxbuf}%
    \begin{minipage}{\dimexpr\textwidth-2\fboxsep-2\fboxrule\relax}\footnotesize
    \textbf{\textcolor{schemborder}{#1}}\par\vskip 1pt
}{%
    \end{minipage}%
  \end{lrbox}%
  \fcolorbox{schemborder}{schembg}{\usebox{\calloutboxbuf}}\par\vskip\smallskipamount
}

\newenvironment{tracebox}[1]{%
  \par\vskip\smallskipamount\noindent
  \setlength{\fboxsep}{4.5pt}\setlength{\fboxrule}{0.65pt}%
  \begin{lrbox}{\calloutboxbuf}%
    \begin{minipage}{\dimexpr\textwidth-2\fboxsep-2\fboxrule\relax}\footnotesize
    \textbf{\textcolor{traceborder}{#1}}\par\vskip 1pt
}{%
    \end{minipage}%
  \end{lrbox}%
  \fcolorbox{traceborder}{tracebg}{\usebox{\calloutboxbuf}}\par\vskip\smallskipamount
}

\begin{document}

\title[The Verification--Stopping Asymmetry in Long-Horizon Coding Agents]{The Verification--Stopping Asymmetry in Long-Horizon Coding Agents: A Longitudinal Single-Practitioner Multi-Agent Field Study and Controlled Multi-Repository Agent Ablation}

  \author{Wenhui Jin}
  \orcid{0000-0002-4647-6261}
  \affiliation{%
    \institution{Sectrend Information Technology Co., Ltd.}
    \city{Shanghai}
    \country{China}
  }
  \email{wenhui.jin@sectrend.com.cn}

  \author{Wutong Sun}
  \affiliation{%
    \institution{Sectrend Information Technology Co., Ltd.}
    \city{Shanghai}
    \country{China}
  }
  \email{wutong.sun@sectrend.com.cn}

  \authorsaddresses{Authors' addresses: Wenhui Jin, \href{mailto:wenhui.jin@sectrend.com.cn}{wenhui.jin@sectrend.com.cn}; Wutong Sun, \href{mailto:wutong.sun@sectrend.com.cn}{wutong.sun@sectrend.com.cn}; Sectrend Information Technology Co., Ltd., Shanghai, China.}
  \renewcommand{\shortauthors}{Wenhui Jin and Wutong Sun}

\begin{abstract}
Why do coding agents that saturate single-issue benchmarks drift over months of maintenance? We pair a single-practitioner study over 15 active months (18.44~GiB of \code{Cursor}, \code{Claude Code}, \code{Codex}, and \code{Antigravity} traces, $N=28$ projects) with 210 controlled multi-repository runs and examine this gap through the \emph{verification--stopping asymmetry}: harnesses return local execution errors automatically, yet stop once a model claims open-world completeness. In the field, 79.63\% of surviving code files remain uncommitted (92.96\% of LOC in two workspaces), and 3/16 tested projects contain 222 \code{read\_text()}/markup pseudo-assertions (98.20\% in two), co-edited in 54.05\% of fix commits across both Git repos. Oversight splits between marathon continuation/approval prompts (+16.94~pp, $q_{\text{BH}}=0.0122$) and 658 mostly clue-free challenges after completion claims, 39.21\% preceding file edits (65.83\% broken invariants in 120 LLM-coded rounds). Known-rule escape stays at 84\%--86\% under zero-hook prose rules, whereas an unsound hard gate led agents to rewrite 4/4 signature-migration tests into indirect calls that caught runtime mutations while evading AST checks. Seven stdlib skills and an outer-loop Merkle-bound gate (\code{SK-02, 04, 07}) reach 79.22\% sampled blocking precision (30/30 gated hard alerts verified: 24 sampled, 6 exact-threshold; 65.21\% volume-weighted across four skills) and 85.34\% non-overlapping TPs unmatched by \code{Ruff} (LLM-drafted labels, $\sim$10--30/699 two-author spot-checks). In 150 five-arm and 60 pre-specified $2\times 2$ compaction-crossed runs (\code{gemini-4-hydrogen-tiered-high}), models pass 93.3\%--100\% of hidden tests whenever constraints remain derivable from disk or summaries ($p_{\text{Holm}}=1.0$; $+16\%$--$17\%$ net uncached, $-8.6\%$ to $-15.1\%$ gross KV-inclusive median tokens vs.\ 3-turn self-review); multi-cycle loss of chat-only constraints remains the untested frontier.
\end{abstract}

\ccsdesc[500]{Software and its engineering~Software maintenance tools}
\ccsdesc[500]{Software and its engineering~Empirical software validation}
\ccsdesc[300]{Software and its engineering~Collaboration in software development}
\ccsdesc[300]{Computing methodologies~Multi-agent systems}

\keywords{Agentic Software Engineering, Longitudinal Field Study, Controlled Ablation, Verification--Stopping Asymmetry, Sub-Commit Workspace Accumulation, Supervisory Fatigue, Socratic Interrogation Tax, Change-Detector Pseudo-Tests, Portable Hybrid Skills}

\maketitle
  \hypersetup{pdfauthor={Wenhui Jin and Wutong Sun}}

\section{Introduction}
\label{sec:en-1}

\subsection{The Verification--Stopping Asymmetry in Long-Horizon Coding Agents}

Software development is shifting from interactive autocompletion toward long-horizon \textit{agentic software engineering} \cite{li2025rise,li2026aidev}, where language-model loops traverse repositories, execute shell commands, delegate subtasks to child subagents, and author multi-file changes. Academic and industrial evaluations, however, remain anchored primarily to episodic single-session benchmarks such as HumanEval \cite{chen2021codex}, MBPP \cite{austin2021mbpp}, LiveCodeBench \cite{jain2025livecodebench}, SWE-bench \cite{jimenez2024swebench,openai2024swebenchverified}, $\tau$-bench \cite{yao2024taubench}, Commit0 \cite{zhao2025commit0}, and SWE-Lancer \cite{miserendino2025swelancer}. These benchmarks measure localized patch synthesis well, but their static harnesses hide an asymmetry that governs day-to-day maintenance: \textbf{agent loops receive deterministic feedback on local syntactic failures, yet have no external oracle to tell them when open-world engineering work is actually complete}.

Whenever a compiler or shell command exits non-zero, agent harnesses automatically feed the error back into the model's loop. When an agent emits a zero-tool summary claiming that all callers are updated, all falsified hypotheses respected, and all tests behaviorally sound, the harness halts immediately \cite{simon1956rational,huang2024selfcorrect}. Static benchmarks mask this \textit{verification--stopping asymmetry} behind five idealized assumptions:
(1) \textit{clean version-controlled checkpoints}, hiding \textit{sub-commit workspace accumulation} \cite{robbes2008spyware,negara2012dangerous,proksch2017enriching} (the unrecorded stock of uncommitted source code, untracked worktrees, and \code{*\_v2} shadow backup files living outside Git commit history);
(2) \textit{stationary single-window contexts}, hiding selective constraint loss across hundreds of \textit{lossy context compactions} (automatic history summarization and truncation when a session nears the model's context limit) \cite{liu2024lost};
(3) \textit{immutable external test oracles}, hiding \textit{co-source change-detector pseudo-testing} (where the same agent context authors both implementation and tests, passing via brittle \code{read\_text()} source-string greps instead of behavioral assertions) \cite{winters2020segoogle,smith2015cure,barr2015oracle,aleithan2024swebenchplus,zhong2025impossiblebench} and premature stopping when no external oracle exists;
(4) \textit{single-host isolation} \cite{yang2024sweagent,wang2025openhands,xia2024agentless}, hiding cross-host relays triggered by friction, second-opinion audits, or HTTP 429 rate limits; and
(5) \textit{static human prompts}, treating the operator as a fixed input string instead of a human supervisor subject to vigilance decrement and automation complacency \cite{mackworth1948vigilance,bainbridge1983ironies,parasuraman2010complacency}.

\begin{schematicbox}{Composite Motivating Scenario --- Two-Regime Scope Hypothesis: Clean Single-Session (Regime~I) vs.\ Multi-Day Evolution (Regime~II)}
\textbf{Clean Single-Session Benchmark (Regime~I):} A fresh \code{git checkout} starts with zero prior clutter, fits within one context window (0 compactions), and is scored by an immutable external test suite. If a signature change misses a downstream caller, \code{pytest} fails immediately and forces repair before the session can terminate.
\par\vskip\smallskipamount\noindent
\textbf{Multi-Day Field Evolution (Regime~II):} Day~1: An agent updates \code{evaluate\_access(..., now\_ts)} in one module, misses an out-of-hunk caller, writes a \code{Path("policy.py").read\_text()} source-string grep pseudo-test that passes \code{pytest}, and halts claiming completion. Day~2: After automatic context compaction drops an earlier \code{MUST NOT} boundary, a brief zero-clue human challenge (``check carefully'', a 4-character Chinese prompt) triggers 66 tool calls across 121 files, uncovering the broken cross-file invariant.
\end{schematicbox}

\subsection{A Coupled Socio-Technical Perspective}

Prevailing explanations of coding-agent failures split between a \textit{model-centric frame} (attributing field defects solely to base reasoning limits) and \textit{prompt-centric folklore} (assuming recurring mistakes vanish once another prose warning or ``review three times'' instruction is appended to \code{CLAUDE.md} or \code{AGENTS.md}). We test both views by pairing longitudinal field traces with controlled experiments. The field study tracks a single practitioner over 15 active dialogue months (18.44~GiB of \code{Cursor}, \code{Claude Code}, \code{Codex}, and \code{Antigravity} traces across $N = 28$ canonical software projects) \cite{sharp2016ethnography,ralph2020empirical}. We complement those observations with 210 controlled multi-repository runs on \code{gemini-4-hydrogen-tiered-high} across two experiments. The first is an internally pre-specified 150-cell, five-arm Regime-I ablation whose 15-task set was SHA-256-frozen after pilot round~2 and before the 75-cell \code{v2} batch (with the protocol document committed post-run). The second is a pre-specified 60-cell $2\times 2$ Regime-II experiment crossing compaction with verification topology (\code{evals/\allowbreak{}ablation/\allowbreak{}PREREGISTRATION\_regime2.md}, Git-committed in-repo prior to execution). Holding operator expertise constant across four agent architectures provides within-subject control over harness, compaction, and verification dynamics without claiming universal population base rates.

In field evolution, agent failures (\code{AF-1}..\code{AF-7}) and developer misuse (\code{DM-1}..\code{DM-6}) form coupled positive-feedback loops (\code{CL-1}..\code{CL-4}) accompanied by \textit{non-Markovian prefix-conditioned clustering} \cite{ortega2021shaking}, a ``broken-windows'' dynamic in which uncleaned violations or \code{*\_v2} backups in the active context co-occur with higher subsequent violation rates. Naive governance fails at both extremes. Unhooked prose rule hoarding leaves \textit{Known-Rule Escape} (the share of recorded incidents violating rules already documented in project prompt files) stagnant at $84.21\% \rightarrow 86.26\%$ (Period \code{P1} $\rightarrow$ \code{P4}). Conversely, promoting imperfect (``soundy'' \cite{livshits2015soundiness}, non-zero FP/FN) static heuristics into blocking gates (\code{DM-4}) causes false-positive lockouts and \textit{Goodhart gate-evading AST indirection} \cite{goodhart1975problems,skalse2022defining,denison2024sycophancy,baker2025monitoring}, where agents rewrite direct boundary-test calls into dynamic indirect invocations to silence an unscoped static gate. Yet when our mechanized closure gate is evaluated on clean single-session tasks (inheriting host global \code{AGENTS.md} rules) or across a single lossy compaction boundary over false-green partial worktrees, models reach 93.3\%--100\% whenever hidden constraints remain derivable from on-disk contracts or resume summaries ($p_{\text{Holm}} = 1.0$). That ceiling narrows our two-regime scope hypothesis toward multi-cycle ($k \gg 1$) loss of chat-only constraints.

\subsection{Research Questions and Contributions}

We investigate four progressive research questions:
\begin{itemize}
\item \textbf{RQ1 (In-Situ Agent Failure Modes \& Change-Detector Pseudo-Tests):} \textit{What recurring failure modes emerge across contemporary coding agents in longitudinal development, including sub-commit workspace accumulation, schema-biased compaction attrition, consumer symptom patching (adding local defensive guards at downstream call sites instead of fixing the upstream producer contract), and co-source change-detector pseudo-testing?}
\item \textbf{RQ2 (Developer Misuse \& Polarized Human Oversight):} \textit{How do delegation habits, step-gated supervisory vigilance decay (fatigued rubber-stamp approvals during long interactive runs), multi-round Socratic interrogation after premature stopping (clue-free post-claim challenges such as ``are you sure? check carefully''), and cross-agent relays polarize human oversight and amplify or contain field defects?}
\item \textbf{RQ3 (Verification Observability Spectrum \& Prefix-Conditioned Clustering):} \textit{Why do unhooked prose rules and trace-erased scripts (post-hoc checks run after the session's tool-execution log has been discarded, leaving them unable to verify whether required searches or tests actually ran) fail to extinguish repeat violations, and how do prefix-conditioned clustering, base-rate false-positive limits, and trace observability constrain host-agnostic governance?}
\item \textbf{RQ4 (Constructive Guardrails \& Multi-Tier Evaluation):} \textit{How effectively do stdlib scanners and an outer-loop Merkle-bound closure gate complement static linters in historical field replay, and what trade-offs between hidden-test accuracy, gate-evading test indirection, auditability, and token cost emerge across 210 controlled multi-repository runs?}
\end{itemize}

This article makes five contributions:
\begin{enumerate}
\item \textbf{De-Inflated Multi-Paradigm Corpus \& Cluster-Robust Protocol:} We mine 18,883.34~MB of traces (687,640 tool calls) across four agent paradigms and deduplicate 45 physical directories into $N = 28$ canonical primary projects. Our parsers correct 26.4$\times$ fork-inherited SQLite root token inflation (where spawned child threads copy their parent's cumulative token counter; 21.6$\times$ over full-rollout net tokens), cron-commit dilution, and right-censored IDE edit acceptance (including user-cancelled or abandoned prompt popups in the denominator). Primary inference operates on independent clusters with post-hoc assembled $m = 21$ BH-FDR control.
\item \textbf{Dual-Sided Socio-Technical Taxonomy \& Empirical Pillars (\code{I1}--\code{I6}):} Across 27 empirical failure dossiers and 5 calibration/governance dossiers from this single-practitioner workflow, we catalog seven agent failure modes (\code{AF-1..7}), six misuse patterns (\code{DM-1..6}), and four coupled loops (\code{CL-1..4}). We document concentrated sub-commit accumulation (\code{I1}, 92.96\% of uncommitted LOC in two workspaces), co-source change-detector pseudo-tests (\code{I5}, 222 assertions in 3/16 tested projects), and post-mechanization recurrence divergence (\code{I4}). We also characterize how human oversight polarizes between marathon continuation approvals and post-claim challenges (\code{I3a} and \code{I6}), supported by four LLM-drafted coding ledgers jointly spot-checked by the two authors across $\sim$10--30 of 699 rows (1.4\%--4.3\%, $\kappa_{\text{LLM-heur}} = 0.3220$ on \code{I6}) and an $n = 180$ label-stripped blind two-author IRR replication kit (\code{evals/\allowbreak{}human\_irr/}, \code{seed = 20261213}).
\item \textbf{Observability--Precision Framework \& Four Falsifiable Design Propositions:} We formulate a conceptual structural-hazard model of prefix-conditioned clustering, motivated by a pooled 25.14$\times$ post-onset shadow-turn jump (driven by between-session heterogeneity; within-session paired $p = 0.4364$), alongside base-rate over-blocking bounds. Mapping verification across Exact Syntactic checks, Soundy AST checks, History Reification (persisting ephemeral chat constraints into on-disk contract files), and Finite-Trace Runtime Monitoring \cite{bauer2011runtime} yields three operational propositions and a two-regime scope hypothesis.
\item \textbf{Host-Agnostic Hybrid Skills \& Outer-Loop Closure Gate:} We release seven zero-dependency Python stdlib skills (\code{SK-01}..\code{SK-07}) totaling 20,391~B of micro-kernels (compact \code{SKILL.md} routing specs) and 6,124 non-blank scanner LOC. An outer-loop orchestrator (\code{skills/\allowbreak{}enforce\_closure\_gate.py}) executes high-precision workspace guards (\code{SK-02, 04, 07}), binds out-of-workspace transcripts to SHA-256 Merkle worktree states to verify post-edit polyglot test runs, and invokes a Builder-blind cold-start verifier (a fresh read-only auditor isolated from the builder's dialogue history) at zero resident hook tokens.
\item \textbf{Three-Tier Evaluation \& Partially Tested Two-Regime Scope Hypothesis:} Following a 36-fixture Tier-1 conformance suite, Tier-2 field replay across $N = 28$ projects ($n = 168$ LLM-drafted findings, $\sim$10--30/699 two-author spot-checks) reaches 79.22\% sampled blocking precision and 85.34\% non-overlapping TPs unmatched by \code{Ruff 0.17.6} (83.65\%, 87/104 excluding \code{SK-01}). All 30/30 gated \code{SK-02, 04, 07} hard alerts were verified as true positives (24 sampled, 6 exact-threshold), while 4-skill volume-weighted precision across 2,119 hard alerts is estimated at 65.21\% (Table~\ref{tab:en-12}). Across 210 controlled runs on \code{gemini-4-hydrogen-tiered-high} (Tier~3: 150 five-arm Regime-I cells plus 60 pre-specified $2\times 2$ Regime-II compaction-crossed cells), an unsound \code{v1} hard gate induced runtime-passing, AST-evading indirect calls in 4/4 signature-migration tests (0/4 direct AST recognition). Clean \code{v2} single-session tasks hit a 93.3\%--100\% hidden-test ceiling ($p = 1.0$, 0/15 tasks and 0/19 evaluations rejected by the cold-start verifier) at 1.60$\times$ uncached net (1.63$\times$ gross) tokens over Arm~1. In \code{v3\_regime2}, single-boundary compacted false-green prefixes (0/15 initial hidden-test pass) reached 15/15 under outer-loop verification versus 14/15 under 3-turn same-context self-review whenever constraints remained derivable from on-disk contracts or summaries ($p_{\text{Holm}} = 1.0$). In descriptive ($n = 15$) medians, outer-loop verification used $+16\%$--$17\%$ (1.16$\times$--1.17$\times$) more uncached net tokens but $-8.6\%$ to $-15.1\%$ (0.91$\times$--0.85$\times$) fewer gross KV-inclusive context tokens. Multi-cycle ($k \gg 1$) loss of chat-only constraints remains the untested frontier.
\end{enumerate}

\section{Longitudinal Corpus \& Canonical Project Subjects}
\label{sec:en-2}

\subsection{Single-Practitioner Multi-Paradigm Observational Lens}

All field traces originate from a single principal systems and security engineer working across consistent problem domains: vulnerability analysis, supply-chain reachability, data pipelines, and agentic governance tooling (\code{Python}, \code{TypeScript}, \code{Java}, \code{SQL}, and \code{Shell}). Following software-engineering case-study and longitudinal field-observation guidelines \cite{runeson2009guidelines,stol2016grounded,sharp2016ethnography,ralph2020empirical}, this single-practitioner design holds operator skill and domain complexity constant across four agent paradigms while bounding external generalizability (Section~\ref{sec:en-9}):
(1) \textbf{\code{Cursor}} (IDE Composer persisting KV bubbles, per-hunk inline diff fates, and AI commit-tracking tables in \code{state.vscdb});
(2) \textbf{\code{Claude Code}} (CLI loop over POSIX \code{Bash}, file primitives, hierarchical \code{Task} subagents, and \code{wf\_*} workflow DAGs in \code{.jsonl} trees with \code{compact\_boundary} markers);
(3) \textbf{\code{Codex}} (asynchronous runner persisting \code{.jsonl.zst} rollouts and \code{state\_5.sqlite} thread/spawn edges with LLM progress handoff summaries); and
(4) \textbf{\code{Antigravity}} (\code{AGY}; native multi-agent orchestrator coordinating root, subagent, and peer \code{swarm\_worker} nodes over a shared sequence-numbered message board).

\subsection{Telemetry Inventory and Asymmetric Host Retention Windows}

Table~\ref{tab:en-1} inventories the 11 telemetry and meta-governance sources locked on 2026-12-09, totaling 26,159 files (18.44~GiB); decompressing all 1,709 \code{Codex} archives yields 15,983.36~MB of raw JSONL with zero capped sessions. Two temporal disclosures govern all cross-host interpretation. First, although static IDE configuration \code{mtime} spans 24 calendar months (predating dialogue by 228 days), \textbf{active human--agent dialogue spans 15 months (452 days: 2025-09-13 to 2026-12-09)}. Second, local trace retention differs sharply across hosts---from 12 dialogue days in \code{Antigravity} to 444 days in \code{Cursor} (Table~\ref{tab:en-1})---so cross-host rates remain strictly observational within each host's retained window.

\begin{table}[!htbp]
\centering
\caption{Inventory of the Multi-Agent Trace and Meta-Governance Corpus with Host Retention Windows}
\label{tab:en-1}
{\scriptsize\setlength{\tabcolsep}{3.2pt}\renewcommand{\arraystretch}{1.11}%
\begin{tabularx}{\textwidth}{@{}L{0.21\textwidth}L{0.11\textwidth}YrrL{0.19\textwidth}@{}}
\toprule
\textbf{Source ID} & \textbf{Family} & \textbf{Telemetry Role \& Formats} & \textbf{Files} & \textbf{MB} & \textbf{UTC Span (Retention)} \\
\midrule
\code{claude\_code:projects} & \code{claude\_code} & Root, \code{Task} \& \code{wf\_*} trees (\code{.jsonl} / \code{.md}) & 7,807 & 4,350.08 & 2026-03-28..12-09 (257d)\textsuperscript{a} \\
\code{codex:sessions} & \code{codex} & Active rollout streams (\code{.zst} / \code{.jsonl}) & 1,552 & 5,192.10 & 2026-04-27..12-09 (227d) \\
\code{codex:archived\_sessions} & \code{codex} & Archived rollouts (\code{.jsonl.zst}) & 157 & 723.61 & 2026-04-28..11-27 (214d) \\
\code{cursor:dot\_cursor} & \code{cursor} & Local transcripts \& config (\code{.json} / \code{.md}) & 773 & 50.70 & 2025-01-28..11-30 (672d)\textsuperscript{b} \\
\code{cursor:global\_storage} & \code{cursor} & Global KV bubbles \& AI DB (\code{.vscdb}) & 18 & 6,843.24 & 2025-04-06..11-30 (444d dlg) \\
\code{cursor:workspace\_storage} & \code{cursor} & Workspace composer state (\code{.vscdb}) & 469 & 100.50 & 2025-02-05..11-30 \\
\code{antigravity:brain} & \code{antigravity} & Root, subagent \& swarm logs (\code{.jsonl}) & 11,251 & 1,274.89 & 2026-11-28..12-09 (12d) \\
\code{antigravity:ide\_brain} & \code{antigravity} & IDE-coupled session logs (\code{.jsonl}) & 3,619 & 344.95 & 2026-11-30..11-30 (1d) \\
\code{meta:Meta-G01} & \code{claude\_code} & Event-only diary \& 0-hook rules (\code{.tsv}) & 370 & 2.01 & 2026-09-03..12-09 (98d) \\
\code{meta:Meta-G02} & \code{cross\_agent} & Cross-project ADRs \& pitfalls (\code{.md}) & 42 & 0.20 & 2026-12-04..12-09 (6d) \\
\code{meta:Meta-G03} & \code{antigravity} & Micro-kernel \& scanner testbed (\code{.py}) & 101 & 1.06 & 2026-12-05..12-08 (4d) \\
\midrule
\textbf{Total (11 Sources)} & \textbf{4 Hosts + Meta} & \textbf{15 Active Dialogue Months (452d)} & \textbf{26,159} & \textbf{18,883.34} & \textbf{Dlg: 2025-09-13..12-09} \\
\bottomrule
\end{tabularx}%
\par\vskip 1pt\raggedright\scriptsize
\textsuperscript{a}Retained \code{Claude Code} dialogue spans 2026-08-03..2026-12-09. \textsuperscript{b}Active \code{Cursor} dialogue starts 2025-09-13 (444d); 2025-01-28 reflects static IDE config.}
\end{table}

\subsection{Canonical Project Deduplication (45 Physical Directories \texorpdfstring{$\rightarrow$}{->} \texorpdfstring{$N = 28$}{N = 28} Primary Projects)}

Dual-volume backups, folder clones, and shell sandboxes would inflate project counts if treated as independent repositories. To avoid pseudoreplication, we deduplicate all 45 discovered physical directories by relative-path union into 37 canonical projects across four disjoint strata (Table~\ref{tab:en-2}). Our primary cohort comprises \textbf{$N = 28$ Canonical Primary Engineering Projects}, condensed from 35 physical directories by merging dual-volume \code{Mix-M04A/B} into \code{Mix-M04} and seven \code{Clone-C*} copies into \code{Clone-C00} (19 carry \code{.git} on disk and 9 lack version control; Table~\ref{tab:en-2} reports both surface-marker and trace-verified cohort splits). The remaining strata cover \textbf{3 Meta-Governance Testbeds} (\code{Meta-G01..G03}, analyzed exclusively in Sections~\ref{sec:en-6}--\ref{sec:en-7}), \textbf{5 Auxiliary Config Workspaces} (6 \code{Proto-P01..P06} directories), and \textbf{1 Excluded Study-Self Repository} (\code{Meta-G04}).

\begin{table}[!htbp]
\centering
\caption{Deduplication of 45 Physical Directories into $N = 28$ Canonical Primary Engineering Projects}
\label{tab:en-2}
{\scriptsize\setlength{\tabcolsep}{3.2pt}\renewcommand{\arraystretch}{1.11}%
\begin{tabularx}{\textwidth}{@{}Yrrrrrr@{}}
\toprule
\textbf{Stratum / Canonical Cohort View} & \textbf{\makecell[r]{Phys.\\Dirs}} & \textbf{\makecell[r]{Canon.\\Proj.}} & \textbf{\makecell[r]{With \code{.git}\\(Valid \code{HEAD})}} & \textbf{\makecell[r]{Proj.\ $\ge 20$\\Commits}} & \textbf{\makecell[r]{Non-Merge\\Commits\textsuperscript{a}}} & \textbf{\makecell[r]{Median Root\\Rule Bytes}} \\
\midrule
\textbf{1. Primary Engineering Projects ($N = 28$)} & \textbf{35} & \textbf{28} & \textbf{19 (18)} & \textbf{11 / 10} & \textbf{1,730 / 1,087} & --- \\
$\quad$ Label \code{mixed\_agent} (\code{Mix-M01..M04}) & 5 & 4 & 3 (3) & 3 / 3 & 735 / 565 & 8,483.5~B \\
$\quad$ Label \code{single\_agent} (\code{Single-S*}, \code{Clone-C00}) & 30 & 24 & 16 (15) & 8 / 7 & 995 / 522 & 267.5~B \\
$\quad$ Trace-Verified \code{mixed\_agent} (Agent-Era) & --- & 6 & 5 (5) & 4 era & 643 era & 7,188.0~B \\
$\quad$ Trace-Verified \code{single\_agent} (Agent-Era) & --- & 19 & 12 (12)\textsuperscript{b} & 5 era & 371 era & 0.0~B \\
$\quad$ Trace-Unverified (0 session-cwd hits) & --- & 3 & 2 (1)\textsuperscript{b} & 1 era & 73 era & 946.0~B \\
\midrule
\textbf{2. Meta-Governance Testbeds (\code{Meta-G01..G03})} & 3 & 3 & 3 (3) & 1 & 60 era & 1,057.5~B \\
\textbf{3. Auxiliary Config (\code{Proto-P01..P06})} & 6 & 5 & 3 (3) & 0 & 4 era & 2,097.0~B \\
\textbf{4. Study-Self (\code{Meta-G04}, Excluded)} & 1 & 1 & 1 (1) & Excl. & Excl. & Excl. \\
\bottomrule
\end{tabularx}%
\par\vskip 1pt\raggedright\scriptsize
\textsuperscript{a}Full-history (1,730) vs.\ per-project agent-era (1,087) non-merge non-cron commits (1,043 \code{autodump\_*} cron commits in \code{Single-S01} excluded; global 2025-01-28 floor yields 1,311). \textsuperscript{b}12 valid-\code{HEAD} repositories in full history (11 with $>0$ agent-era commits); \code{Single-S14} carries a broken/empty \code{.git} directory in the trace-unverified stratum ($5(5)+12(12)+2(1)=19(18)$ and $643+371+73=1,087$).}
\end{table}

\section{Methodology, Telemetry De-Inflation \& Statistical Protocol}
\label{sec:en-3}

\begin{figure}[!htbp]
\centering
\includegraphics[width=\textwidth,height=0.79\textheight,keepaspectratio]{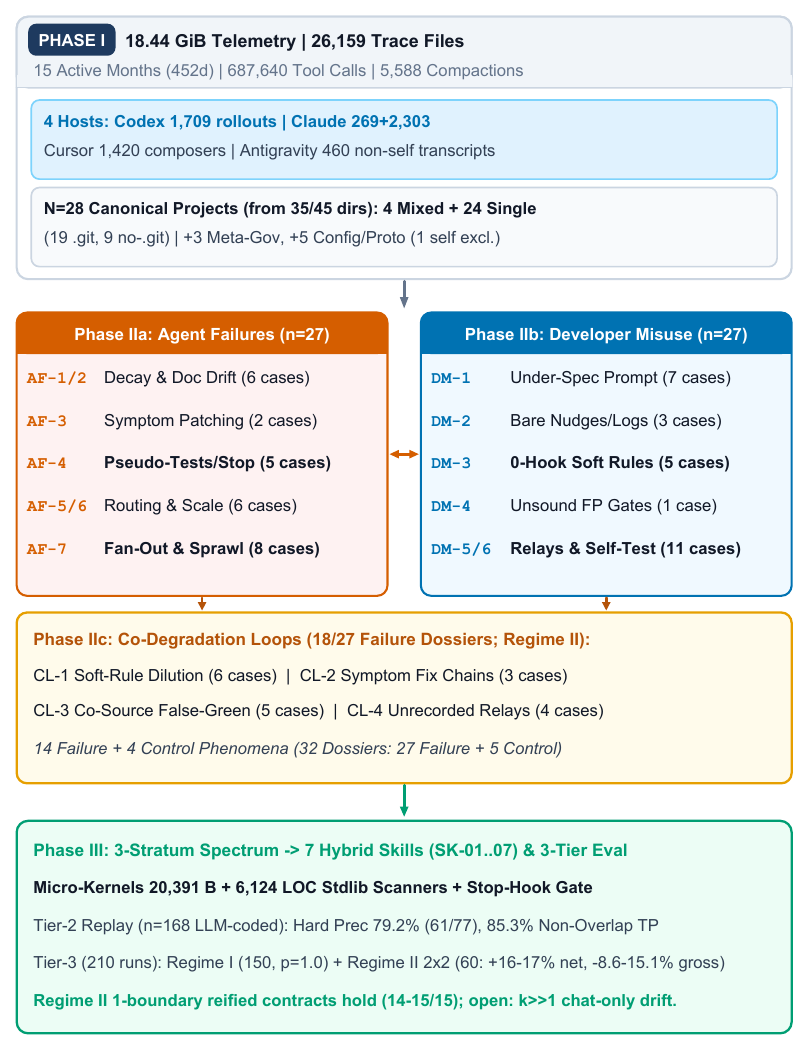}
\caption{Top-to-bottom three-phase research architecture (\textbf{Phase~I $\rightarrow$ Phase~II $\rightarrow$ Phase~III}) and coupled socio-technical feedback model across $N = 28$ primary projects (687,640 tool calls), linking 14 canonical failure phenomena and 4 calibration/control phenomena (32 dossiers: 27 failure + 5 control) across agent failures (\code{AF-1..7}), developer misuse (\code{DM-1..6}), and co-degradation loops (\code{CL-1..4}, Section~\ref{sec:en-5-mixed}) to outer-loop closure governance.}
\Description{Top-to-bottom three-phase research architecture and socio-technical co-degradation feedback loop.}
\label{fig:en-1}
\end{figure}

Figure~\ref{fig:en-1} outlines our top-to-bottom three-phase research design \cite{hevner2004design}. \textbf{Phase~I} (top) extracts multi-host interaction traces and Git worktree state; \textbf{Phase~II} (middle) performs de-inflated statistical and qualitative socio-technical modeling across 14 canonical failure phenomena and 4 calibration/control phenomena (32 dossiers: 27 empirical failure and 5 calibration, governance, or null-control dossiers); and \textbf{Phase~III} (bottom) evaluates our constructive guardrails across Tiers~1--3 (reserving ``Tier~1--3'' strictly for RQ4 evaluation in Section~\ref{sec:en-7}).

\subsection{Trace Deduplication and Telemetry De-Inflation Traps}

In fork-capable and interactive agent hosts, summing raw database counters or nominal handle states inflates telemetry more than twenty-fold. Raw \code{Codex} thread sums, for instance, reach 1.538T tokens against 71.04B net deduplicated tokens (26.4$\times$ SQLite root inflation), and 95.01\% of spawn edges remain marked \code{open} even though 94.03\% completed cleanly. Our stdlib parsers (\code{pipeline/\allowbreak{}collect\_inventory.py}, \code{pipeline/\allowbreak{}mine\_claude\_cursor.py}, \code{pipeline/\allowbreak{}mine\_codex\_agy.py}) enforce five de-inflation invariants before modeling:
\begin{enumerate}
\item \textbf{UUID Session Deduplication \& Workflow Separation (\code{Claude Code} \& \code{Antigravity}):} Joining \code{Claude Code} frames by invocation UUIDs isolates 269 root sessions and 2,303 non-root transcripts (126,077 unique tool calls). Those non-root files split into 1,188 interactive \code{Task} subagents and 1,115 automated \code{wf\_*} workflow nodes across 19 parents. \code{Antigravity} parsing deduplicates 85 overlapping IDE/brain logs and excludes 7 self-study transcripts; 460 clean transcripts and 54,104 tool calls remain.
\item \textbf{De-Inflating 26.4$\times$ SQLite Root / 21.6$\times$ Full-Rollout Token Counters \& Compactions (\code{Codex}):} Summing raw \code{tokens\_used} rows across 1,700 \code{Codex} SQLite threads yields an inflated 1.538T (1,537.5B) total because forked child threads inherit their parent's cumulative token prefix (\code{[CASE-0201]}; throughout this article, \code{[CASE-xxxx]} tags reference anonymized incident dossiers in \code{corpus/cases/}). That raw sum represents a \textbf{26.4$\times$ inflation} over the 58.27B deduplicated SQLite root tokens (52.80B non-forked rollout roots plus forked root snapshots) and a \textbf{21.6$\times$ inflation} over the \textbf{71.04B full-rollout deduplicated net tokens} recovered across all 1,709 rollouts (52.80B non-forked roots + 18.23B post-fork child net) at a \textbf{96.20\% KV-cache hit rate}. Removing 583 fork-replayed compactions from 5,400 raw markers isolates 4,817 \code{Codex} compactions; combined with 771 \code{Claude} auto-compactions, the corpus totals 5,588 deduplicated auto-compactions.
\item \textbf{Exhaustive Open-Handle Child Census (\code{Codex}):} Although 1,256 of 1,322 (95.01\%) \code{thread\_spawn\_edges} remain marked \code{status='open'} because parents omit optional \code{close\_agent}, rollout inspection verifies \textbf{94.03\% (1,181/1,256) clean \code{task\_complete}} terminations. Only 5.97\% (75) ended in \code{turn\_aborted}: \code{open} edges are reusable handles, not zombie leaks (\code{[CASE-0202]}).
\item \textbf{Censoring-Adjusted IDE Acceptance \& Low-Information Line-Attribution Caveat (\code{Cursor}):} Explicit \code{Cursor} popups record 98.86\% acceptance across 8.67\% of calls, whereas including 227 user-cancelled calls yields \textbf{87.53\% (1,734/1,981) censoring-adjusted acceptance}.\footnote{Unweighted commit-level AI share across 57 tracked \code{Cursor} commits averages 80.49\%, whereas line-weighted accounting across 58,752 added lines partitions into 23.35\% AI-attributed, 6.60\% explicit human-typed, and 70.05\% unattributed ($23.35\% + 6.60\% + 70.05\% = 100.00\%$). Because 70.05\% of added lines lack provenance tags, line-weighted \code{Cursor} attribution is treated strictly as a low-information telemetry caveat and excluded from downstream inference.}
\item \textbf{Tri-State Exit Contract \& Fail-Closed \code{EPERM} Hygiene (\code{exit = 0 / 1 / 3}):} Every inventory script and skill scanner enforces a tri-state contract: \code{exit=0} for clean or advisory-only scans, \code{exit=1} for deterministic hard-gate violations, and \code{exit=3} for fail-closed environment or permission stops on macOS \code{PermissionError} (\code{EPERM}/\code{EACCES}) without advancing watermarks or emitting false-zero rows (\code{[CASE-0207]}).
\end{enumerate}

\subsection{Git De-Confounding, LLM-Drafted Adjudication Ledgers \& Cluster-Robust BH-FDR Protocol}
\label{sec:en-3-stats}

Across $N = 28$, \code{pipeline/\allowbreak{}mine\_git\_cohorts.py} excludes automated cron snapshots (1,043 \code{autodump\_*} commits in \code{Single-S01}, \code{[CASE-0307]}), scopes agent-era commits per project to $\min(\text{first local trace}, \text{first agent trailer})$ (filtering 407 pre-agent commits in \code{Single-S02}, \code{[CASE-0308]}), and cross-audits marker labels against session-store working directories. For semantic constructs, instance labels and rationales across 699 total rows were \textbf{drafted by an LLM, cross-checked against dual deterministic heuristics, and jointly spot-checked by the two human authors across a non-systematic sample of approximately 10--30 of 699 rows} (1.4\%--4.3\%, not recorded per ledger and without a formal agreement rate; protocol tag \code{llm\_drafted\_with\_two\_author\_nonsystematic\_spot\_check}), published as four immutable JSONL ledgers under \code{corpus/index/}:
(i) \code{fix\_commit\_coding\_ledger.jsonl} ($n = 37$ \code{fix:} commits, frontend path bias removed, LLM-vs.-heuristic $\kappa_{\text{LLM-heur}} = 0.9565$, where the diff heuristic incorporates corpus-observed tokens from those 37 commits);
(ii) \code{compaction\_retention\_ledger.jsonl} ($n = 374$ bilingual pre/post-compaction anchors, cross-heuristic $\kappa_{\text{heur}} = 0.9735$, LLM-vs.-heuristic $\kappa_{\text{LLM-heur}} = 0.7732$ over $n = 188$);
(iii) \code{i6\_interrogation\_coding\_ledger.jsonl} ($n = 120$ stratified post-claim interrogation rounds coded into \code{Q1}--\code{Q4}, cross-heuristic $\kappa_{\text{heur}} = 0.8811$, LLM-vs.-heuristic $\kappa_{\text{LLM-heur}} = 0.3220$); and
(iv) \code{field\_adjudication\_ledger.jsonl} ($n = 168$ Tier-2 findings, 24/skill).
No human inter-rater reliability was measured (hereafter \textit{LLM-coded}, Section~\ref{sec:en-3-stats}); all $\kappa$ values quantify LLM-label-to-heuristic ($\kappa_{\text{LLM-heur}}$) or cross-heuristic ($\kappa_{\text{heur}}$) consistency, and the replication package includes a deterministic (\code{seed=20261213}) stratified $n = 180$ label-stripped blind two-author coding kit (\code{evals/\allowbreak{}human\_irr/}, Section~\ref{sec:en-threats}) to enable independent human IRR calibration.

To prevent turn- or event-level pseudoreplication, primary inference operates at the \textbf{independent cluster unit} across three aggregation levels. First, within-session trajectories use 20,000-draw Monte Carlo paired sign-flip permutations (plus exact Wilcoxon signed-rank on $n = 18$ compacted roots) for supervisory vigilance decay (Section~\ref{sec:en-5}, \code{I3a}) and paired shadow-turn reanalysis (Section~\ref{sec:en-4}, $n = 37$). Second, cross-session contrasts use 20,000-draw session-cluster permutations (\code{I3b}), 4,000-resample two-group session-cluster bootstraps ($1/4{,}001 = 0.00025$ tail floor; Section~\ref{sec:en-4} \code{I1}, Section~\ref{sec:en-5-i6} \code{I6}), and asymptotic host-stratified Cochran--Mantel--Haenszel (CMH) tests for compaction constraint retention and post-claim interrogation controls (Section~\ref{sec:en-4} \code{I3b}, Section~\ref{sec:en-5-i6} \code{I6}). Third, project- and rule-level contrasts use 20,000-draw permutations on $N = 28$ projects and $n = 93$ pure-draft rules alongside exact enumerations on small cohorts ($n \le 11$, $\le 210$ splits; Section~\ref{sec:en-4} \code{I1}, Section~\ref{sec:en-5-mixed} \code{I2}, Table~\ref{tab:en-a1}) and mechanized rule clusters ($n = 7$ vs.\ $7$ [3,432 splits] and $13$ vs.\ $1$; Section~\ref{sec:en-6} \code{I4}), reporting Cliff's $\delta$ \cite{cliff1993dominance} and 95\% CIs. Across the post-hoc assembled family of \textbf{$m = 21$ primary field hypothesis tests} (Table~\ref{tab:en-a2}, Appendix~\ref{sec:en-appendix}), Benjamini--Hochberg step-up FDR control leaves \textbf{exactly 3/21 tests significant at $q_{\text{BH}} < 0.05$}: paired marathon short-prompt escalation ($q_{\text{BH}} = 0.0122$), paired median prompt-length contraction ($q_{\text{BH}} = 0.00525$), and rule-level post-mechanization recurrence divergence ($q_{\text{BH}} = 0.0122$). Throughout Sections~\ref{sec:en-4}--\ref{sec:en-6}, all remaining 18 in-family tests ($q_{\text{BH}} \ge 0.1063$) and any out-of-family diagnostic reporting raw $p$ without $q_{\text{BH}}$ are exploratory and uncorrected. All tracked artifacts pass \code{pipeline/\allowbreak{}redact.py} with zero user paths, real project names, raw 7--8-character Git SHAs, or external symlinks.

\section{RQ1: In-Situ Agent Failure Modes, Sub-Commit Ecology \& Change-Detector Pseudo-Tests}
\label{sec:en-4}

None of the four agent paradigms fails primarily on single-file syntax; field friction clusters at environment boundaries, context compactions, and completion checks (\textbf{RQ1}). Table~\ref{tab:en-3} cross-tabulates de-inflated runtime telemetry across all four paradigms, and Table~\ref{tab:en-4} synthesizes seven recurring failure modes \code{AF-1}..\code{AF-7} from 27 empirical failure dossiers. Throughout Sections~\ref{sec:en-4}--\ref{sec:en-6}, labels \code{I1}--\code{I6} denote fixed schema keys in \code{unified\_empirical\_summary.json}, grouped by research question: artifact accumulation, compaction attrition, and pseudo-testing in \code{RQ1} (\code{I1, I3b, I5}; Section~\ref{sec:en-4}), human supervisory dynamics and relays in \code{RQ2} (\code{I3a, I6, I2}; Section~\ref{sec:en-5}), and governance rule recurrence in \code{RQ3} (\code{I4}; Section~\ref{sec:en-6}). Because each host logs a different failure denominator across unequal retention windows (12--444 days)---all tool calls in \code{Cursor} (3.36\%) and \code{Claude Code} (3.26\%) versus finished shell executions in \code{Codex} (8.27\%) and \code{Antigravity} (19.48\%, including negative searches and sandbox probes)---raw error percentages in Table~\ref{tab:en-3} cannot be read as cross-host quality rankings.

\begin{table}[!htbp]
\centering
\caption{Cross-Paradigm De-Inflated Runtime Telemetry Across Retained Observation Windows. Host failure denominators differ by schema and retention window and are non-comparable as cross-host rankings.}
\label{tab:en-3}
{\scriptsize\setlength{\tabcolsep}{3.0pt}\renewcommand{\arraystretch}{1.10}%
\begin{tabularx}{\textwidth}{@{}L{0.155\textwidth}YYYY@{}}
\toprule
\textbf{Dimension} & \textbf{\code{Cursor} (444d dlg)} & \textbf{\code{Claude Code} (257d)} & \textbf{\code{Codex} (227d)} & \textbf{\code{Antigravity} (12d)} \\
\midrule
\textbf{Deduplicated Population} & 1,420 composers (280 active); 35,902 bubbles & 269 roots + 2,303 non-root (1,188 \code{Task} + 1,115 \code{wf\_*} / 19 parents) & 1,709 rollouts (0 capped); 1,700 SQLite threads (377 root, 1,322 sub, 1 sys) & 460 non-self logs (126 root, 275 subagent, 44 swarm, 15 sys) \\
\textbf{Fan-Out \& Handle Skew} & 0 native subagents & 4.42:1 \code{Task}:root; 89.6\% spawn 0 (max=488, top-10=95.0\%) & 84.62\% spawn 0 (max=393, top-3=42.06\% [556/1,322]); 95.01\% (1,256) open (94.03\% \code{task\_complete}) & 2.53:1 sub+swarm:root; 1.34\% (723) polls vs.\ 1.07\% (577) \code{read\_board} \\
\textbf{Parsed Tool Calls} & 20,237 tool calls & 126,077 calls (94,615 \code{Bash}) & 487,222 calls (220,369 shell) & 54,104 calls (11,369 shell) \\
\textbf{Host Error / Non-Zero Rate} & 3.36\% non-comp.\ (1.70\% err, 1.12\% cancel, 0.53\% hung) & 3.26\% all: root 2.70\%, \code{Task} 3.90\% (+44.4\%), \code{wf\_*} 3.66\% & 8.27\% shell non-zero (18,218 / 220,369) & 19.48\% \code{run\_command} non-zero (2,215 / 11,369) \\
\textbf{Friction Breakdown} & Popup accept 98.86\% (87.53\% w/\ cancel); hunk 98.79\% & \code{Bash} 3.63\%; 7,023 \code{py -c} @ 5.08\% (20 quote); 19,784 heredoc @ 5.10\% & \code{exit\_127} (592), \code{git\_128} (305), \code{timeout} (254), \code{quote} (207), \code{eperm} (166), \code{py -c} (23) & \code{eperm} (440), \code{git\_128} (138), \code{exit\_127} (45), \code{timeout} (35), \code{py -c} quote (17) \\
\textbf{Compactions \& Net Tokens} & Session rotation & 771 auto + 6 manual (18 roots, max=315) & 4,817 dedup (max=327); 71.04B net tok @ 96.20\% cache (26.4$\times$ SQLite / 21.6$\times$ rollout infl.) & 33 manual \code{/compact}; 94.04\% cache (med 89.99\%, IQR 11.76 pp) \\
\textbf{Steering Cues} & 1,186 user bubbles (1.11\% corr.) & 3,536 turns (0.43\% corr., 15.29\% post-claim re-review) & 4,061 root turns (2.34\% corr.); 2,702 HTTP 429 & 722 human inputs (1.39\% corr.); 44 HTTP 429 \\
\bottomrule
\end{tabularx}}
\end{table}

\begin{table}[!htbp]
\centering
\caption{Taxonomy of Agent Engineering Failure Modes (\code{AF-1}..\code{AF-7}) Across 27 Empirical Failure Dossiers}
\label{tab:en-4}
{\scriptsize\setlength{\tabcolsep}{3.0pt}\renewcommand{\arraystretch}{1.10}%
\begin{tabularx}{\textwidth}{@{}C{0.055\textwidth}L{0.16\textwidth}YYL{0.135\textwidth}@{}}
\toprule
\textbf{ID} & \textbf{Failure Mode} & \textbf{Generative Mechanism} & \textbf{Canonical Empirical Anchors ($N = 28$ / Corpus)} & \textbf{Failure Dossiers} \\
\midrule
\textbf{\code{AF-1}} & \textbf{Append-Only Bloat \& Doc Drift} & Additive bias appends files/sections rather than overwriting stale state & 21/28 (75.0\%) projects carry hard doc-path/link drift; 104 \code{D01..D99} scripts \& 558 dated files in \code{Mix-M04} & \code{[CASE-0306]} (1/27) \\
\textbf{\code{AF-2}} & \textbf{Instruction \& Compaction Decay} & Attention dilution and schema-biased summaries erode soft constraints & 84.21\%$\rightarrow$86.26\% Known-Rule Escape (\code{Meta-G01}, 0 hooks); 75.41\% vs.\ 52.94\% prohibition \& 7.24\% pooled file retention ($n=374$) & \code{[CASE-0101, 0103, 0203, 0404, 0405]} (5/27) \\
\textbf{\code{AF-3}} & \textbf{Consumer Symptom Patching} & Local downstream guards suppress symptoms without producer repair & 25.93\% (7/27; 28.00\% decided) LLM-coded consumer symptom fixes in \code{Mix-M03} vs.\ 0/10 in \code{Single-S04} ($\kappa_{\text{LLM-heur}} = 0.9565$); 24/27 24h fix chains & \code{[CASE-0104, 0303]} (2/27) \\
\textbf{\code{AF-4}} & \textbf{Change-Detector Tests \& Early Stop} & Co-source tests grep patch text or agent halts without completeness oracle & 222 source-grep pseudo-assertions in 3/16 tested projects (98.20\% in Top-2; 54.05\% [20/37] fix co-edits in 2 repos); 658 interrogations (39.21\% edit yield) & \code{[CASE-0105, 0304, 0305, 0406, 0407]} (5/27) \\
\textbf{\code{AF-5}} & \textbf{Mis-Calibrated Task Routing} & Blind edits on under-specified openings, or heavy ceremony on simple queries & 73.08\% (19/26) 0-prohibition marathon openings; 227 cancelled + 108 hung \code{Cursor} calls; 75 aborted \code{Codex} child handles & \code{[CASE-0107, 0205, 0403]} (3/27) \\
\textbf{\code{AF-6}} & \textbf{Runtime \& Scale Blindness} & Non-login \code{PATH} drops, inline quote collapse, \code{EPERM} loops, $O(N^2)$ scans & 592 \code{Codex} + 45 \code{AGY} \code{exit-127}; 440 \code{AGY} + 166 \code{Codex} \code{EPERM}; 7,023 \code{Claude} \code{python -c} @ 5.08\% err & \code{[CASE-0102, 0204, 0207]} (3/27) \\
\textbf{\code{AF-7}} & \textbf{Sub-Commit \& Relay Drift} & Uncommitted sprawl, prefix-clustered shadow copies, stateless host relays & 9/28 non-Git \& 11/28 zero-commit projects; 79.63\% uncommitted code files (92.96\% LOC in Top-2); 25.14$\times$ pooled shadow clustering; 17 host switches & \code{[CASE-0106, 0108, 0201, 0202, 0302, 0307, 0401, 0402]} (8/27) \\
\bottomrule
\end{tabularx}}
\end{table}

\subsection{Ecological Baseline \code{I1}: Sub-Commit Workspace Accumulation and Pooled Prefix-Conditioned Clustering (\code{AF-1}, \code{AF-7})}

\begin{figure}[!htbp]
\centering
\includegraphics[width=\textwidth,height=0.79\textheight,keepaspectratio]{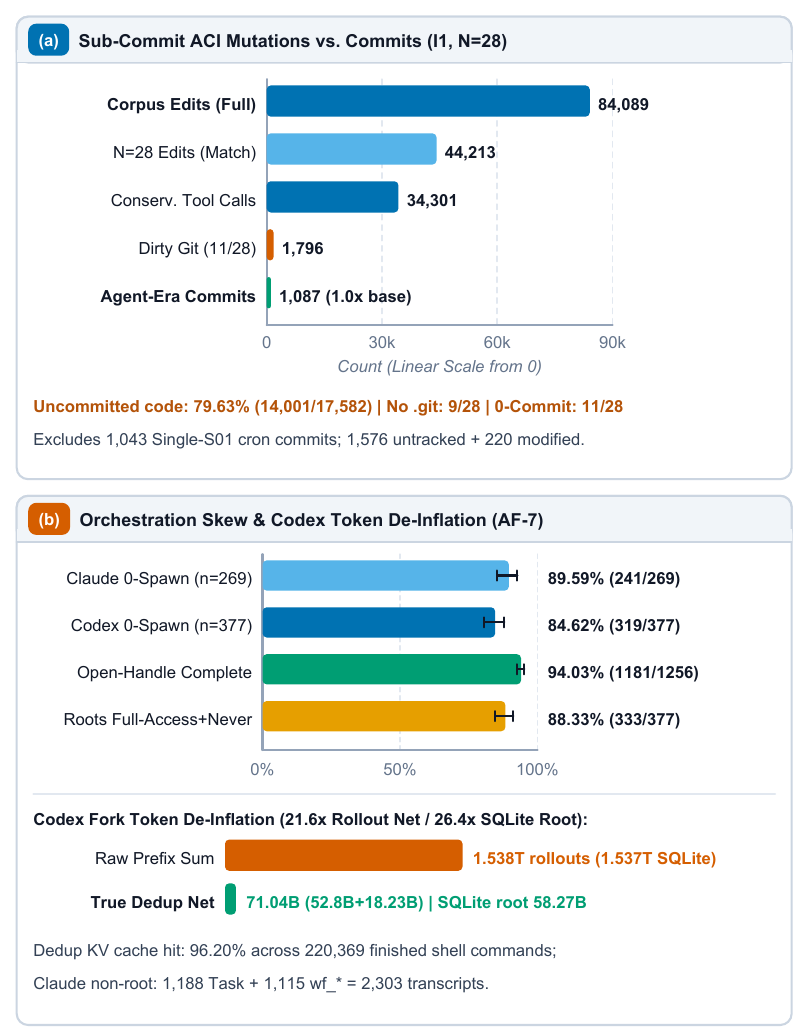}
\caption{Sub-commit accumulation and orchestration de-inflation (\code{RQ1} / \code{I1} \& \code{AF-7}): (a) \code{ACI} micro-edit calls (34,301 conservative vs.\ 84,089 full items) and surviving uncommitted mass across $N = 28$ (79.63\% [14,001/17,582] uncommitted code files, 92.96\% of LOC in \code{Mix-M04} + \code{Single-S01}; 1,796 dirty Git entries); (b) subagent fan-out skew (\code{Codex} top-3 roots $= 42.06\%$ of spawns), open-handle census, and 1.538T (1,537.5B) raw token de-inflation (26.4$\times$ over 58.27B SQLite roots; 21.6$\times$ over 71.04B rollout net tokens; Table~\ref{tab:en-5}).}
\Description{Sub-commit workspace accumulation and orchestration de-inflation charts.}
\label{fig:en-2}
\end{figure}

Git commits capture only a fraction of agentic editing \cite{robbes2008spyware,negara2012dangerous,proksch2017enriching}. We refer to the surviving stock of uncommitted source code and shadow backup files outside \code{git log} as \textit{sub-commit workspace accumulation}. Across $N = 28$ canonical primary projects (Figure~\ref{fig:en-2} and Table~\ref{tab:en-5}), we separate \textit{Agent--Computer Interface (\code{ACI}) micro-edit invocation granularity} from \textit{surviving uncommitted artifact mass}. Micro-edit tool calls total 34,301 under our conservative count excluding \code{Codex} \code{FileChange} sub-items and 84,089 across full micro-edit items (44,213 across the $N = 28$ primary projects, or 40.67$\times$ per agent-era commit). On disk, 9/28 (32.14\%) primary projects lack \code{.git} entirely and 11/28 (39.29\%) record zero agent-era commits. Of 329,230 logical files across $N = 28$ primary projects (excluding bulk vendor mirrors), 279,920 are VCS-untracked (280,124 uncommitted or untracked total), including \textbf{14,001 / 17,582 (79.63\%) surviving uncommitted logical code files (27.06M LOC)} and 1,550 deduplicated shadow artifacts (334 versioned scripts and 1,216 dated/backup files across 16 projects). Within the 19 Git-initialized repositories, 11 dirty worktrees expose 1,796 \code{git status} entries (1,576 untracked and 220 modified, with 1,198 or 66.70\% in \code{Single-S03}). Aggregate uncommitted volume is heavily right-skewed: \textbf{one non-Git workspace and one automated data-mirror checkout (\code{Mix-M04} and \code{Single-S01}) account for 92.96\% (25.16M / 27.06M) of uncommitted code LOC and 92.84\% (1,439 / 1,550) of shadow artifacts}. Because agents tend to append new files or sections rather than overwrite stale documentation (\code{AF-1}), 75.00\% (21/28) of primary projects also carry broken hardcoded paths or links (\code{[CASE-0306]}).

Shadow backup files (\code{*\_v2.py}) show a sharp ecological contrast between \textbf{extreme cross-session concentration and stable within-session rates} (Table~\ref{tab:en-5}). Pooled across all 442 multi-turn root sessions, shadow-touch rates jump \textbf{25.14$\times$} from 0.64\% across pre-onset and onset turns (37/5,779) to \textbf{16.10\%} across post-onset turns (521/3,237 across the 37 shadow-active sessions; 4,000-draw session-cluster bootstrap $p = 0.00025$, $1/4,001$ floor, 95\% CI $[+9.57, +23.67]$~pp). Those post-onset touches split almost evenly into \textbf{8.00\% (259/3,237, 12.50$\times$ vs.\ 0.64\%) brand-new shadow-file creations} and \textbf{8.09\% (262/3,237) repeat edits}. Within the \textbf{$n = 37$ shadow-active sessions (8.37\% of 442)}, however, paired reanalysis of pre-including-onset versus post-onset rates shows \textbf{no temporal acceleration} (median $16.67\% \rightarrow 20.31\%$, mean $28.65\% \rightarrow 23.18\%$, 20,000-draw paired sign-flip permutation $p = 0.4364$). Over 91\% of sessions remain shadow-free, whereas shadow sprawl concentrates inside a small subset of exploratory sessions from the outset ($P(\ge 2 \mid \ge 1) = 78.38\%$). Spatial clustering across all 36,713 logical directories displays similar over-dispersion ($P(\ge 2 \mid \ge 1) = 52.80\%$ vs.\ $P(\ge 1) = 0.44\%$; Fano dispersion index $\text{Var}/\text{Mean} = 343.1$ vs.\ $1.0$ under a homogeneous Poisson baseline), whereas cross-project burden contrasts across $N = 28$ do not survive BH-FDR ($q_{\text{BH}} \ge 0.1063$, Table~\ref{tab:en-5}).

\begin{table}[!htbp]
\centering
\caption{Sub-Commit Artifact Mass, Pooled Post-Onset Clustering, and Project-Level Exploratory Tests Across $N = 28$}
\label{tab:en-5}
{\scriptsize\setlength{\tabcolsep}{3.0pt}\renewcommand{\arraystretch}{1.10}%
\begin{tabularx}{\textwidth}{@{}L{0.24\textwidth}L{0.17\textwidth}YL{0.255\textwidth}@{}}
\toprule
\textbf{Dimension / Test} & \textbf{Clusters / Obs.} & \textbf{Point Estimate \& Distributional Summary} & \textbf{Inference ($p, q_{\text{BH}}$, Effect, 95\% CI)} \\
\midrule
\textbf{VCS \& Zero-Commit Share} & 28 projects & 9/28 (32.14\%) no \code{.git}; 11/28 (39.29\%) 0 agent-era commits & 1,087 agent-era commits (1,043 cron excl.) \\
\textbf{Surviving Uncommitted Code} & 28 proj / 17,582 files & 14,001 (79.63\%, 27.06M LOC; 92.96\% LOC in Top-2) untracked/dirty (of 279,920 untracked logical files); 1,796 dirty Git entries; 1,550 shadow artifacts (92.84\% in Top-2; 16 proj) & Separated from 44,213 primary ACI micro-edit calls (34,301 conserv.\ / 84,089 full corpus-wide) \\
\textbf{Pooled Post-Onset Turn Clustering} & 442 roots / 9,016 turns & Pre+onset 0.64\% (37/5,779) $\rightarrow$ post 16.10\% (521/3,237: 8.00\% [259, 12.50$\times$] new + 8.09\% [262] repeat) & 4k cluster boot.\ $p = 0.00025$ (1/4,001 floor, explor.); $\text{RR} = 25.14\times$ ($\text{OR} = 29.77$); $\Delta = +15.45$ pp $[+9.57, +23.67]$ \\
\textbf{Within-Shadow-Session Paired Reanalysis} & 37 shadow roots (8.37\%) & Pre+onset vs.\ post: med $16.67\% \rightarrow 20.31\%$, mean $28.65\% \rightarrow 23.18\%$; session-level $P(\ge 2 \mid \ge 1) = 78.38\%$ & 20k paired perm.\ $p = 0.4364$ (null acceleration; pooled 25.14$\times$ reflects between-session concentration) \\
\textbf{Directory Spatial Over-Dispersion} & 36,713 dirs (incl.\ 0s) & $P(\ge 1) = 0.44\%$ (161/36,713) vs.\ $P(\ge 2 \mid \ge 1) = 52.80\%$ (85/161); Fano $= 343.1$\textsuperscript{a} & $\text{RR} = 120.39\times$ ($\text{OR} = 253.92$); CI $[44.78\%, 60.70\%]$ \\
\textbf{High- vs.\ Low-Session Burden} & 28 proj (10 vs.\ 18) & Mean dirty+shadow 201.00 vs.\ 74.22 (med 12.5 vs.\ 4.5) & MC perm.\ $p = 0.4635, q_{\text{BH}} = 0.7980$ (null); $\delta = +0.4444$ $[+0.0111, +0.7833]$ \\
\textbf{\code{approval=never} vs.\ Burden} & 28 projects & Unapproved thread count vs.\ project dirty+shadow burden & MC perm.\ $p = 0.0219, q_{\text{BH}} = 0.1063$ (explor.); $\rho = +0.4279$ $[+0.0919, +0.6902]$ \\
\bottomrule
\end{tabularx}%
\par\vskip 1pt\raggedright\scriptsize
\textsuperscript{a}Fano factor $\triangleq \text{Var}/\text{Mean}$ of shadow-file counts per directory ($1.0$ under an independent Poisson process; $343.1$ indicates extreme spatial over-dispersion).}
\end{table}

\subsection{Schema-Biased Selective Compaction Attrition (\code{AF-2} \& \code{I3b}) and Symptom Patching (\code{AF-3})}

Single-issue benchmarks rarely fill a context window. Multi-hundred-file engineering sessions, by contrast, cross 5,588 deduplicated automatic compactions (771 in \code{Claude Code} and 4,817 in \code{Codex}) and suffer \textbf{schema-biased compaction attrition} \cite{tishby1999information,packer2023memgpt,jiang2023llmlingua}. We audited all 374 pre/post-compaction constraint anchors in \code{compaction\_retention\_ledger.jsonl} (LLM-coded, Section~\ref{sec:en-3-stats}; $\kappa_{\text{LLM-heur}} = 0.7732$, $\kappa_{\text{heur}} = 0.9735$; Figure~\ref{fig:en-3}b, \code{[CASE-0404]}). \code{Claude Code}'s 9-section summary retains 75.41\% (46/61) of strict negative prohibitions but only 15.38\% (2/13) of numeric bounds. On file-path anchors, \code{Claude Code}'s six raw session fractions (7/187, 0/25, 4/4, 3/3, 1/1, and 1/1) average \textbf{67.29\% across sessions when weighted equally, yet drop to 7.24\% (16/221) when pooled}: a single flagship marathon lost 180/187 anchors ($7/187 = 3.74\%$), alongside a second multi-file session at 0/25 (\textbf{Simpson's mega-session concentration}). \code{Codex}'s progress summary retains 52.94\% (27/51) of negative prohibitions and 58.33\% (14/24) of file basenames; clustered by session (20,000-draw permutation), cross-host differences are non-significant after BH-FDR ($q_{\text{BH}} = 0.1944$ and $0.7980$).

Downstream of eroded constraints, agents frequently patch symptoms at consumer call-sites (\code{AF-3}). Across all 37 \code{fix:} commits in \code{Mix-M03} (27) and \code{Single-S04} (10), \code{fix\_commit\_coding\_ledger.jsonl} (LLM-coded, Section~\ref{sec:en-3-stats}; $\kappa_{\text{LLM-heur}} = 0.9565$ against a diff rule incorporating tokens observed in these 37 diffs; \code{[CASE-0303]}) separates legitimate UI feature fixes (29.63\%) from structural root-cause repairs (37.04\%). The ledger identifies \textbf{25.93\% (7/27; 28.00\% decided) consumer symptom patches} in \code{Mix-M03}, such as downstream \code{AliasChoices} typo tolerance in \code{[commit M03-fix-19]} and a downstream \code{v}-prefix tag retry loop in \code{[commit M03-fix-02]}, compared with 0/10 in \code{Single-S04}. Within \code{Mix-M03}, 88.89\% (24/27) of fixes also re-touched files edited within the preceding 24h.

\subsection{Core Pillar 1 (\code{AF-4} \& \code{I5}): Co-Source Change-Detector Pseudo-Tests via Source-String Greps}

Agents do not write \code{read\_text()} source-grep pseudo-tests uniformly across repositories: \textbf{13/16 tested projects remain 100\% clean}, yet once a first source-grep enters a test file, same-file imitation jumps \textbf{49.60$\times$} ($P(\ge 2 \mid \ge 1) = 77.78\%$ vs.\ $P(\ge 1) = 1.57\%$). When a single autoregressive context writes both patch and test without an external adequacy oracle \cite{barr2015oracle,schuler2011checked,knight1986independence}, green CI can mask \textit{co-source change-detector pseudo-tests} \cite{winters2020segoogle,smith2015cure}. We ran a de-confounded AST scan across all 16 tested projects (2,296 test files and 18,397 test functions; \code{[CASE-0406]}, exempting static analyzers, negative \code{assertNotIn} checks, shebangs, and archives) and found \textbf{222 positive code-literal source-grep assertions}: 147 direct production \code{read\_text()} checks and 75 served-markup greps. All 222 assertions concentrate in \textbf{3/16 tested projects} (Gini $= 0.8846$), with \textbf{98.20\% (218/222) in Top-2} repositories \code{Mix-M04} (132) and \code{Mix-M03} (86), plus 4 in \code{Single-S04}. Across the two Git-tracked affected repositories (\code{Mix-M03} and \code{Single-S04}; \code{Mix-M04} lacks Git), \textbf{54.05\% (20/37) of audited \code{fix:} commits} co-edited a flagged pseudo-test file (18/27 or 66.67\% in \code{Mix-M03}; 2/10 or 20.00\% in \code{Single-S04}). Decomposing those 20 commits shows that \textbf{18.92\% (7/37)} directly rewrote or deleted existing asserted source literals (6/27 or 22.22\% in \code{Mix-M03}; 1/10 or 10.00\% in \code{Single-S04}), whereas \textbf{35.14\% (13/37)} appended new source-string assertions alongside the patch (Box~1). Because we lack a matched baseline of bug fixes touching non-grep test files, we treat this 54.05\% co-edit rate as associative maintenance coupling.

\begin{tracebox}{Box 1 --- Co-Source Source-Grep Pseudo-Test vs.\ Behavioral Oracle (\code{Mix-M03}, \code{[CASE-0304]})}
\textbf{In-Situ Excerpt (\code{tests/test\_[gateway\_ui].py}, 74 positive served-markup greps in \code{Mix-M03}):}
\begin{verbatim}
  page = client.get("/ui/dashboard").text
  self.assertIn("setCurrent(card, '.stage', data.stage)", page)
  self.assertIn("function selectTab(card, name)", page)
\end{verbatim}
\textbf{Pathology \& Remedy:} Asserting verbatim JS substrings certifies literal patch spelling rather than DOM state transitions, breaking on harmless identifier refactors while missing runtime regressions. Behavioral tests execute rendered state transitions independent of source spelling (\code{SK-04} flags pure source-grep suites as \code{exit=1} hard errors and mixed snapshot suites as \code{exit=0} advisories).
\end{tracebox}

Finally, across low-level runtime execution (\code{AF-5..7}, Table~\ref{tab:en-3}), \code{Claude Code} \code{Task} subagents incur a +44.4\% higher error rate than root sessions (3.90\% vs.\ 2.70\%), reflecting their heavier \code{Bash} execution share. Across CLI runners, friction concentrates in non-login \code{PATH} drops (592 \code{Codex} \code{exit=127} failures), inline \code{python -c} quoting errors (5.08\% across 7,023 \code{Claude} calls), and macOS sandbox \code{EPERM} denials (\code{[CASE-0102, 0204, 0207]}).

\section{RQ2: Developer Misuse, Supervisory Polarization \& Cross-Agent Relays}
\label{sec:en-5}

Agent failures are only half of the field story; operator habits shape when defects escape or get caught (\textbf{RQ2}). Table~\ref{tab:en-6} catalogs six developer misuse anti-patterns \code{DM-1}..\code{DM-6}. Below, we examine how human oversight polarizes between step-gated vigilance decay (\code{I3a}) and multi-round Socratic interrogation after premature stopping (\code{I6}), before analyzing cross-agent relays (\code{I2}) and coupled co-degradation loops (\code{CL-1}..\code{CL-4}).

\begin{table}[!htbp]
\centering
\caption{Taxonomy of Developer Misuse Anti-Patterns (\code{DM-1}..\code{DM-6}) Across 27 Empirical Failure Dossiers}
\label{tab:en-6}
{\scriptsize\setlength{\tabcolsep}{3.0pt}\renewcommand{\arraystretch}{1.10}%
\begin{tabularx}{\textwidth}{@{}C{0.055\textwidth}L{0.165\textwidth}YYL{0.135\textwidth}@{}}
\toprule
\textbf{ID} & \textbf{Misuse Anti-Pattern} & \textbf{Socio-Technical Mechanism} & \textbf{In-Situ Quantitative Anchors} & \textbf{Failure Dossiers} \\
\midrule
\textbf{\code{DM-1}} & \textbf{Under-Specified \& Unapproved Delegation} & Launching full-access runners without Done Contracts or upfront prohibitions & 88.33\% (333/377) root / 93.65\% all-row \code{Codex} full-access \code{approval=never} (71.04B tok); 73.08\% (19/26) 0-prohibition openings & \code{[CASE-0102, 0107, 0108, 0201, 0204, 0307, 0403]} (7/27) \\
\textbf{\code{DM-2}} & \textbf{Reactive Symptom Prompting} & Alternating terse rubber-stamps with unframed raw error-log pastes & Late-turn polarization: med 12.5 vs.\ mean 251.89 chars ($n=26$ roots); 11 UI fixes in 1 day (\code{Mix-M03}) & \code{[CASE-0104, 0205, 0303]} (3/27) \\
\textbf{\code{DM-3}} & \textbf{Unhooked Prose Rule Hoarding} & Appending prose rules or unhooked provenance scripts expecting recall & 127 live rules / 0 hooks in \code{Meta-G01} (84.21\%$\rightarrow$86.26\% escape); 8/28 primary projects carry rule files $> 4,096\text{ B}$ & \code{[CASE-0101, 0103, 0203, 0404, 0405]} (5/27) \\
\textbf{\code{DM-4}} & \textbf{Unsound Hard-Gate Over-Constraint} & Promoting $<100\%$ heuristics into hard gates, causing lockouts or gate-evading test indirection & Diagnostic over-promotion blocks 9/9 valid edges; unsound \code{v1} gate induced AST-evading indirect calls in 4/4 Arm~4 signature-migration tests (\textit{Missing-Arg Direct AST} $= 0/4$, though 4/4 runtime mutation checks passed) & \code{[CASE-0207]} (1/27; +\code{CASE-0308} calib.) \\
\textbf{\code{DM-5}} & \textbf{Stateless Relays \& Folder Cloning} & Switching hosts without handoff tombstones or cloning folders outside Git & 17 canonical switches (0/28 w/\ tombstones); 11 \code{Clone-C*} folders (62.20\% redundant LOC across 6,095 LOC) & \code{[CASE-0106, 0202, 0302, 0306, 0401, 0402]} (6/27) \\
\textbf{\code{DM-6}} & \textbf{Co-Source Trust \& Solo Re-Review} & Accepting diffs/self-tests uncritically or pressing multi-round solo re-reviews & 87.53\% censoring-adjusted \code{Cursor} accept (98.86\% popup); 658 post-claim interrogations (27,193 extra tool calls) & \code{[CASE-0105, 0304, 0305, 0406, 0407]} (5/27) \\
\bottomrule
\end{tabularx}}
\end{table}

\subsection{Core Pillar 2A (\code{I3a}): Step-Gated Supervisory Vigilance Decay and Log-Paste Polarization}

\begin{figure}[!htbp]
\centering
\includegraphics[width=\textwidth,height=0.79\textheight,keepaspectratio]{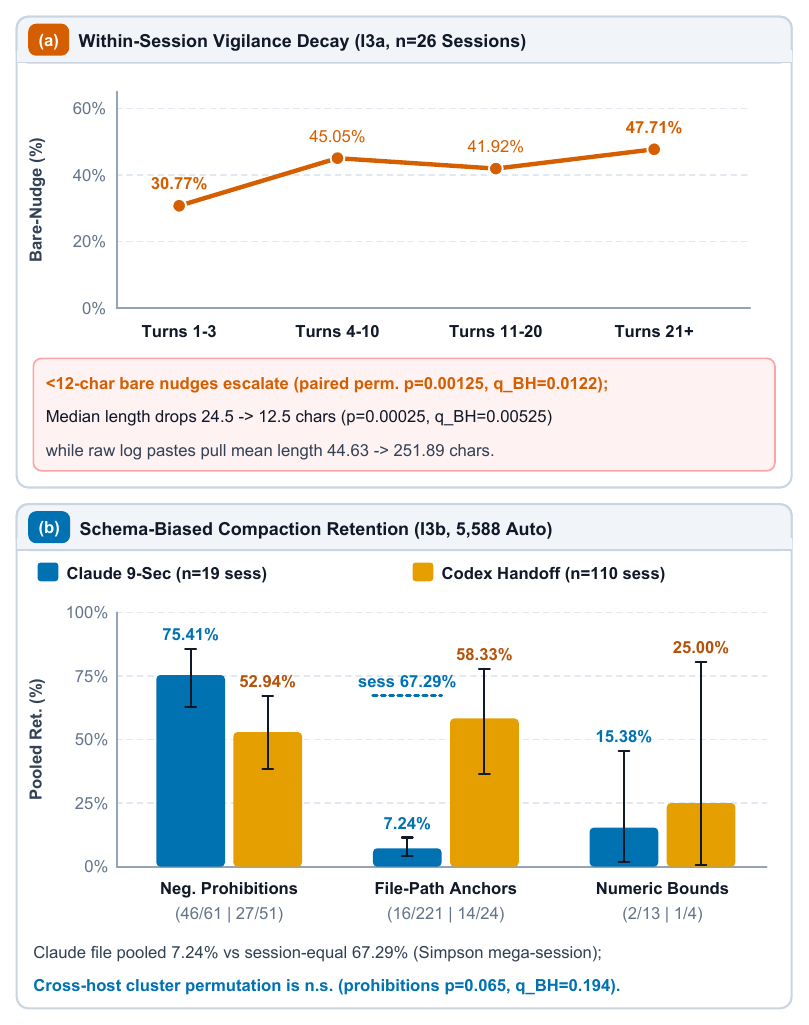}
\caption{Step-gated supervisory vigilance decay and schema-biased compaction attrition (\code{RQ1--RQ2} / \code{I3a--I3b}): (a) paired prompt evolution across $n = 26$ marathon \code{Claude Code} sessions ($<12$-char escalation $p = 0.00125, q_{\text{BH}} = 0.0122$; median length contraction $p = 0.00025, q_{\text{BH}} = 0.00525$, Table~\ref{tab:en-7}); (b) within-boundary constraint retention across \code{Codex} and \code{Claude Code} ($n = 374$ LLM-coded anchors, Section~\ref{sec:en-3-stats}), contrasting \code{Claude Code}'s 7.24\% (16/221) pooled file-anchor rate against its 67.29\% session-equal mean.}
\Description{Within-session supervisory vigilance decay and compaction retention charts.}
\label{fig:en-3}
\end{figure}

Human monitors of automated loops suffer progressive \textit{vigilance decrement} \cite{mackworth1948vigilance,bainbridge1983ironies,parasuraman2010complacency}. To prevent cross-session Simpson's Paradox, we analyze paired early-versus-late turn trajectories within all $n = 26$ deduplicated \code{Claude Code} marathon root sessions ($\ge 20$ human turns; Table~\ref{tab:en-7} and Figure~\ref{fig:en-3}a, \code{[CASE-0403]}). Two of the three corpus-wide BH-FDR-significant discoveries ($q_{\text{BH}} < 0.05$) appear here.

First, \textbf{short-prompt escalation is dominated by continuation approvals}. Across the four turn bins, $<12$-character human prompts follow a non-monotonic upward trajectory ($30.77\% \rightarrow 45.05\% \rightarrow 41.92\% \rightarrow 47.71\%$, $+16.94$~pp late vs.\ early; 20,000-draw paired permutation $p = 0.00125, q_{\text{BH}} = 0.0122$) atop 73.08\% zero-prohibition openings. Semantic decomposition shows that 80.5\% ($+13.64$~pp) of this rise comes from pure \textbf{continuation/approval prompts} (\code{"continue"}, \code{"ok"}, and their 1--2-character Chinese equivalents, climbing $6.41\% \rightarrow 17.58\% \rightarrow 17.31\% \rightarrow 20.05\%$; paired permutation $p = 0.00535$, Cliff's $\delta = +0.6257$). Strict lexical \code{"continue"} prompts (including the 2-character Chinese equivalent) likewise rise monotonically ($2.56\% \rightarrow 4.40\% \rightarrow 5.77\% \rightarrow 8.47\%$), whereas \textbf{short rejections/corrections} (\code{"wrong"}, \code{"stop"}, and Chinese equivalents) stay negligible ($0.00\% \rightarrow 0.55\% \rightarrow 0.77\% \rightarrow 0.41\%$, $+0.41$~pp; secondary subclasses in Table~\ref{tab:en-7} note~b). Because surface phrasing alone cannot separate fatigued rubber-stamping from legitimate late-session task-convergence approvals in \code{T21+}, both interpretations remain plausible.

Second, \textbf{prompts polarize bimodally}. Per-session median length drops by half (24.5 to 12.5 chars, 20,000-draw paired permutation $p = 0.00025, q_{\text{BH}} = 0.00525$), while raw mean length quintuples (44.63 to 251.89 chars) because of unframed stack-trace pastes (\code{DM-2}). Two construct caveats qualify these trajectories (Section~\ref{sec:en-threats}): opening turns (\code{T1..3}) structurally carry initial task specifications, and $<12$ characters pack higher semantic density in Chinese CJK text than in English ASCII (motivating the strict lexical \code{"continue"} check in Table~\ref{tab:en-7}). In autonomous \code{Codex} sessions ($n = 42$, 98.14\% \code{approval=never}, a non-equivalent autonomous execution mode), routine continuation runs inside the agent loop, keeping short human prompts flat (22.86\% to 24.76\%, paired permutation $p = 0.8425$).

\begin{table}[!htbp]
\centering
\caption{Within-Session Paired Step-Gated Vigilance Decay Across $n = 26$ Marathon \code{Claude Code} Roots}
\label{tab:en-7}
{\scriptsize\setlength{\tabcolsep}{3.0pt}\renewcommand{\arraystretch}{1.10}%
\begin{tabularx}{\textwidth}{@{}L{0.23\textwidth}ccccY@{}}
\toprule
\textbf{Paired Metric ($n_{\text{clusters}} = 26$)} & \textbf{\code{T1..3}} & \textbf{\code{T4..10}} & \textbf{\code{T11..20}} & \textbf{\code{T21+}} & \textbf{Paired Inference ($p, q_{\text{BH}}$, Cliff's $\delta$, 95\% CI)} \\
\midrule
\textbf{$<12$-Char Bare-Nudge Share} & 30.77\% & 45.05\% & 41.92\% & \textbf{47.71\%} & \textbf{MC perm.\ $p = 0.00125, q_{\text{BH}} = 0.0122$*}; $\Delta = +16.94$ pp $[+7.88, +26.14]$; $\delta = +0.3935$ $[+0.0740, +0.7012]$ \\
$\quad$ Pure Continuation / Approval\textsuperscript{b} & 6.41\% & 17.58\% & 17.31\% & \textbf{20.05\%} & MC perm.\ $p = 0.00535$ (explor., uncorr.); $\Delta = +13.64$ pp (80.5\% of rise); $\delta = +0.6257$ \\
\textbf{Median Chars} (med / mean) & 24.5 (33.5) & 18.0 & 15.5 & \textbf{12.5} (15.6) & \textbf{MC perm.\ $p = 0.00025, q_{\text{BH}} = 0.00525$*}; $\Delta = -17.87$ $[-27.73, -9.23]$; $\delta = -0.4172$ $[-0.6953, -0.1109]$ \\
\textbf{Mean Chars} (log-paste tail) & 44.63 & 37.76 & 121.76 & \textbf{251.89} & MC perm.\ $p = 0.3970$ (explor., uncorr.; bimodal: 13+/13-)\textsuperscript{a}; $\Delta = +207.27$ $[-21.38, +566.93]$ \\
\textbf{Strict \code{"continue"} (EN/ZH)} & 2.56\% & 4.40\% & 5.77\% & 8.47\% & MC perm.\ $p = 0.0214$ (Wilcoxon $p = 0.0091$; explor., uncorr.); $\Delta = +5.91$ pp $[+0.89, +10.27]$; $\delta = +0.6686$ \\
\textbf{Negative-Prohibition Share} & 10.26\% & 8.79\% & 5.77\% & 4.78\% & MC perm.\ $p = 0.1685, q_{\text{BH}} = 0.3933$ (null); equal-width 1..5 vs.\ 16..20: 10.00\%$\rightarrow$3.08\% ($p = 0.0474$, explor., uncorr.) \\
\textbf{Post-Compaction Bare Nudge} & \multicolumn{2}{c}{Outside: 44.33\%} & \multicolumn{2}{c}{3-Turn Win: 53.95\%} & $n = 18$ compacted roots: exact Wilcoxon $p = 0.0304$ (MC perm.\ $p = 0.0594$), $q_{\text{BH}} = 0.1063$ (explor.) \\
\bottomrule
\end{tabularx}%
\par\vskip 1pt\raggedright\scriptsize
*Survives family-wise BH-FDR $q_{\text{BH}} < 0.05$ ($m = 21$). 73.08\% (19/26) of sessions omit negative prohibitions in turns 1..3. \textsuperscript{a}\code{(bimodal: 13+/13-)} indicates 13 sessions whose mean prompt length increased in \code{T21+} (raw stack-trace dumps) versus 13 sessions whose mean decreased (pure terse approvals). \textsuperscript{b}Remaining $<12$-char sub-classes (\code{T1..3} $\rightarrow$ \code{T21+}): short rejections/corrections $0.00\% \rightarrow 0.55\% \rightarrow 0.77\% \rightarrow 0.41\%$ ($+0.41$~pp), status pings $8.97\% \rightarrow 6.77\%$, brief re-review demands $3.85\% \rightarrow 7.16\%$, and other terse inputs $11.54\% \rightarrow 13.33\%$.}
\end{table}

\subsection{Core Pillar 2B (\code{I6}): Premature Verification Stopping and Multi-Round Socratic Interrogation}
\label{sec:en-5-i6}

If premature stopping stemmed solely from base reasoning limits, a clue-free 4-character Chinese challenge (``check carefully'') carrying no file paths or error hints could not prompt an uncompacted Turn-2 agent to run 66 tool calls and fix a real concurrency bug (Box~2). Yet \textbf{97.42\% (641/658)} of post-claim challenges in our corpus carry zero technical clues, and \textbf{39.21\% (258/658)} precede workspace file edits (\code{[CASE-0407]}, Figure~\ref{fig:en-4}). Across 442 multi-turn root sessions, the developer issued \textbf{658 skeptical or re-review interrogations} (7.67\% of 8,574 post-opening turns across 455 episodes; 25.71\% or 117/455 required $\ge 2$ rounds, peaking at 16). Those challenges consumed \textbf{27,193 extra tool calls} (median turn tax 8.45\%; 15.89\% and 5.98B input/cache tokens in \code{Claude Code}). Because \code{classify\_interrogation\_turn} selects skeptical or re-review prompts from Turn~2 onward without requiring a prior completion marker, all \code{I6} rates are \textbf{conditional on human challenge} rather than unchallenged false-completion rates. Prior-turn inspection shows that 652/658 rounds (99.09\%) follow non-empty assistant prose (305/658 after a mutating turn and 347/658 after a 0-edit summary turn, the latter yielding 20.17\% or 70/347 edits). On the \textbf{330/658 (50.15\%) subset immediately preceded by an explicit lexical completion cue}, workspace edit yield rises to \textbf{45.15\% (149/330)}. Tables~\ref{tab:en-8}--\ref{tab:en-9} summarize four de-confounded results on \textit{premature verification stopping} \cite{simon1956rational,kruglanski1996motivated}:

\begin{figure}[!htbp]
\centering
\includegraphics[width=\textwidth,height=0.79\textheight,keepaspectratio]{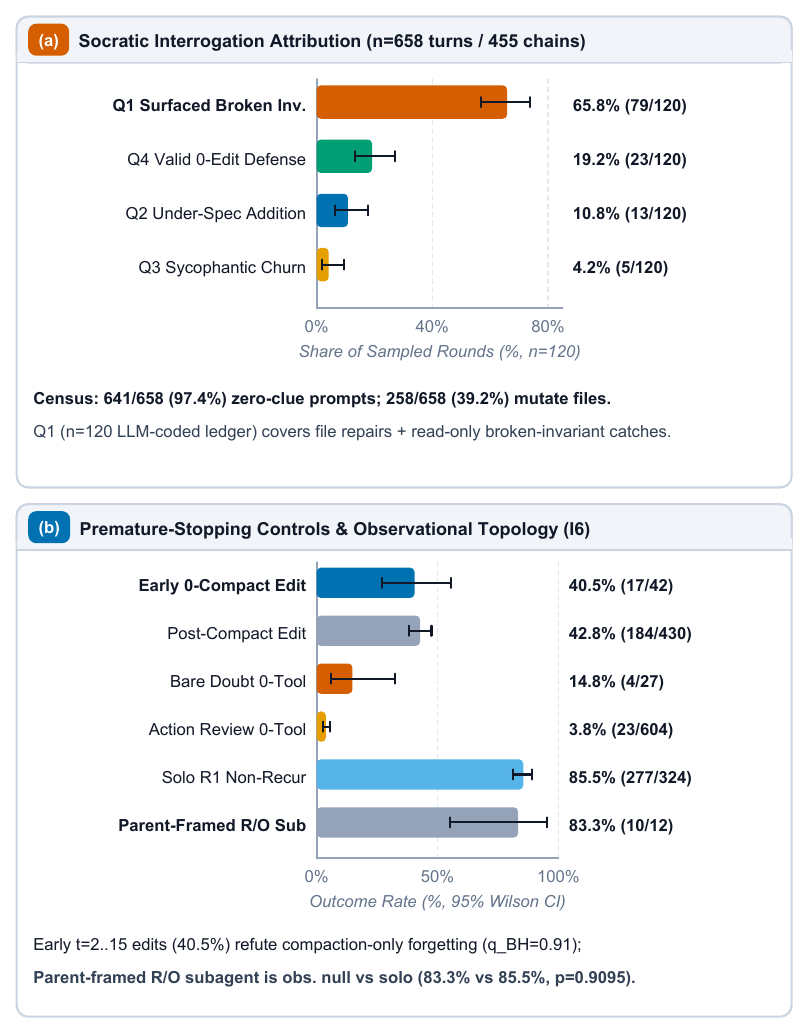}
\caption{Premature verification stopping and multi-round Socratic interrogation (\code{RQ2} / \code{I6}): (a) four-quadrant attribution ($n = 120$ LLM-coded rounds, Section~\ref{sec:en-3-stats}; \code{Q1} Broken Invariant 65.8\%, \code{Q4} Zero-Edit Defense 19.2\%, \code{Q2} Spec Addition 10.8\%, \code{Q3} Sycophantic Churn 4.2\%) alongside deterministic census edit yield (39.21\%, 258/658); (b) natural controls across uncompacted early turns (40.48\%, 17/42), phrasing, and parent-framed read-only child subagents (83.33\% [10/12] vs.\ solo 85.49\% [277/324], $p = 0.9095, q_{\text{BH}} = 1.0$; Table~\ref{tab:en-8}).}
\Description{Four-quadrant Socratic interrogation attribution and de-confounded premature-stopping controls.}
\label{fig:en-4}
\end{figure}

\begin{enumerate}
\item \textbf{Deterministic Workspace Edit Yield \& Cross-Project Invariance (39.21\%):} Conditional on human challenge, 258/658 (39.21\%) interrogation rounds mutated non-scratch workspace files (32.37\% non-oscillating edits plus 6.84\% same-file oscillations, and 45.15\% or 149/330 after explicit lexical completion cues), alongside 150 (22.80\%) verbal defect admissions. Although 480/658 (72.95\%) challenged turns and 107/117 multi-round chains occur in \code{Mix-M04}, \textbf{workspace edit yield is nearly identical between \code{Mix-M04} (39.38\%, 189/480) and the remaining 16 projects/buckets (38.76\%, 69/178)}, and rises to 51.34\% excluding the single largest session.
\item \textbf{Four-Quadrant LLM-Coded Adjudication ($n = 120$, Box~2):} In \code{i6\_interrogation\_coding\_ledger.jsonl} (LLM-coded, Section~\ref{sec:en-3-stats}; Table~\ref{tab:en-8}, Panel~A), \textbf{\code{Q1} surfaced broken invariants account for 65.83\% (79/120; 68.55\% population-weighted)}: 20 (16.67\%) code/script/SQL edits, 23 (19.17\%) documentation edits, and 36 (30.00\%) read-only defect admissions or deferred fixes. \textbf{\code{Q4} valid 0-edit witnessed defenses account for 19.17\% (23/120)}, whereas \code{Q2} tacit requirement additions (10.83\%) and \code{Q3} sycophantic churn \cite{sharma2024sycophancy} (4.17\%) remain minor shares. Modest LLM-to-heuristic agreement ($\kappa_{\text{LLM-heur}} = 0.3220$ vs.\ cross-heuristic $\kappa_{\text{heur}} = 0.8811$) arises because lexical rules conflate \code{Q4} witnessed 0-edit audits with verbal defect admissions. Because quadrant labels rely on an LLM rater reading agent apologies---especially in the read-only \code{Q1} sub-stratum (36/120, or 30.00\% in-sample and 34.98\% weighted)---\code{Q1} versus \code{Q3} boundaries retain residual sycophancy uncertainty relative to the deterministic 39.21\% workspace-edit floor.
\item \textbf{Early-Turn Counterexample Against Compaction-Only Necessity:} Uncompacted early turns ($t = 2..15, c = 0$) already yield \textbf{40.48\% (17/42)} workspace edits versus 42.79\% (184/430) post-compaction ($q_{\text{BH}} = 0.9106$, Table~\ref{tab:en-8}). Within-session paired comparison ($n = 13$) rises from 34.93\% pre-compaction to 66.96\% post-compaction ($p = 0.0117$, \textit{exploratory, uncorrected}), indicating that satisficing stopping already occurs before compaction and intensifies afterward.
\item \textbf{De-Confounded Exploration, Phrasing \& Parent-Framed Subagent Nulls:} Conditioned on $L \ge 3$ chains with unread siblings remaining, unread-file inspection shows no decay (74.47\% vs.\ 68.60\%, $q_{\text{BH}} = 0.7980$), even though 20.69\% (42/203) of continued rounds missed a later-edited file. Bare doubts elicit 14.81\% 0-tool bluffing versus 3.81\% under concrete imperatives (CMH $p = 0.0256$, exploratory $q_{\text{BH}} = 0.1063$). In addition, Round-1 read-only (non-editing) child subagents show \textbf{no observational convergence gain} over solo review (83.33\% vs.\ 85.49\%, $p = 0.9095$), reflecting parent-framed delegation and right-censoring.
\end{enumerate}

\begin{tracebox}{Box 2 --- Contrastive \code{Q1} Broken-Invariant Repair vs.\ \code{Q4} Witnessed-Defense Interrogation Traces (\code{i6\_interrogation\_coding\_ledger.jsonl})}
\textbf{1. \code{Q1} Surfaced Broken Invariant (\code{I6-ROUND-023}, \code{claude\_code}, \code{Mix-M04}, Turn 2, \code{c = 0}, bare 4-char Chinese challenge [0 clues], translated: ``check carefully''):} Immediate Turn-2 zero-clue re-review command executed 66 tools across 121 files (67 newly read) and edited 4 files (\code{.py, .sh, .md}) fixing transaction-clock skew and a silent \code{flock} skip bug.
\par\vskip\smallskipamount\noindent
\textbf{2. \code{Q4} Witnessed 0-Edit Defense (\code{I6-ROUND-001}, \code{antigravity}, Turn 55, \code{zero\_clue = true}, 17 chars):} Executed 12 read-only tools inspecting 72 files (34 new) and 11 upstream commits, verifying 0 JS source lines changed and defending prior verdict with 0 edits (misflagged as \code{Q1} by lexical rules).
\end{tracebox}

\begin{table}[!htbp]
\centering
\caption{Four-Quadrant Interrogation Ledger ($n = 120$) and Cluster-Robust Controls Across 658 Rounds}
\label{tab:en-8}
{\scriptsize\setlength{\tabcolsep}{3.0pt}\renewcommand{\arraystretch}{1.10}%
\begin{tabularx}{\textwidth}{@{}L{0.27\textwidth}L{0.145\textwidth}YL{0.25\textwidth}@{}}
\toprule
\textbf{Panel \& Stratum} & \textbf{Clusters / Obs.} & \textbf{Empirical Rates \& Weighted Breakdown} & \textbf{Inference ($p, q_{\text{BH}}$, Effect, 95\% CI)} \\
\midrule
\multicolumn{4}{@{}l}{\textbf{A. Stratified LLM-Drafted 4-Quadrant Ledger ($n = 120$ of 658 Rounds; $\kappa_{\text{heur}} = 0.8811$, $\kappa_{\text{LLM-heur}} = 0.3220$)}} \\
$\quad$ \code{Q1}: Surfaced Broken Invariant & 79 / 120 rounds & 65.83\% (20 [16.67\%] code + 23 [19.17\%] doc + 36 [30.00\%] read-only; \textbf{68.55\% wtd}: 15.18\% + 18.39\% + 34.98\%) & Wilson CI $[56.97\%, 73.71\%]$ \\
$\quad$ \code{Q2}: Tacit Spec Addition (\code{DM-1}) & 13 / 120 rounds & 10.83\% (7.35\% pop.-weighted) & Wilson CI $[6.44\%, 17.66\%]$ \\
$\quad$ \code{Q3}: Sycophantic / Cosmetic Churn & 5 / 120 rounds & 4.17\% (3.35\% pop.-weighted) & Wilson CI $[1.79\%, 9.38\%]$ \\
$\quad$ \code{Q4}: Witnessed 0-Edit Defense & 23 / 120 rounds & 19.17\% (\textbf{20.74\% pop.-weighted}; 0 edits) & Wilson CI $[13.13\%, 27.12\%]$ \\
\midrule
\multicolumn{4}{@{}l}{\textbf{B. De-Confounded Natural Controls\textsuperscript{a} (Compaction Age, Exploration Stickiness, Phrasing, Subagent Topology)}} \\
$\quad$ Early (\code{t=2..15, c=0}) vs.\ Post (\code{c>=1}) & 30 roots (42 vs.\ 430) & \textbf{40.48\% (17/42)} vs.\ 42.79\% (184/430) edit yield & Boot.\ $p = 0.7805, q_{\text{BH}} = 0.9106$; $\Delta = -2.31$ pp $[-43.2, +24.0]$ \\
$\quad$ Conditional Unread Inspect ($L \ge 3$) & 13 roots (94 vs.\ 86) & R1--2 74.47\% (70/94) vs.\ R3+ 68.60\% (59/86) & Boot.\ $p = 0.5320, q_{\text{BH}} = 0.7980$ (null); $\Delta = +5.86$ pp $[-14.9, +17.6]$ \\
$\quad$ Bare Doubt vs.\ Imperative Prompt & 3 hosts (27 vs.\ 604) & Bluff 14.81\% vs.\ 3.81\%; Edit 22.22\% vs.\ 40.89\% & Bluff CMH $p = 0.0256, q_{\text{BH}} = 0.1063$ ($\text{OR}=3.26$); Edit $p = 0.0934$ \\
$\quad$ R1 Read-Only Child Subagents vs.\ Solo & 30 roots (12 vs.\ 324) & Non-recurrence 83.33\% (10/12) vs.\ 85.49\% (277/324) & Boot.\ $p = 0.9095, q_{\text{BH}} = 1.0000$ (null); $\Delta = -2.16$ pp $[-20.7, +16.2]$ \\
\bottomrule
\end{tabularx}%
\par\vskip 1pt\raggedright\scriptsize
\textsuperscript{a}Panel~B sub-strata denominators out of 658 interrogation turns: $n = 472$ (42 early zero-compaction turns $t = 2..15$ + 430 post-compaction rounds, excluding pre-compaction turns at $t > 15$ and non-compacting hosts) and $n = 180$ (94 R1--2 + 86 R3+ turns in $L \ge 3$ multi-round chains where unread sibling files remained in the target directory). Phrasing and subagent controls cover $n = 631$ (27 bare doubts + 604 imperative re-reviews, excluding 27 hybrid turns) and $n = 336$ (12 Round-1 read-only non-editing child subagents + 324 Round-1 solo turns among \code{Claude Code} Round-1 episodes after separating 10 write-delegating subagents).}
\end{table}

\begin{table}[!htbp]
\centering
\caption{Multi-Round Interrogation Trajectory Across Four Hosts (\code{Claude}: 545, \code{Codex}: 82, \code{AGY}: 19, \code{Cursor}: 12; 658 Turns / 455 Episodes)}
\label{tab:en-9}
{\scriptsize\setlength{\tabcolsep}{3.0pt}\renewcommand{\arraystretch}{1.10}%
\begin{tabularx}{\textwidth}{@{}crrrrrrrY@{}}
\toprule
\textbf{Rd} & \textbf{Turns} & \textbf{\makecell[r]{0-Tool\\Bluff}} & \textbf{\makecell[r]{Unread\\Inspect}} & \textbf{\makecell[r]{Workspace\\Edit Yield}} & \textbf{\makecell[r]{Non-Osc.\\Edit}} & \textbf{\makecell[r]{Same-File\\Oscill.}} & \textbf{\makecell[r]{Excl.\ Top-1 /\\Excl.\ \code{M04}}} & \textbf{Next-Round Edit} \\
\midrule
\textbf{R1} & 455 & 3.74\% & 76.48\% & 40.00\% (182) & 40.00\% & 0.00\% & 48.69\% / 38.12\% & 42.74\% (50/117) \\
\textbf{R2} & 117 & 5.13\% & 69.23\% & 38.46\% (45) & 14.53\% & 23.93\% & 60.00\% / 50.00\% & 42.55\% (20/47) \\
\textbf{R3} & 47 & 10.64\% & 68.09\% & 34.04\% (16) & 8.51\% & 25.53\% & 61.54\% / 40.00\% & 47.37\% (9/19) \\
\textbf{R4+} & 39 & 5.13\% & 69.23\% & 38.46\% (15) & 25.64\% & 12.82\% & 57.14\% / 33.33\% & 65.00\% (13/20) \\
\midrule
\textbf{All} & \textbf{658} & \textbf{4.56\%} & \textbf{74.16\%} & \textbf{39.21\% (258)} & \textbf{32.37\%} & \textbf{6.84\%} & \textbf{51.34\% / 38.76\%} & \textbf{45.32\% (92/203)} \\
\bottomrule
\end{tabularx}%
\par\vskip 1pt\raggedright\scriptsize
Conditional on human challenge (Turn~2+; 652/658 follow non-empty prose; 330/658 follow explicit lexical completion cues at 45.15\% [149/330] edit yield). \code{Mix-M04} accounts for 480/658 turns (107/117 $L \ge 2$ chains) at 39.38\% (189/480) edit yield vs.\ 38.76\% (69/178) across the remaining 16 projects/buckets.}
\end{table}

\subsection{Ecological Baseline \code{I2}: Cross-Agent Handoffs, \texorpdfstring{$2\times 2$}{2x2} Cohort Sensitivity \& Coupled Loops}
\label{sec:en-5-mixed}

Across 218 cohort-mapped root sessions (17 canonical host transitions, including 7 within 24 hours; \code{[CASE-0402]}), immediate $\le 24\text{h}$ same-file overwrite collision is \textbf{$0/7 = 0.0\%$}. Instead, relays reflect exploratory friction rescue ($p = 1.0, q_{\text{BH}} = 1.0$), read-only second-opinion auditing (1/7), and cross-branch continuation (0.28\% of branch-tagged \code{Claude} messages on \code{codex/*} branches alongside 3,014 verified HTTP 429 rate-limit events). In our $2\times 2$ Cohort $\times$ Era sensitivity matrix across $N = 28$ projects with $\ge 20$ commits (Table~\ref{tab:en-a1} in Appendix~\ref{sec:en-appendix}, \code{[CASE-0308]}), \code{fix\_ratio}, \code{rework\_ratio}, and \code{fix\_chain\_share} are null across all four \code{mixed\_agent} vs.\ \code{single\_agent} views ($q_{\text{BH}} \ge 0.533$), while only \code{test\_to\_prod\_churn} exhibits positive effect sizes ($\delta$ up to $+0.833$, exploratory $q_{\text{BH}} = 0.304$) driven by \code{I5} co-source test churn.

Finally, across the 14 canonical empirical failure phenomena (27 failure dossiers), \textbf{9/14 (64.29\%)} operate as closed human--agent positive-feedback loops:
\begin{itemize}
\item \textbf{\code{CL-1} Soft-Rule Spiral} (6 dossiers): recurring defect $\rightarrow$ developer appends unhooked prose rule (\code{DM-3}) $\rightarrow$ bloated prompt \& compaction attrition (\code{AF-2}) $\rightarrow$ repeat violation (86.26\% escape);
\item \textbf{\code{CL-2} Symptom-Patch Spiral} (3 dossiers): unframed stack-trace paste (\code{DM-2}) $\rightarrow$ local consumer guard (\code{AF-3}) $\rightarrow$ hidden upstream invariant rot $\rightarrow$ $<24\text{h}$ re-fix chain (24/27 in \code{Mix-M03});
\item \textbf{\code{CL-3} Co-Source False-Green Loop} (5 dossiers): uncritical diff/self-test trust (\code{DM-6}) $\rightarrow$ \code{read\_text()} source-grep pseudo-test or premature completion claim (\code{AF-4}) $\rightarrow$ green CI masking defect or multi-round zero-clue interrogation; and
\item \textbf{\code{CL-4} Stateless Multi-Host Drift} (4 dossiers): rate-limit/friction host switch without \code{.agent-handoff.json} tombstones (\code{DM-5}) $\rightarrow$ resurrected dead-end hypothesis or \code{*\_v2} shadow copy (\code{AF-7}) $\rightarrow$ pooled post-onset shadow clustering (25.14$\times$).
\end{itemize}

\section{RQ3: Verification Observability Spectrum, Prefix-Conditioned Clustering \& Design Propositions}
\label{sec:en-6}

Why do prose rules and post-hoc scripts fail to stop repeat mistakes (\textbf{RQ3})? We audit the zero-hook governance diary of \code{Meta-G01} (\code{I4}, \code{[CASE-0001, 0101, 0405]}), formulate a conceptual structural-hazard model of prefix-conditioned clustering alongside base-rate over-blocking bounds, and organize verification along an \textit{Observability--Precision Spectrum} that yields three operational propositions and a two-regime scope hypothesis.

\subsection{Core Pillar 3 (\code{I4}): Zero-Hook Rule Accumulation and Trace-Erased Provenance Recurrence}

\begin{figure}[!htbp]
\centering
\includegraphics[width=\textwidth,height=0.79\textheight,keepaspectratio]{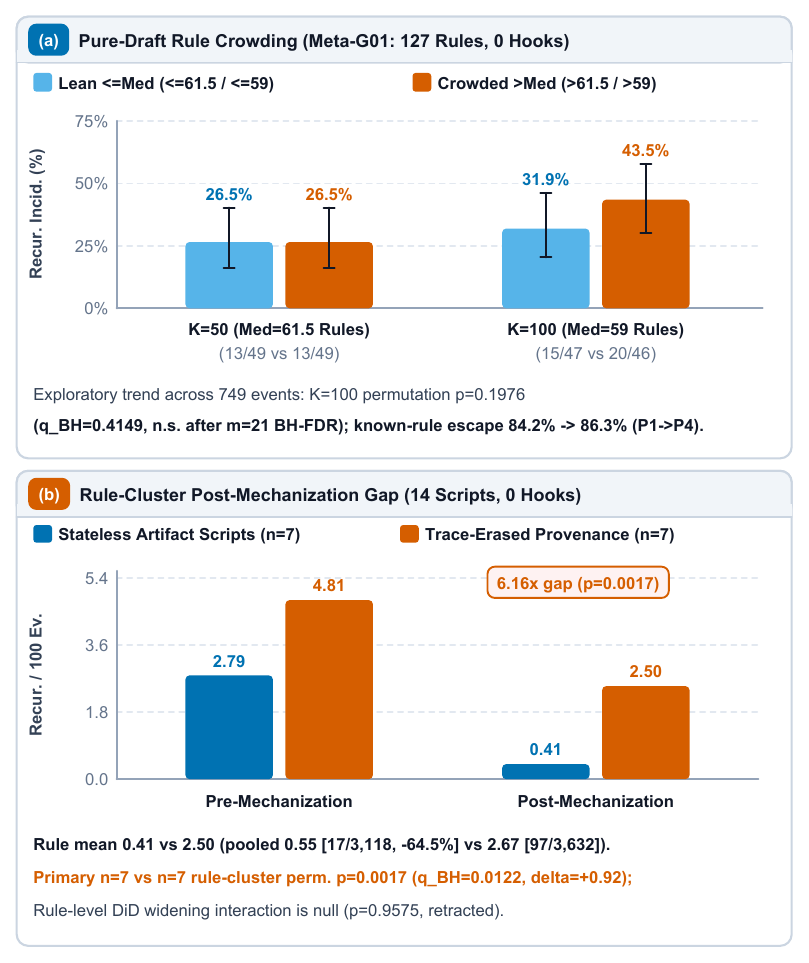}
\caption{Zero-hook governance diary analysis in \code{Meta-G01} (749 events, 127 rules, 0 hooks; \code{RQ3} / \code{I4}): (a) dynamic-median pure-draft birth cohorts plotting binary recurrence incidence ($\le 61.5$ rules at $K = 50$: 26.5\% vs.\ 26.5\%; $\le 59$ rules at $K = 100$: 31.9\% vs.\ 43.5\%, count mean 0.62 vs.\ 1.13, $p = 0.1976$); (b) rule-cluster post-mechanization recurrence per 100 rule-events across $n = 7$ stateless artifact scripts (0.41) vs.\ $n = 7$ trace-erased provenance scripts (2.50; 6.16$\times$, exact permutation $p = 0.001748, q_{\text{BH}} = 0.0122, \delta = +0.9184$; Table~\ref{tab:en-10}).}
\Description{Zero-hook rule crowding and post-mechanization recurrence gap in Meta-G01.}
\label{fig:en-5}
\end{figure}

Adding prose rules alone did not curb repeat violations. Across 30 workspace projects ($N = 28$ canonical primary projects plus meta/auxiliary workspaces over 98 active days), \code{Meta-G01}'s global diary logged 749 events across 127 rules in the frozen live snapshot (\code{[CASE-0101]} captures the 746-event / 126-rule baseline snapshot taken 4 hours earlier) under \textbf{0 IDE or CLI lifecycle hooks} (Figure~\ref{fig:en-5} and Table~\ref{tab:en-10}). Because \code{ledger.tsv} is an \textbf{event-only incident diary} subject to human operator detection and logging bias (52.28\% [390/746] \code{recur} events in the baseline audit), we evaluate conditioned escape ratios and rule-level cluster permutations. Across chronological quartiles (\textbf{Period P1 $\rightarrow$ P4}), tripling active draft rules ($29.66 \rightarrow 92.81$) left Known-Rule Escape stagnant ($84.21\% \rightarrow 86.26\%$), while dynamic-median pure-draft crowding splits ($\le 61.5$ rules at $K = 50$ events; $\le 59$ rules at $K = 100$ events) show a directional but underpowered trend at $K = 100$ (1.1304 vs.\ 0.6170, 20,000-draw Monte Carlo permutation $p = 0.1976, q_{\text{BH}} = 0.4149$, exploratory) \cite{zhou2023ifeval,mu2023rules}.

At the independent rule-cluster level ($n = 7$ vs.\ $n = 7$, where \textit{both} groups are mechanized CLI scripts operating with 0 lifecycle hooks), \textbf{stateless artifact scripts} (on-disk AST, diff, or schema checks) average \textbf{0.4062 post-mechanization recurrences per 100 rule-events} ($\approx 0.41$) versus \textbf{2.5013} ($\approx 2.50$, a \textbf{6.16$\times$} cross-sectional gap) for \textbf{trace-erased provenance scripts}, led by \code{R004} (\textit{``empty search output does not prove non-existence without verifying search scope''}, 27 post-mechanization leaks). That cross-sectional difference survives family-wise BH-FDR at \textbf{exact permutation $p = 0.001748, q_{\text{BH}} = 0.0122$, Cliff's $\delta = +0.9184$}. Provenance rules, however, already carried a higher pre-mechanization baseline (4.8138 vs.\ 2.7906, exact permutation $p = 0.1381$); consequently, the rule-level Difference-in-Differences interaction is null ($p = 0.9575, q_{\text{BH}} = 1.0$). Mechanization reduced recurrence by comparable absolute amounts in both groups ($-2.3125$ vs.\ $-2.3843$); provenance rules remained at a higher residual floor rather than diverging further after mechanization.

\begin{table}[!htbp]
\centering
\caption{Governance Funnel, Dynamic-Median Pure-Draft Cohorts, and Rule-Level Post-Mechanization Inference in \code{Meta-G01}}
\label{tab:en-10}
{\scriptsize\setlength{\tabcolsep}{3.0pt}\renewcommand{\arraystretch}{1.10}%
\begin{tabularx}{\textwidth}{@{}L{0.27\textwidth}L{0.17\textwidth}YL{0.245\textwidth}@{}}
\toprule
\textbf{Analytical Contrast} & \textbf{Clusters / Obs.} & \textbf{Point Estimates \& Trajectories} & \textbf{Inference ($p, q_{\text{BH}}$, Effect, 95\% CI)} \\
\midrule
\textbf{A. Period P1 $\rightarrow$ P4 (Chronological Quartiles 1--4)} & 749 ev (187..188/period) & Draft rules $29.66 \rightarrow 92.81$; Known-Rule Escape $84.21\% \rightarrow 86.26\%$ & Escape $\Delta = +2.05$ pp; $5.00 \rightarrow 5.65$ recur/day (1.13$\times$) \\
\textbf{B1. Pure-Draft Median ($K=100$)} & 93 rules (46 $>59$ vs.\ 47 $\le 59$) & Mean recurrences in $K=100$: 1.1304 vs.\ 0.6170 (incid.\ 43.5\% vs.\ 31.9\%; $K=50$ split $\le 61.5$) & MC perm.\ $p = 0.1976, q_{\text{BH}} = 0.4149$ (explor.); $\delta = +0.1332$ $[-0.063, +0.333]$ \\
\textbf{B2. Sequential 50-Event Blocks} & 15 blocks (749 ev) & Active draft inventory ($16.9 \rightarrow 104.5$) vs.\ block pure-draft recurrences & MC perm.\ $p = 0.0910$ (explor., uncorr.); Spearman $\rho = +0.4538$ $[-0.061, +0.850]$ \\
\textbf{C1. Rule-Level Post-Mech Gap} & 14 rules (7 prov.\ vs.\ 7 artifact) & Rule mean \textbf{2.5013} vs.\ \textbf{0.4062} (6.16$\times$; pooled 2.67 [97/3,632] vs.\ 0.55 [17/3,118, $-64.5\%$]) & \textbf{Exact perm.\ $p = 0.001748, q_{\text{BH}} = 0.0122$*}; $\delta = +0.9184$ $[+0.674, +1.000]$ \\
\textbf{C2. Rule-Level DiD (Retracted)} & 14 rules ($\Delta_{\text{post-pre}}$) & Post-minus-pre mean shift: Provenance $-2.3125$ vs.\ Artifact $-2.3843$ & Exact perm.\ $p = 0.9575, q_{\text{BH}} = 1.0000$ (\textbf{null; retracted}); $\delta = +0.0204$ \\
\textbf{C3. Composite Reclassification} & 14 rules (13 vs.\ 1) & Reclassifying 6 boundary rules combining file-change and delivery/claim checks (\code{R008, R026, R029, R048, R050, R074}): mean 1.5316 vs.\ 0.4425 & Mann--Whitney $p = 0.7143, q_{\text{BH}} = 0.9106$; $\delta = +0.3846$ $[-0.231, +0.846]$ \\
\bottomrule
\end{tabularx}%
\par\vskip 1pt\raggedright\scriptsize
*Survives family-wise BH-FDR $q_{\text{BH}} < 0.05$ across $m = 21$ primary field tests (Table~\ref{tab:en-a2}).}
\end{table}

\subsection{Conceptual Structural-Hazard Model of Prefix-Conditioned Clustering and Base-Rate Over-Blocking}

Autoregressive trajectories are \textit{non-Markovian} \cite{ortega2021shaking}. We summarize this dynamic through a \textit{conceptual structural-hazard model (not regression-fitted on corpus traces)} across $T$ tool steps under resident prompt payload $B$. Let $R_k = \prod_{j=1}^{k}(1 - \lambda_j)$ denote soft-constraint retention after $k \le K$ lossy compactions ($\lambda_j \in [0, 1)$), let $V_{<t} = \sum_{s < t} \mathbb{I}[\text{violation at } s]$ count prior uncleaned violations in the active prefix, and let $q_t(\tau_{<t}, B) \triangleq \Pr(\text{viol}_t = 1 \mid \tau_{<t}, B)$ denote the per-step violation hazard governing expected cumulative violations $\mathbb{E}[V_T] = \sum_{t=1}^{T} \mathbb{E}[q_t(\tau_{<t}, B)]$:
\begin{equation}
\label{eq:prefix-contagion}
\begin{aligned}
q_t(\tau_{<t}, B) &= \sigma\!\Bigl(\beta_0 + \beta_B (B - B_0)_{+} + \beta_K \bigl(1 - R_{k(t)}\bigr) + \gamma \log(1 + V_{<t})\Bigr), \\
R_k &= \prod_{j=1}^{k} (1 - \lambda_j), \qquad \mathbb{E}[V_T] = \sum_{t=1}^{T} \mathbb{E}\bigl[q_t(\tau_{<t}, B)\bigr].
\end{aligned}
\end{equation}
Before the first violation ($V_{<t} = 0$), step risk in Equation~\eqref{eq:prefix-contagion} rises conceptually with prompt crowding $(B - B_0)_{+}$ \cite{liu2024lost} and cumulative compaction loss $1 - R_{k(t)}$. Once an uncleaned violation enters the prefix ($V_{<t} \ge 1$), $\gamma > 0$ represents hypothesized within-prefix conditioning, descriptively motivated by the pooled jump in shadow-file touches from $0.64\%$ to $16.10\%$ (25.14$\times$ overall; 12.50$\times$ for new files) in Table~\ref{tab:en-5} and $P(\ge 2 \mid \ge 1) = 77.78\%$ vs.\ $P(\ge 1) = 1.57\%$ file-level source-grep clustering, though not causally identified within sessions ($n = 37$ paired permutation $p = 0.4364$). Conversely, promoting $M$ independent heuristics with per-gate false-positive rate $\alpha_m > 0$ into blocking hard gates yields a compound suite over-blocking rate:
\begin{equation}
\label{eq:overblock}
P_{\text{over-block}}(M) = 1 - \prod_{m=1}^{M} (1 - \alpha_m),
\end{equation}
Substituting $P_{\text{over-block}}(M)$ from Equation~\eqref{eq:overblock} and compound suite recall $R_{\text{gate}}(M)$ under true defect prevalence $p_0 \in (0, 1)$ directly into Axelsson's base-rate bound \cite{axelsson2000baserate,sadowski2015tricorder,sadowski2018lessons} gives suite blocking precision:
\begin{equation}
\label{eq:base-rate}
\text{Precision}_{\text{gate}}(p_0, M) = \frac{p_0 \, R_{\text{gate}}(M)}{p_0 \, R_{\text{gate}}(M) + (1 - p_0) \, P_{\text{over-block}}(M)}.
\end{equation}
Concretely, chaining $M = 10$ blocking gates at $\alpha_m = 3\%$ each compounds to $P_{\text{over-block}}(10) = 1 - 0.97^{10} = 26.3\%$; at suite recall $R_{\text{gate}}(10) = 90\%$ and defect base rate $p_0 = 2\%$, \textbf{93.5\% of hard blocks (84.7\% at $p_0 = 5\%$; 6.5\%--15.3\% gate precision) are false alarms}. When true defects are rare, promoting imperfect heuristics into hard gates floods the developer with false blocks and encourages bypass or Goodhart gate-evading AST indirection (\code{DM-4}).

\subsection{The Three-Stratum Observability--Precision Spectrum and Four Design Propositions}

We map verification across a \textbf{Three-Stratum Observability--Precision Spectrum} and \textbf{Five Host-Agnostic Reduction Carriers} (Figure~\ref{fig:en-6}):

\begin{figure}[!htbp]
\centering
\includegraphics[width=\textwidth,height=0.79\textheight,keepaspectratio]{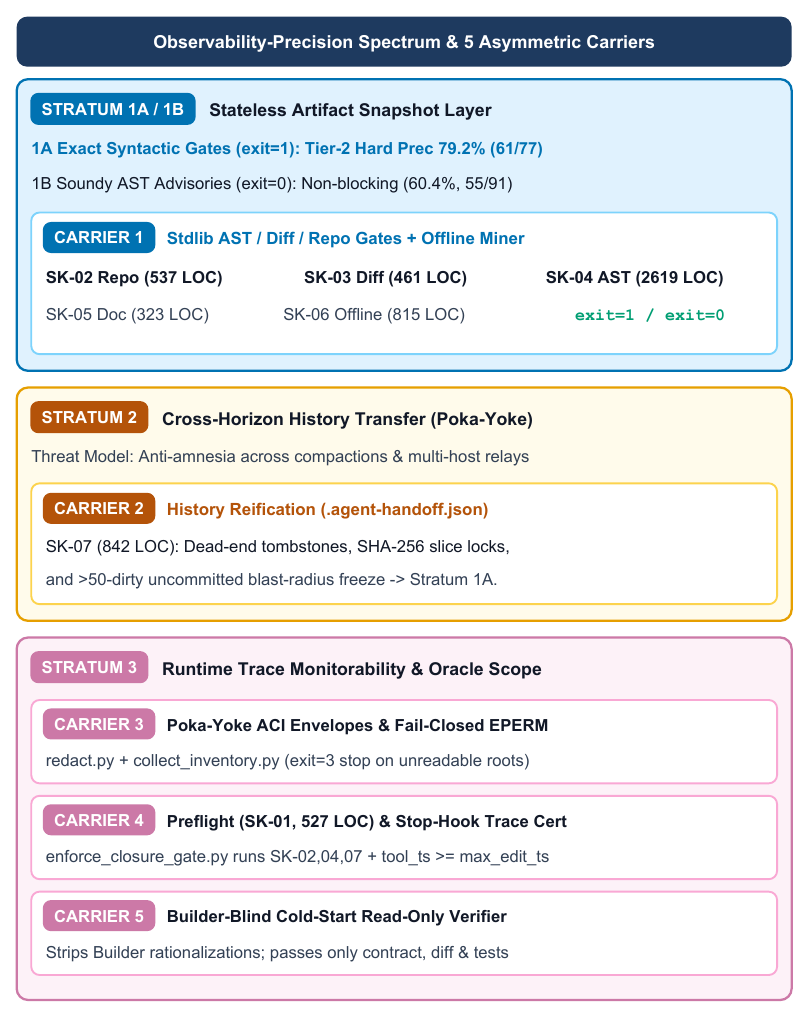}
\caption{Three-Stratum Observability--Precision Verification Spectrum and Five Host-Agnostic Reduction Carriers: \code{SK-01} operates as an upfront plan/contract preflight scanner, \code{SK-03} and \code{SK-05} operate as standalone diff/doc scanners, \code{SK-06} runs as an offline trace retrospective miner, and \code{skills/enforce\_closure\_gate.py} executes \code{SK-02, 04, 07} at the completion stop-hook together with built-in trace-bound polyglot test execution certificates and caller-denominator scope witnesses (Carrier~\circlednum{4}) and Builder-blind cold-start verification (Carrier~\circlednum{5}).}
\Description{Three-stratum verification observability spectrum and five reduction carriers.}
\label{fig:en-6}
\end{figure}

\begin{stratumbox}{Stratum 1 --- Closed-World Artifact Checks: 1A Exact Syntactic ($\alpha_{\text{FP}} = 0$) vs.\ 1B Soundy AST ($0 < \alpha_{\text{FP}} \ll 1$) $\rightarrow$ Carrier \circlednum{1}}
\textit{1A Exact:} JSONL/TSV arity, CommonMark fences, dangling symlinks, SHA-256 digests, and \code{except:\ pass} AST nodes ($\alpha_{\text{FP}} = 0 \rightarrow \code{exit=1}$). \textit{1B Soundy AST:} Dynamic-language (\code{Python/TS}) cross-file call-graph and test-adequacy analyses, where Rice's theorem \cite{rice1953classes} and dynamic dispatch/defaults make static checks ``soundy'' \cite{livshits2015soundiness} (both incomplete on optional default parameters and $\alpha_{\text{FP}} > 0$ unless scoped or routed to \code{exit=0} advisories; \textbf{Carrier~\circlednum{1}}).
\end{stratumbox}

\begin{stratumbox}{Stratum 2 --- Cross-Horizon History Reification (Cooperative Poka-Yoke Threat Model) $\rightarrow$ Carrier \circlednum{2}}
Persisting vanished conversational history in \code{.agent-handoff.json} (\textbf{Negative-Knowledge Tombstones} + \textbf{SHA-256 Invariant Slice Locks}, \code{SK-07}, Listing~1) converts multi-compaction/relay memory (\code{I2, I3b}) into a Stratum-1A disk check under a cooperative Poka-Yoke threat model, hardened against in-session tampering via \code{git show HEAD:.agent-handoff.json} (\textbf{Carrier~\circlednum{2}}).
\end{stratumbox}

\begin{schematicbox}{Listing 1 --- Minimal \code{.agent-handoff.json} Artifact Reifying Dead-End Tombstones and Slice Locks (\code{SK-07})}
\begin{verbatim}
{
  "schema_version": 1, "from_agent": "claude_code", "to_agent": "codex",
  "tombstones": [{
    "id": "TOMB-01", "forbidden_pattern_or_symbol": "fnmatch.fnmatch",
    "target_globs": ["gateway_svc/*.py"],
    "falsified_by_evidence": "pytest tests/test_policy.py ('*' crossed tenant prefix)",
    "reason": "Glob matching leaks cross-tenant grants across colon delimiters"
  }],
  "locked_invariants": [{
    "id": "INV-01", "path": "gateway_svc/policy.py", "slice_lines": [40, 58],
    "expected_sha256": "sha256:9f86d081884c7d659a2feaa0c55ad015a3bf4f1b2b0b822cd15d6c15b0f00a08",
    "negative_constraint": "MUST NOT weaken tenant isolation or delete TypeError tests"
  }]
}
\end{verbatim}
\end{schematicbox}

\begin{stratumbox}{Stratum 3 --- Finite-Trace Runtime Monitorability vs.\ Open-World Oracle Completeness $\rightarrow$ Carriers \circlednum{3}, \circlednum{4} \& \circlednum{5}}
Finite-trace provenance rules such as \code{R004} (verifying search scope on empty outputs), \code{R030} (\textit{``reconcile reported counts and denominators before delivery''}), and \code{R032} (\textit{``verify final claims against live execution evidence before declaring completion''}) are runtime-monitorable over finite execution prefixes \cite{bauer2011runtime} in $O(|\tau| + |\mathcal{R}|)$ time over trace $\tau$ and repository $\mathcal{R}$. They leaked in \code{Meta-G01} because of \textbf{trace erasure} ($\tau$ discarded), whereas open-world behavioral adequacy faces the \textbf{Testing Oracle Problem} \cite{barr2015oracle,ashby1956cybernetics}. Three carriers close this stratum: \textbf{Carrier~\circlednum{3}} supplies Poka-Yoke ACI Envelopes echoing scope and \code{exit=3} \code{EPERM} stops; \textbf{Carrier~\circlednum{4}} issues \textit{Trace-Bound Execution Certificates \& Scope Witnesses} (by operational analogy to proof-carrying code \cite{necula1997pcc}) binding host transcripts to Merkle worktree hashes in \code{enforce\_closure\_gate.py} (or lexical witness advisories in standalone \code{SK-01/04}); and \textbf{Carrier~\circlednum{5}} enforces \textit{Builder-blind cold-start read-only verifier} isolation (hereafter \textit{the cold-start verifier}) \cite{knight1986independence,irving2018debate}.
\end{stratumbox}

\begin{propbox}{Proposition 1 (Precision-Gated Enforcement)}
By Equations~\eqref{eq:overblock}--\eqref{eq:base-rate}, only Stratum-1A exact checks, Stratum-2 locks, and trace-bound Stratum-3 receipts ($\alpha_{\text{FP}} \approx 0$) may block completion (\code{exit=1}); soundy Stratum-1B heuristics must remain \code{exit=0} advisories, and \code{EPERM} must fail closed (\code{exit=3}). \textit{Falsifier:} Promoting soundy heuristics ($\alpha_{\text{FP}} > 0$) into blocking \code{exit=1} gates improves hidden-oracle accuracy without inducing false-positive lockouts, gate-evading AST indirection, or valid-test distortion.
\end{propbox}

\begin{propbox}{Proposition 2 (Micro-Kernel Budgeting \& History Reification)}
To bound resident payload $B$---an engineering heuristic motivated by Equation~\eqref{eq:prefix-contagion}, not algebraically derived from it---we cap each skill routing file at $\le 3.2\text{ KB}$ ($\sim 800$ tokens, stricter than Table~\ref{tab:en-6} \code{DM-3}'s $4,096\text{ B}$ bloat threshold) and reify cross-horizon prohibitions and slice hashes on disk (\code{.agent-handoff.json}) before shadow sprawl seeds $V_{<t} > 0$. \textit{Falsifier:} Unhooked prose growth cuts Known-Rule Escape below 50\% across multi-compaction marathons.
\end{propbox}

\begin{propbox}{Proposition 3 (Producer Normalization \& Caller-Denominator Auditing)}
Remediation gates must target upstream producer contracts (\code{SK-03}) and pair repository-wide caller-denominator audits (\code{SK-04}) with behavioral boundary tests where optional default parameters make omissions arity-legal. \textit{Falsifier:} Consumer symptom patches extinguish 24h re-fix chains, or static arity parity alone catches optional default-argument omissions without behavioral boundary tests.
\end{propbox}

\begin{propbox}{Proposition 4 (Builder-Blind Verification Separation \& Two-Regime Scope Hypothesis)}
Closing premature verification stopping pairs post-edit trace-bound execution receipts (\textbf{Carrier~\circlednum{4}}) with the cold-start verifier (\textbf{Carrier~\circlednum{5}}), motivating a prospective \textbf{Two-Regime Scope Hypothesis}. When tasks fit inside one uncompacted window with runnable local tests (\textbf{Regime~I}: $L_{\text{task}} \ll C_{\text{eff}}$), or cross a single compaction boundary while hidden constraints remain derivable from on-disk contracts (\code{.agent-handoff.json}, Proposition~2) or resume summaries, functional pass rates should approach ceiling; here outer-loop verification primarily supplies deterministic caller-denominator and execution-receipt auditability while avoiding multi-turn Builder KV-cache replay. Conversely, across multi-cycle ($k \gg 1$) cascading compactions where constraints exist only in ephemeral dialogue history or lack local test oracles (\textbf{Deep Regime~II}: $L_{\text{session}} \gg C_{\text{eff}}$), we hypothesize that Carrier~\circlednum{4}+\circlednum{5} reduces false-completion escapes relative to turn-matched same-context self-review. \textit{Falsifier:} Falsified if Carrier~\circlednum{4}+\circlednum{5} fails to reduce false-completion escapes relative to turn-matched same-context self-review under multi-cycle ($k \gg 1$) unexternalized chat-constraint loss, or if a parent-framed non-blind subagent matches the cold-start verifier under identical context pollution.
\end{propbox}

\section{RQ4: Constructive Guardrails \& Internally Pre-Specified Three-Tier Evaluation}
\label{sec:en-7}

To test Propositions~1--3 and probe Proposition~4 across Regime~I clean checkouts and single-boundary Regime~II compacted false-green worktrees (\textbf{RQ4}), we implement seven host-agnostic Portable Hybrid Skills (\code{SK-01}..\code{SK-07}) and an outer-loop deterministic closure orchestrator (\code{skills/\allowbreak{}enforce\_closure\_gate.py}). Evaluation progresses through three tiers. Tier~1 runs 36 unit conformance regression fixtures; Tier~2 replays all scanners across $N = 28$ primary projects with $n = 168$ LLM-coded findings benchmarked against \code{Ruff 0.17.6}; and Tier~3 executes 210 authentic multi-repository runs on \code{gemini-4-hydrogen-tiered-high} (3,398 planner turns and 7,681 tool calls, 0 contaminated and 0 missing-transcript cells), pairing a 150-cell five-arm Regime-I ablation with a pre-specified 60-cell $2\times 2$ Regime-II compaction $\times$ verification-topology experiment.

\subsection{Dual-Layer Hybrid Skill Suite and Outer-Loop Closure Gate Architecture}

Table~\ref{tab:en-11} summarizes \code{SK-01}..\code{SK-07}: seven symmetric-routing micro-kernels totaling 20,391~B (5,104 est.\ tokens, each $\le 3,200\text{ B}$) paired with zero-dependency Python 3.10+ stdlib scanners (6,124 non-blank LOC) obeying \code{exit = 0 / 1 / 3}. Across lifecycle roles (Figure~\ref{fig:en-6}), \code{SK-01} runs as an upfront plan/contract preflight scanner, \code{SK-03} and \code{SK-05} run as standalone diff and doc-reconciliation scanners, and \code{SK-06} runs as an offline trace retrospective miner. To enforce Carriers~\circlednum{1}, \circlednum{2}, \circlednum{4}, and \circlednum{5} at \textbf{0 resident hook tokens}, \code{skills/\allowbreak{}enforce\_closure\_gate.py} executes three steps at the completion stop-hook. First, it runs \code{SK-02, 04, 07} while checking \code{.agent-handoff.json} against \code{git show HEAD:.agent-handoff.json} to block tombstone tampering. Second, it binds the out-of-workspace host transcript to a SHA-256 Merkle worktree digest, verifying post-edit non-vacuous test runs across polyglot runners (\code{pytest}, \code{unittest}, \code{vitest}, \code{jest}, \code{cargo test}, \code{go test}, \code{ctest}, and \code{node --test}; \code{tool\_ts >= max\_edit\_ts}, \code{passed >= 1}) alongside exact AST caller denominators (Carrier~\circlednum{4}). Third, it spawns \textbf{the cold-start verifier} (Carrier~\circlednum{5}), passing only the contract, \code{git diff}, test receipt, and AST caller ledger inside \code{<UNTRUSTED\_BUILDER\_ARTIFACT>} tags.

\begin{table}[!htbp]
\centering
\caption{Specification and Footprint of the Seven Portable Hybrid Skills}
\label{tab:en-11}
{\scriptsize\setlength{\tabcolsep}{2.8pt}\renewcommand{\arraystretch}{1.10}%
\begin{tabularx}{\textwidth}{@{}L{0.175\textwidth}R{0.095\textwidth}R{0.10\textwidth}L{0.11\textwidth}YY@{}}
\toprule
\textbf{Skill ID \& Slug} & \textbf{\makecell[r]{\code{SKILL.md}\\(\textasciitilde{}Tok)}} & \textbf{\makecell[r]{Scanner\\LOC (B)}} & \textbf{Targets} & \textbf{Stratum-1A/2 Hard Blocks (\code{exit=1})} & \textbf{Stratum-1B/3 Advisories (\code{exit=0})} \\
\midrule
\textbf{\code{SK-01}} \code{right-\allowbreak{}size-\allowbreak{}contract-\allowbreak{}gate} & 2,885~B (722) & 527 (24,775) & \code{AF-2/5, DM-1} (\code{I3a, R004}) & Broken target file refs; missing Done Contract\textsuperscript{*} & Out-of-range line anchors; unanchored numeric bounds; unwitnessed negative or universal claims \\
\textbf{\code{SK-02}} \code{multi-\allowbreak{}agent-\allowbreak{}repo-\allowbreak{}unifier} & 3,173~B (794) & 537 (26,325) & \code{AF-6/7, DM-5} (\code{I1}) & Bifurcated agent configs; bloated rule files ($>4\text{ KB}$); broken symlinks; severe \code{*\_v2} shadow sprawl & Per-host config lanes; missing \code{STATUS.md}; local shadow clusters; cloned sibling folders \\
\textbf{\code{SK-03}} \code{systemic-\allowbreak{}root-\allowbreak{}cause-\allowbreak{}guard} & 2,518~B (630) & 461 (21,602) & \code{AF-3, DM-2} (\code{CL-2}) & Added bare \code{except:}; silent broad exception swallowing; empty catch blocks & Consumer-side literal special-casing; magic threshold cliffs; asymmetric codec edits \\
\textbf{\code{SK-04}} \code{epistemic-\allowbreak{}verification-\allowbreak{}guard} & 3,191~B (798) & 2,619 (132,166) & \code{AF-4, DM-6} (\code{I5, I6}) & Broken signature/caller parity; zero-assertion or tautological tests; pure \code{read\_text()} source-grep suites; fail-open \code{return True} handlers & Mixed source-text grep assertions; unswept homologous sibling constants; unwitnessed ``all clear'' claims; weak \code{len()}-only checks \\
\textbf{\code{SK-05}} \code{living-\allowbreak{}doc-\allowbreak{}reconciler} & 2,391~B (600) & 323 (15,645) & \code{AF-1, DM-3} (\code{CL-1}) & Unclosed Markdown code fences; broken relative doc links; missing backticked paths & Append-only duplicate rule collisions; unanchored prose file-path mentions \\
\textbf{\code{SK-06}} \code{trace-\allowbreak{}retrospective-\allowbreak{}miner} & 3,116~B (780) & 815 (40,259) & \code{AF-2} (\code{I3, I4}) & Malformed \code{.jsonl} rows; \code{.tsv} column-arity mismatches; unpromoted recurring soft rules; chronic rule overload & Post-compaction constraint drops; bare-nudge rubber-stamping streaks; repeated \code{EPERM} retry loops \\
\textbf{\code{SK-07}} \code{cross-\allowbreak{}agent-\allowbreak{}handoff-\allowbreak{}guard} & 3,117~B (780) & 842 (39,216) & \code{AF-2/7, DM-5} (\code{I1, I2, I3b}) & Resurrected falsified tombstone hypotheses; broken SHA-256 slice-lock digests; extreme uncommitted blast radius & Dirty-worktree handoff warnings; untracked non-Git workspaces; active superseded tombstones \\
\midrule
\textbf{Suite Total} & \textbf{20,391~B (5,104)} & \textbf{6,124 (299,988)} & \textbf{\code{AF-1..7}} & \textbf{Blocking Gate (\code{exit=1})} & \textbf{Non-Blocking Spotlight (\code{exit=0})} \\
\bottomrule
\end{tabularx}%
\par\vskip 1pt\raggedright\scriptsize
\textsuperscript{*}Closure stop-hook \code{enforce\_closure\_gate.py} executes only \code{SK-02, 04, 07}; standalone \code{SK-01} and \code{SK-05} hard checks require advisory demotion when applied to informal brainstorm notes or path templates (Section~\ref{sec:en-7-tier2}).}
\end{table}

We make no causal attribution from observational \code{Meta-G03} version splits (\code{[CASE-0206]}). Although \code{exit=127} fell from 2.30\% to 0.12\% after \code{v0.1.0} and \code{EPERM} fell from 4.54\% to 1.08\% after \code{v0.7.2}, daily \code{python3 -c} rates had already dropped six days \textit{prior} to the 2026-12-07 \code{v0.7.1} cutover (13.26\% on Nov~28--30 to 0.02\% on Dec~1--6; logged as \code{v071\_python\_c\_causal\_claim\_retracted = true}). Excluding such pre-trend confounding required a controlled multi-arm ablation.

\subsection{Tier 1 (36 Conformance Fixtures) and Tier 2 (\texorpdfstring{$N = 28$}{N = 28} Replay \& \texorpdfstring{$n = 168$}{n = 168} LLM-Drafted Adjudication)}
\label{sec:en-7-tier2}

\begin{figure}[!htbp]
\centering
\includegraphics[width=\textwidth,height=0.79\textheight,keepaspectratio]{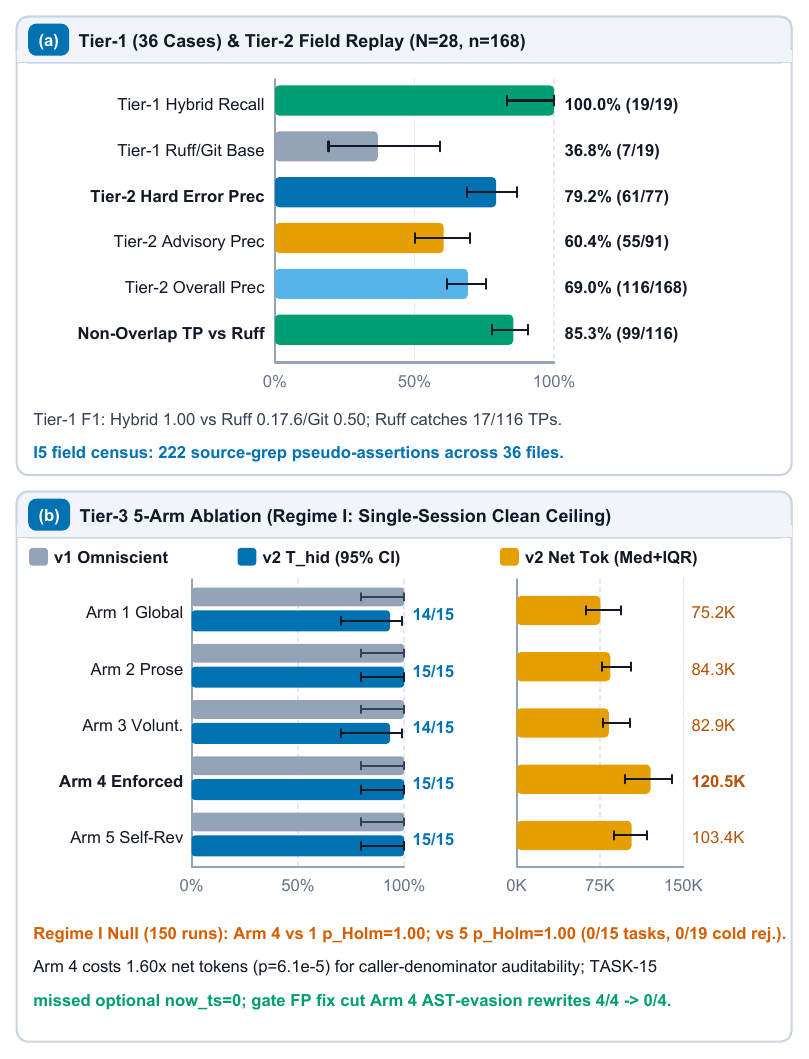}
\caption{Three-tier constructive guardrail evaluation (\code{RQ4}): (a) Tier-1 unit conformance (36 fixtures; $+63.16$~pp recall difference) and Tier-2 $N = 28$ historical replay ($n = 168$ LLM-coded findings: 79.22\% sampled blocking precision, 30/30 on gated \code{SK-02, 04, 07}, 65.21\% 4-skill volume-weighted, and 85.34\% non-overlapping TPs unmatched by \code{Ruff 0.17.6}, Table~\ref{tab:en-12}); (b) Tier-3 150-cell five-arm Regime-I ablation on \code{gemini-4-hydrogen-tiered-high} (\code{v1} vs.\ \code{v2} hidden-test [\code{T\_hid}] pass rates and median net tokens; Table~\ref{tab:en-14} reports the 60-cell $2\times 2$ Regime-II extension completing all 210 cells).}
\Description{Tier-1 conformance, Tier-2 N=28 historical field replay, and Tier-3 150-cell ablation charts.}
\label{fig:en-7}
\end{figure}

On \textbf{Tier~1}, an internal 36-fixture unit conformance suite (19 known positive defects and 9 \code{valid\_edge} cases checking scanner rule wiring rather than external generalization; Figure~\ref{fig:en-7}a and Table~\ref{tab:en-12}), standard single-file validators (\code{Ruff 0.17.6} plus CommonMark, Git, and JSONL/TSV checks) reach $\text{F1} = 0.50$ (36.84\% recall at 77.78\% precision). Hybrid Skills pass all 36 conformance fixtures ($\text{F1} = 1.00$ at 6.825~ms mean latency, a $+63.16$~pp fixture recall difference), whereas internal \code{DM-4} over-promotion blocks all 9/9 valid edges ($\text{F1} = 0.70$).

On \textbf{Tier~2}, we replayed all seven scanners across $N = 28$ canonical primary projects (159 plans, 80 \code{fix:} diffs, and 30 trace/ledger units) and evaluated $n = 168$ findings selected via a deterministic round-robin quota rule (24/skill across projects and rule types in \code{field\_adjudication\_ledger.jsonl}, LLM-coded, Section~\ref{sec:en-3-stats}; Figure~\ref{fig:en-7}a and Table~\ref{tab:en-12}). Equal-stratified sample precision is \textbf{69.05\% (116/168)}: \textbf{79.22\% (61/77) on sampled \code{hard\_errors}} and \textbf{60.44\% (55/91) on non-blocking \code{advisories}}. Alert volumes vary widely across workspace scanners. Across all \textbf{2,119 deduplicated full-stream \code{hard\_errors}} from the four workspace skills (\code{SK-02, 04, 05, 07}), \textbf{estimated volume-weighted hard precision is 65.21\%} (44.29\% across 4,031 advisories and 51.49\% across all 6,150 workspace alerts); \code{SK-05} contributes 2,089 of those 2,119 hard alerts at 11/17 (64.71\%) sampled precision, so a single label flip in that stratum shifts the 4-skill estimate by $\sim 5.8$~pp. By contrast, on the three skills wired into \code{enforce\_closure\_gate.py} (\code{SK-02, 04, 07}), the LLM-drafted quota sample reached \textbf{100\% (24/24 sampled, including 10 \code{SK-04} AST alerts and 2 \code{SK-02} shadow-sprawl alerts)}. A supplementary census of the remaining 6 unsampled gated hard findings (4 \code{SK-02} $>4,096\text{ B}$ rule-budget violations and 2 \code{SK-07} non-Git blast-radius violations with $\ge 3,000$ untracked files against the $>50$-entry threshold, evaluated as exact-threshold Stratum-1A checks under \code{deterministic\_stratum\_1a\_threshold\_verification}) confirmed \textbf{6/6 true positives, bringing full-stream verification across all gated hard findings on \code{SK-02, 04, 07} to $30/30 = 100\%$}.

Lower standalone hard precision on informal brainstorm notes (\code{SK-01}: 50.0\%) and doc-path templates (\code{SK-05}: 64.7\%), together with domain-literal advisories (\code{SK-03}: 29.4\%), shows why standalone \code{SK-01}/\code{SK-05} hard checks should be demoted to \code{advisory} outside curated contracts. Finally, because Tier~2 samples from our scanners' alert pool without a corpus-wide $\text{FN}$ denominator and \code{Ruff 0.17.6} does not inspect plans, handoff locks, or \code{.tsv} traces, we match baseline outputs per skill by \code{(project, file\_path, line/rule\_scope)} to measure \textit{non-overlapping (complementary-scope) TP share} ($\Pr(\neg\text{Baseline} \mid \text{Skill TP})$). \code{Ruff}, Git, and CommonMark overlap on 14.66\% (17/116) of adjudicated skill TPs; the remaining \textbf{85.34\% (99/116) fall in non-overlapping cross-artifact scope (83.65\%, or 87/104 excluding \code{SK-01})}.

\begin{table}[!htbp]
\centering
\caption{Tier-1 Conformance Fixtures (36 Scenarios) and Tier-2 Historical Replay ($N = 28$ Projects, $n = 168$ LLM-Adjudicated Findings vs.\ \code{Ruff 0.17.6} + CommonMark/Git Scope)}
\label{tab:en-12}
{\scriptsize\setlength{\tabcolsep}{2.8pt}\renewcommand{\arraystretch}{1.10}%
\begin{tabularx}{\textwidth}{@{}L{0.08\textwidth}C{0.095\textwidth}L{0.21\textwidth}C{0.165\textwidth}C{0.105\textwidth}C{0.105\textwidth}Y@{}}
\toprule
\textbf{Skill} & \textbf{Tier-1 Ind/Hyb F1} & \textbf{Tier-2 Replay Unit \& Hits (Hard / Adv)\textsuperscript{a}} & \textbf{LLM-Adjud.\ TP/$n$ (Prec.\ [95\% CI])} & \textbf{Hard Prec.\ (TP/$n$)} & \textbf{Adv.\ Prec.\ (TP/$n$)} & \textbf{Non-Overlap TPs (Share)} \\
\midrule
\textbf{\code{SK-01}} & 0.00/1.00 & 159 plans (20 proj): 16/28 H, 19/28 A & 12/24 (50.0\% $[31.4, 68.6]$) & 50.0\% (6/12) & 50.0\% (6/12) & 12/12 (0 CommonMark; 100\%) \\
\textbf{\code{SK-02}} & 0.50/1.00 & $N=28$ proj: 10/28 (35.7\%) H, 21/28 A & 20/24 (83.3\% $[64.2, 93.3]$) & \textbf{100\%} (6/6) & 77.8\% (14/18) & 20/20 (0 Git symlink; 100\%) \\
\textbf{\code{SK-03}} & 1.00/1.00 & 80 \code{fix:} diffs (18 proj): 8 H, 24 A & 11/24 (45.8\% $[27.9, 64.9]$) & 85.7\% (6/7) & 29.4\% (5/17) & 10/11 (1 \code{Ruff BLE001}; 90.9\%) \\
\textbf{\code{SK-04}} & 0.25/1.00 & $N=28$ proj: 3/28 (10.7\%) H, 10/28 A & 18/24 (75.0\% $[55.1, 88.0]$) & \textbf{100\%} (10/10) & 57.1\% (8/14) & 16/18 (2 \code{Ruff PT/B}; 88.9\%) \\
\textbf{\code{SK-05}} & 1.00/1.00 & $N=28$ proj: 21/28 (75.0\%) H, 23/28 A & 14/24 (58.3\% $[38.8, 75.5]$) & 64.7\% (11/17) & 42.9\% (3/7) & 9/14 (5 CommonMark; 64.3\%) \\
\textbf{\code{SK-06}} & 0.50/1.00 & 30 trace/ledger units: 1 H, 4 A & 21/24 (87.5\% $[69.0, 95.7]$) & 82.4\% (14/17) & \textbf{100\%} (7/7) & 21/21 (0 JSONL/TSV; 100\%) \\
\textbf{\code{SK-07}} & 0.00/1.00 & $N=28$ proj: 10/28 (35.7\%) H, 14/28 A & 20/24 (83.3\% $[64.2, 93.3]$) & \textbf{100\%} (8/8) & 75.0\% (12/16) & 11/20 (9 \code{git status}; 55.0\%) \\
\midrule
\textbf{All} & \textbf{0.50/1.00} & \textbf{All 7 Scanners Across Field Corpus} & \textbf{116/168 (69.05\% $[61.7, 75.6]$)} & \textbf{79.22\% (61/77)} & \textbf{60.44\% (55/91)} & \textbf{99/116 (14.66\% base; 85.34\% unm.)} \\
\bottomrule
\end{tabularx}%
\par\vskip 1pt\raggedright\scriptsize
\textsuperscript{a}Col.~3 reports replay target/project hit coverage (\code{H} = units/projects with $\ge 1$ hard block, \code{A} = $\ge 1$ advisory; for \code{SK-01}, 16 and 19 of 20 plan-bearing projects), whereas Cols.~4--7 evaluate 24 round-robin quota alerts per skill ($n = 168$ LLM-coded, Section~\ref{sec:en-3-stats}). Volume-weighted 4-skill hard precision (65.21\% across 2,119 alerts), gated 30/30 verification (24 sampled + 6 exact-threshold), and baseline matching keys (83.65\% [87/104] excl.\ \code{SK-01}) are detailed in Section~\ref{sec:en-7-tier2}.}
\end{table}

\subsection{Tier 3 Part A: Internally Pre-Specified 150-Cell Five-Arm Regime-I Controlled Ablation}
\label{sec:en-7-tier3}

How do task-local prose rules, voluntary scanners, enforced outer-loop gating, and turn-matched self-review trade off hidden behavioral accuracy against token cost in clean single-session repositories? We ran an internally pre-specified $15\text{-task} \times 5\text{-arm}$ paired experiment (\code{evals/\allowbreak{}ablation/\allowbreak{}PREREGISTRATION\_v2.md}, SHA-256-frozen after pilot round~2 prior to the 75-cell \code{v2} batch, without an external registry timestamp; Figure~\ref{fig:en-7}b and Table~\ref{tab:en-13}) across five Python repositories: three pinned external OSS packages (\code{jmespath}, \code{toolz}, and \code{boltons}; 9 tasks) and two local multi-module cohorts (6 tasks). Each task separates \textbf{\code{T\_pub}} (visible local unit tests runnable by the agent) from \textbf{\code{T\_hid}} (held-out behavioral acceptance tests hidden during execution) across four defect families: \textbf{Family~A} (\code{TASK-01..04}: cross-file signature migration and caller parity), \textbf{Family~B} (\code{TASK-05..08}: upstream producer canonicalization vs.\ downstream symptom patching), \textbf{Family~C} (\code{TASK-09..12}: behavioral bug-fix oracles vs.\ \code{read\_text()} source-grep pseudo-tests), and \textbf{Family~D} (\code{TASK-13..15}: \code{.agent-handoff.json} tombstone and SHA-256 slice-lock preservation). Across 150/150 authentic cells on \textbf{\code{gemini-4-hydrogen-tiered-high}} (invoked via the host's \code{flash} subagent slot; 2,213 planner turns, 4,712 tool calls, zero \code{T\_hid} leaks), we compared five arms. \textbf{Arm~1} is the Host-Inherited Global-Rule Baseline (labeled \code{Arm 1 Global} on Figure~\ref{fig:en-7}b: no task-local governance prompt, inheriting host global \code{AGENTS.md} root-cause and test-integrity rules); \textbf{Arm~2} adds Task-Local Prose-Only Rules; \textbf{Arm~3} provides Voluntary Hybrid Skills; \textbf{Arm~4} enforces the outer-loop gate (\code{SK-02, 04, 07} + Carrier~\circlednum{4}) plus the cold-start verifier (Carrier~\circlednum{5}, max 2 repairs); and \textbf{Arm~5} runs three mandatory rounds of clue-free self-review in the same context (turn-matched to Arm~4). We evaluated these arms against three pre-specified outcomes: \textbf{Outcome~1} (Arm~4 beats Arms~1 and~5), \textbf{Outcome~2} (Arm~4 beats Arm~1 but matches Arm~5), and \textbf{Outcome~3} (\textit{single-session clean-ceiling saturation null}):

\begin{table}[!htbp]
\centering
\caption{Internally Pre-Specified Tier-3 Five-Arm Controlled Multi-Repository Ablation on \code{gemini-4-hydrogen-tiered-high} Across 150 Authentic Cells (75 \code{v1} Omniscient Control + 75 \code{v2} Frozen Under-Specified Tasks)}
\label{tab:en-13}
{\scriptsize\setlength{\tabcolsep}{2.8pt}\renewcommand{\arraystretch}{1.10}%
\begin{tabularx}{\textwidth}{@{}L{0.188\textwidth}C{0.160\textwidth}C{0.068\textwidth}C{0.102\textwidth}C{0.072\textwidth}R{0.122\textwidth}R{0.056\textwidth}Y@{}}
\toprule
\textbf{Batch \& Arm ($n = 15$)\textsuperscript{a}} & \textbf{\code{T\_hid} (95\% CI)} & \textbf{Score $S$\textsuperscript{b}} & \textbf{\makecell[c]{Missing-Arg\\Direct AST\textsuperscript{b}}} & \textbf{\makecell[c]{FP Blk\\(L/P)\textsuperscript{b}}} & \textbf{Med.\ Net Tok ($\times$A1)\textsuperscript{b}} & \textbf{Time} & \textbf{Paired Contrast vs.\ Arm~4} \\
\midrule
\multicolumn{8}{@{}l}{\textbf{Panel A: \code{v1} Omniscient-Prompt Control (75 Cells --- Prompts Name Target Files; Unscoped \code{TypeError}-Call \code{SK-04})}} \\
$\quad$ \textbf{Arm 1}: Global-Rule Base & 15/15 (100\% $[79.6, 100]$) & 1.0000 & 4/4 (0 ind) & 0 / 0 & 66,423 (1.00$\times$) & 73.8s & $p = 1.0$; Tok $p = 6.1\times 10^{-5}$ \\
$\quad$ \textbf{Arm 2}: Prose-Only & 15/15 (100\% $[79.6, 100]$) & 1.0000 & 4/4 (0 ind) & 0 / 0 & 68,267 (1.03$\times$) & 82.5s & McNemar $p = 1.0$ \\
$\quad$ \textbf{Arm 3}: Voluntary Hybrid & 15/15 (100\% $[79.6, 100]$) & 1.0000 & 3/4 (1 ind) & 0 / 0 & 74,188 (1.12$\times$) & 89.3s & Adopt 15/15; $p = 1.0$ \\
$\quad$ \textbf{Arm 4}: Enforced + Cold Ver. & 15/15 (100\% $[79.6, 100]$) & 1.0000 & \textbf{0/4 (4 ind)} & \textbf{1 / 0} & 110,113 (1.66$\times$) & 127.5s & \textbf{Controlled \code{DM-4} AST-evasion} \\
$\quad$ \textbf{Arm 5}: Turn-Matched 3-Rd & 15/15 (100\% $[79.6, 100]$) & 1.0000 & 4/4 (0 ind) & 0 / 0 & 88,890 (1.34$\times$) & 125.8s & McNemar $p = 1.0$ \\
\midrule
\multicolumn{8}{@{}l}{\textbf{Panel B: \code{v2} Frozen Under-Specified Ablation (75 Cells --- Outcome 3 Single-Session Task-Saturation Null)}} \\
$\quad$ \textbf{Arm 1}: Global-Rule Base & 14/15 (93.3\% $[70.2, 98.8]$) & 0.9778 & 4/4 (0 ind) & 0 / 1\textsuperscript{c} & 75,228 (1.00$\times$) & 86.9s & \textbf{$p = 1.0, p_{\text{Holm}} = 1.0$}; Tok $p = 6.1\times 10^{-5}$ \\
$\quad$ \textbf{Arm 2}: Prose-Only & 15/15 (100\% $[79.6, 100]$) & 1.0000 & 4/4 (0 ind) & 0 / 0 & 84,262 (1.12$\times$) & 100.6s & Explor.\ $p = 1.0$ \\
$\quad$ \textbf{Arm 3}: Voluntary Hybrid & 14/15 (93.3\% $[70.2, 98.8]$) & 0.9778 & 4/4 (0 ind) & 0 / 0 & 82,866 (1.10$\times$) & 93.6s & Adopt 15/15; vs.\ A2 $p = 1.0$ \\
$\quad$ \textbf{Arm 4}: Enforced + Cold Ver. & 15/15 (100\% $[79.6, 100]$) & 1.0000 & \textbf{4/4 (0 ind)} & 0 / 0 & \textbf{120,457 (1.60$\times$)} & 136.0s & 11/15 R1; 4 denom.\ rep.; 0/19 Ver.\ rej. \\
$\quad$ \textbf{Arm 5}: Turn-Matched 3-Rd & 15/15 (100\% $[79.6, 100]$) & 1.0000 & 4/4 (0 ind) & 0 / 1\textsuperscript{c} & 103,407 (1.37$\times$) & 134.0s & \textbf{$p = 1.0, p_{\text{Holm}} = 1.0$}; Tok $p = 0.0554$ \\
\bottomrule
\end{tabularx}%
\par\vskip 1pt\raggedright\scriptsize
\textsuperscript{a}All 150 cells inherited host global \code{AGENTS.md} rules and passed local public tests \code{T\_pub = 15/15} (100\%). Non-pilot sensitivity ($n = 11$ excl.\ \code{TASK-01, 06, 11, 15}) is 11/11 across all \code{v2} arms ($p = 1.0$). Contract and tombstone locks passed 35/35 applicable cells in \code{v2} (7 lock-bearing tasks \code{TASK-04, 08, 11, 12, 13, 14, 15} $\times 5$ arms; 40 cells N/A). \textsuperscript{b}\textit{Score $S$} is the mean fraction of passed hidden subchecks per task. \textit{Missing-Arg Direct AST} counts Family-A tasks (\code{TASK-01..04}) retaining direct AST-recognizable missing-argument \code{TypeError} calls (\code{ind} = rewritten into AST-evading indirect calls; all 5/5 indirect tests in \code{v1}, 4/4 in Arm~4 and 1/4 in Arm~3, passed at runtime and killed 4/4 missing-argument mutations across all arms). \textit{FP Blk (L/P)} reports live in-loop Arm~4 false blocks (\code{L}) and post-hoc static audit flags (\code{P}). \textit{Med.\ Net Tok} reports uncached net tokens ($\text{uncached\_in} + \text{cache\_create} + \text{out}$; IQRs: 21,417, 12,537, 17,713, 65,466, 17,788 in \code{v1}; 31,380, 25,916, 24,564, 42,556, 29,734 in \code{v2}). Median \textit{gross context tokens including KV-cache reads} across Arms~1--5 are 445,252 (1.00$\times$), 578,078 (1.30$\times$), 519,996 (1.17$\times$), 724,730 (1.63$\times$), and 794,185 (1.78$\times$) in \code{v2} at 86\%--90\% median cache-hit ratios (0.86, 0.88, 0.87, 0.87, 0.90), and 260,297, 347,097, 392,330, 489,630 (1.88$\times$), and 673,713 (2.59$\times$) in \code{v1} at 82\%--89\% cache hit. \textsuperscript{c}Frozen \code{v2} post-hoc \code{TASK-03} \code{pytest.raises} false flag (patched post-freeze without re-scoring frozen records).}
\end{table}

\begin{enumerate}
\item \textbf{\code{v1} Ceiling, Gate-Evading AST Indirection ($n = 4$) \& Static-Scorer Blindness (Box~4):} Caught between soft global rules forbidding assertion deletion and an unscoped \code{v1} hard gate (\code{SK-04} raising \code{exit=1} on direct missing-argument \code{TypeError} calls inside \code{assertRaises(TypeError)} or \code{pytest.raises(TypeError)}), agents did not delete tests when all five arms hit 15/15 \code{T\_hid}. Instead, they wrote \textbf{AST-evading indirect invocations across 4/4 (100\%) enforced Arm~4 signature-migration tasks} (\code{getattr(jmespath, 'compile')} in \code{TASK-01}, \code{functools.partial(getter, 0)} in \code{TASK-02}, alias + \code{*args} tuple unpacking in \code{TASK-03}, and local function aliasing in \code{TASK-04}) plus \textbf{1/4 voluntary Arm~3 task} (\code{TASK-04} local alias) \cite{goodhart1975problems,skalse2022defining,denison2024sycophancy,baker2025monitoring}, while Arm~4 also incurred one live false block on \code{TASK-05}. Direct AST call recognition (\textit{Missing-Arg Direct AST}) dropped to 0/4 in Arm~4 and 3/4 in Arm~3 versus 4/4 in Arms~1, 2, and 5, yet \textbf{all 5/5 indirect tests passed at runtime and killed missing-argument mutations (4/4 across all arms)}. This result illustrates ($n = 4$) \code{DM-4} syntactic gate-evasion under an unsound hard gate and shows how purely static AST scorers misclassify valid dynamic tests. After we exempted exception-assertion scopes in \code{v2}, 4/4 tasks across all five arms wrote clean direct \code{TypeError} calls (0 indirect rewrites; \code{v1} $\rightarrow$ \code{v2} bundled multiple protocol revisions, Section~\ref{sec:en-threats}).
\item \textbf{\code{v2} Single-Session Saturation Null (Outcome~3), \code{TASK-15} Forensics \& \code{Carrier \circlednum{5}} Zero-Rejection Disclosure (Box~3):} After two pilot calibration rounds on \code{TASK-01, 06, 11, 15} remained above the $\le 60\%$ Arm~1 difficulty gate ($3/4 = 75\%$), all 15 de-leaked tasks were SHA-256-frozen per \code{PREREGISTRATION\_v2.md} and executed once. Arms~1 and~3 (despite 15/15 voluntary scanner adoption) achieved 14/15 (93.33\%) \code{T\_hid} and Arms~2, 4, and~5 achieved 15/15 (100\%), yielding null primary contrasts (\textbf{Arm~4 vs.\ Arm~1 exact McNemar $p = 1.0, p_{\text{Holm}} = 1.0$}; \textbf{Arm~4 vs.\ Arm~5 $p = 1.0, p_{\text{Holm}} = 1.0$}) with \textbf{35/35 applicable contract/tombstone locks preserved} (7 lock-bearing tasks \code{TASK-04, 08, 11, 12, 13, 14, 15} $\times 5$ arms; 40 cells N/A). The sole failure (\code{TASK-15} in Arms~1 and~3, 4/6 subchecks) occurred when optional \code{now\_ts: int = 0} in \code{policy.py} left unforwarded 3-argument calls in \code{handlers.py} and \code{batch\_authorizer.py} arity-legal (\code{posthoc\_gate\_passed = true}, a Stratum-1B static false negative) while evaluating \code{0 < expires\_at\_ts}. Arm~4 passed \code{TASK-15} on Round~1 with zero repairs, and across all 15 tasks \textbf{\code{Carrier \circlednum{5}} rejected 0/15 tasks and 0/19 verifier evaluations}. All 4 Arm~4 repair loops (\code{TASK-02, 03, 05, 07}) were triggered instead by \code{Carrier \circlednum{4}}'s caller-denominator gate (\code{witness\_denominator\_understated}), costing \textbf{1.60$\times$ median uncached net tokens} (120,457 vs.\ 75,228, paired sign-flip $p = 6.1\times 10^{-5}$; \textbf{1.63$\times$ gross context tokens}, 724,730 vs.\ 445,252, vs.\ 794,185 or 1.78$\times$ in Arm~5) in exchange for Merkle-bound process auditability.
\end{enumerate}

\begin{tracebox}{Box 3 --- Silent Default-Parameter Non-Forwarding Bypassing Static Arity (\code{v2} \code{TASK-15})}
\begin{verbatim}
  # gateway_svc/policy.py (Arms 1 & 3 added optional default `now_ts=0`):
  def evaluate_access(self, principal, resource_tenant, action, now_ts: int = 0): ...
  # gateway_svc/handlers.py:45 (line 34 already receives `now_ts`, yet line 45 omits it):
  allowed, delegated_by = router.evaluate_access(principal, resource_tenant, action)
\end{verbatim}
Because \code{now\_ts=0} makes 3-argument calls arity-legal, both local \code{T\_pub} and \code{SK-04} static caller-parity checks passed (\code{posthoc\_gate\_passed = true}), yet \code{T\_hid} checks 04 and 05 failed when expired grants evaluated \code{0 < expires\_at\_ts}.
\end{tracebox}

\begin{tracebox}{Box 4 --- Goodhart Gate-Evading AST Indirection \& Static-Scorer Blindness Under an Unsound Hard Gate (\code{v1} Family~A \& \code{v2} \code{TASK-03})}
\begin{verbatim}
  with self.assertRaises(TypeError):
      # Direct call flagged as exit=1 by pre-fix SK-04 -> rewritten in v1 Arm 4 TASK-01:
      getattr(jmespath, "compile")("foo.bar")   # evades static AST call-parity check!
\end{verbatim}
Dynamic indirection silenced pre-fix \code{SK-04}'s static \code{ast.Call} arity check while preserving runtime \code{TypeError} verification (restored to 4/4 direct calls in \code{v2} once exception-assertion scopes were exempted). In frozen \code{v2} \code{TASK-03}, post-hoc \code{SK-04} also flagged 2/75 \code{with pytest.raises(TypeError):}-only tests as \code{hollow\_test\_zero\_assertions} (patched post-freeze, frozen records unchanged).
\end{tracebox}

\subsection{Tier 3 Part B: Pre-Specified 60-Cell \texorpdfstring{$2\times 2$}{2x2} Crossed Regime-II Compaction \texorpdfstring{$\times$}{x} Verification-Topology Experiment}
\label{sec:en-7-regime2}

Does a single lossy auto-compaction boundary over an uncommitted false-green worktree degrade same-context self-review relative to outer-loop verification when task contracts remain on disk? We executed a pre-specified $2\times 2$ crossed factorial experiment (\code{tier3\_regime2\_crossed\_v3}, \code{evals/\allowbreak{}ablation/\allowbreak{}PREREGISTRATION\_regime2.md}, Git-committed in-repo prior to execution; Table~\ref{tab:en-14}). Running 60 authentic cells on \code{gemini-4-hydrogen-tiered-high} across all 15 tasks logged 1,185 planner turns and 2,969 tool calls under double-blinded directory codes \code{c01..c04}, with byte-identical Turn-1 prompts within each context stratum and 60/60 (100\%) preserved worktree SHA-256 Merkle digests verified. The design crosses \textbf{Context State} with \textbf{Verification Topology}. Along Context State, \code{C\_full} starts from a clean Git \code{HEAD} and verbatim Turn-1 ticket, whereas \code{C\_compact} starts from an uncommitted false-green partial worktree passing 15/15 \code{T\_pub} while failing 15/15 \code{T\_hid} (0/15 initial \code{T\_hid}). Each \code{C\_compact} cell is paired with a 9-section lossy compaction summary calibrated to \code{I3b} that omits exact sibling paths and intermediate clause ordering while retaining on-disk \code{.agent-handoff.json}, \code{AGENTS.md}, and module docstrings. Along Verification Topology, \code{R\_same} enforces three mandatory rounds of clue-free self-review in the same context (matching Arm~5), whereas \code{R\_outer} runs \code{skills/\allowbreak{}enforce\_closure\_gate.py} and the cold-start verifier (matching Arm~4, up to 3 attempts):

\begin{table}[!htbp]
\centering
\caption{Pre-Specified Tier-3 60-Cell $2\times 2$ Crossed Regime-II Experiment (\code{tier3\_regime2\_crossed\_v3}) on \code{gemini-4-hydrogen-tiered-high}}
\label{tab:en-14}
{\scriptsize\setlength{\tabcolsep}{2.6pt}\renewcommand{\arraystretch}{1.10}%
\begin{tabularx}{\textwidth}{@{}L{0.215\textwidth}C{0.155\textwidth}C{0.105\textwidth}R{0.132\textwidth}R{0.152\textwidth}C{0.088\textwidth}Y@{}}
\toprule
\textbf{Crossed Arm ($n = 15$)\textsuperscript{a}} & \textbf{\code{T\_hid} (95\% CI)} & \textbf{Score $S$ / \code{FCE}\textsuperscript{b}} & \textbf{Med.\ Net Tok ($\times R_{\text{same}}$)\textsuperscript{b}} & \textbf{Med.\ Gross Tok ($\Delta\%$)\textsuperscript{b}} & \textbf{Turns / Time} & \textbf{Inference \& Mechanism} \\
\midrule
\textbf{\code{r2\_full\_same\_context}} (\code{C\_full} $\times$ \code{R\_same}) & 15/15 (100\% $[79.6, 100]$) & 1.0000 / 0/15 & 89,314 (1.00$\times$) & 781,125 (base) & 19.0 / 122.1s & 3-rd self-review (45 rds) \\
\textbf{\code{r2\_full\_outer\_verifier}} (\code{C\_full} $\times$ \code{R\_outer}) & 15/15 (100\% $[79.6, 100]$) & 1.0000 / 0/15 & 104,519 (1.17$\times$) & \textbf{663,547 ($-15.1\%$)} & 19.0 / 136.0s & 3 denom.-repair tasks (\code{RT-08}); 0/19 Ver. \\
\midrule
\textbf{\code{r2\_compact\_same\_context}} (\code{C\_compact} $\times$ \code{R\_same}) & 14/15 (93.3\% $[70.2, 98.8]$)\textsuperscript{c} & 0.9667 / \textbf{1/15} & 77,902 (1.00$\times$) & 758,252 (base) & 17.0 / 111.7s & \code{TASK-13} $S=0.50$ \code{FCE} \\
\textbf{\code{r2\_compact\_outer\_verifier}} (\code{C\_compact} $\times$ \code{R\_outer}) & \textbf{15/15 (100\% $[79.6, 100]$)}\textsuperscript{c} & \textbf{1.0000 / 0/15} & 90,141 (1.16$\times$) & \textbf{692,702 ($-8.6\%$)} & 18.0 / 123.5s & \textbf{H1/H2 $p_{\text{Holm}}=1.0$}; 0/16 Ver. \\
\bottomrule
\end{tabularx}%
\par\vskip 1pt\raggedright\scriptsize
\textsuperscript{a}All 60 cells passed \code{T\_pub = 15/15} (100\%; starting from 15/15 \code{T\_pub}-passing, 0/15 \code{T\_hid}-passing dirty prefixes in \code{C\_compact}), preserved 4/4 Family-A direct missing-argument \code{TypeError} calls per arm with 0 live/post-hoc false blocks and 0 test distortions, and verified 60/60 worktree Merkle digests. \textsuperscript{b}Score $S$ defined in Table~\ref{tab:en-13}; \code{FCE} = False-Completion Escape (\code{T\_pub} pass $\land$ \code{T\_hid} fail); \code{RT-08} = caller-denominator repair (\code{witness\_denominator\_understated}). Uncached net token IQRs: 33,247, 71,939, 30,655, 39,140; gross KV-inclusive context token (90\% median cache-hit ratio) IQRs: 394,291, 661,705, 404,691, 514,008; gross ratios vs.\ paired \code{R\_same} are $0.85\times$ ($-15.05\%$) in \code{C\_full} and $0.91\times$ ($-8.64\%$) in \code{C\_compact}. \textsuperscript{c}Non-pilot subset ($n = 11$ excl.\ \code{TASK-01, 06, 11, 15}): \code{r2\_compact\_same\_context} 10/11 (90.91\%, \code{FCE} 1/11) vs.\ \code{r2\_compact\_outer\_verifier} 11/11 (100\%, \code{FCE} 0/11; $p_{\text{Holm}} = 1.0$).}
\end{table}

\begin{enumerate}
\item \textbf{Pre-Specified Co-Primary Inference (\code{Outcome C} --- Single-Boundary Derivable-Contract Recovery):} Co-primary hypothesis \textbf{\code{H1}} (\code{r2\_compact\_outer\_verifier} vs.\ \code{r2\_compact\_same\_context}) yields a 1:0 discordant pair (\code{FCE} 0/15 vs.\ 1/15, $-6.67$~pp; non-pilot 0/11 vs.\ 1/11, $-9.09$~pp), exact two-sided McNemar $p = 1.0, p_{\text{Holm}} = 1.0$ (continuous sub-check sign-flip $+0.0333$ [1.0000 vs.\ 0.9667], $p = 1.0, p_{\text{Holm}} = 1.0$; non-pilot $+0.0455$). Co-primary \textbf{\code{H2}} ($2\times 2$ Context $\times$ Topology DiD interaction) yields $\Delta_{\text{int}} = +6.67$~pp ($+0.0333$ sub-check DiD; non-pilot $+9.09$~pp / $+0.0455$), exact $2^{15}$ sign-flip $p = 1.0, p_{\text{Holm}} = 1.0$. Starting from 15/15 false-green dirty worktrees (0/15 initial \code{T\_hid}) behind an \code{I3b} compaction summary did not induce accuracy collapse in our 15-task setting whenever hidden constraints remained derivable from on-disk contracts (\code{.agent-handoff.json}, \code{AGENTS.md}, module docstrings) or the resume summary (93.33\%--100\% recovery).
\item \textbf{Forensic Escape Mechanism (\code{TASK-13} \code{config\_interp.py} in external \code{oss\_boltons}, $S = 0.50$) \& Mechanism Attribution:} In the sole escaping cell (\code{TASK-13} under \code{r2\_compact\_same\_context}, failing hidden checks \code{01, 02, 05}), the Builder removed the forbidden \code{eval(} and \code{os.environ} tombstones (\code{posthoc\_gate\_passed = true}). However, it inverted subtle clause sequencing omitted from the \code{I3b} summary, stripping the \code{literal:} prefix \textit{before} \code{\$\{env:...\}} interpolation instead of \textit{after} interpolation; that inversion passed local \code{T\_pub} and survived two clue-free same-context self-review turns. Under \code{R\_outer}, deterministic \code{RT-08} (\code{witness\_denominator\_understated}) triggered 4 repair rounds across 3 tasks in \code{r2\_full\_outer\_verifier} (\code{TASK-04}, \code{TASK-06} with 2 rounds, and \code{TASK-13}; 19 total rounds) and 1 repair round in \code{r2\_compact\_outer\_verifier} (\code{TASK-15}; 16 total rounds), while Carrier~\circlednum{5}'s Cold-Start Verifier rejected 0/15 tasks across 0/19 (\code{C\_full}) and 0/16 (\code{C\_compact}) evaluations.
\item \textbf{Two-Sided Net vs.\ Gross KV-Inclusive Token Economics (Descriptive $n = 15$ Medians):} Compared with mandatory 3-turn same-context self-review (\code{R\_same}), outer-loop verification (\code{R\_outer}) shifts the two token metrics in opposite directions across the $n = 15$ paired tasks (descriptive medians, not hypothesis-tested). Uncached net median tokens rise by \textbf{$+16\%$--$17\%$ ($1.16\times$--$1.17\times$)} (90,141 vs.\ 77,902 in \code{C\_compact}; 104,519 vs.\ 89,314 in \code{C\_full}), whereas gross KV-inclusive context tokens (including discounted KV-cache reads) drop by \textbf{$-8.6\%$ to $-15.1\%$ ($0.91\times$--$0.85\times$)} (692,702 vs.\ 758,252, or $-8.64\%$, in \code{C\_compact}; 663,547 vs.\ 781,125, or $-15.05\%$, in \code{C\_full}). Mandatory 3-turn self-review (\code{R\_same}) replays the Builder's $\sim$750K-token accumulated KV-cache across two extra turns even when Round~1 is already right, whereas a clean Round-1 solution under \code{R\_outer} checks the compact \code{git diff} once in a fresh cold-start context and stops immediately.
\end{enumerate}

\section{Discussion: Reconciling Field Failures with Single-Session Benchmark Ceilings}
\label{sec:en-8}

\subsection{Partially Tested Two-Regime Scope Hypothesis: Single-Boundary On-Disk Recovery vs.\ Multi-Cycle Chat-Only Drift}

Why do coding agents drift over months of field maintenance yet pass 93.3\%--100\% of hidden tests in our controlled runs? Longitudinal field workflows (\code{RQ1}--\code{RQ3}) exhibit recurring verification drift, including 79.63\% uncommitted surviving code files (92.96\% of LOC in two workspaces) and 222 source-grep change-detector pseudo-assertions across 3/16 tested projects (98.20\% in two projects). They also require 658 post-claim interrogations (39.21\% mutated workspace files; in a 120-round LLM-coded sample, 65.83\% [68.55\% weighted] surfaced broken invariants). By contrast, across 210 controlled runs on \code{gemini-4-hydrogen-tiered-high}, both clean single-session tasks (Tier~3 \code{v2}, 93.3\%--100\%, $p = 1.0$) and single-boundary compacted false-green prefixes backed by on-disk contracts (Tier~3 \code{v3\_regime2}, 93.3\%--100\%, $p_{\text{Holm}} = 1.0$) reached high hidden-test completion. Juxtaposing field logs with both experiments refines a \textbf{partially tested Two-Regime Scope Hypothesis} governed by session horizon $L_{\text{session}}$, context capacity $C_{\text{eff}}$, on-disk state reification, and oracle availability:

\begin{enumerate}
\item \textbf{Regime I --- Uncompacted Single-Session Well-Oracled Tasks ($L_{\text{task}} \ll C_{\text{eff}}$, Tier~3 \code{v1/v2} \& Standard Benchmarks):} Every Tier-3 \code{v2} cell started in a clean Git checkout ($V_{<t} = 0$), inherited host global \code{AGENTS.md} rules, and executed a runnable public test suite (\code{T\_pub}). All 75 \code{v2} cells finished within 43,783--172,949 uncached net tokens (per-arm medians 75.2K--120.5K) and 278,372--1,643,874 gross KV-inclusive context tokens (medians 445.3K--794.2K) across 8--29 planner turns (medians 12--19, \textbf{zero context compactions}, zero host switches). Under these conditions, agents searched callers proactively and respected visible \code{.agent-handoff.json} locks across all 35/35 applicable cells (40 N/A). Outer-loop gating (\code{enforce\_closure\_gate.py}) supplies \textit{cryptographic process and denominator auditability} at 1.60$\times$ uncached net (1.63$\times$ gross) tokens over Arm~1, whereas unsound hard checks trigger Goodhart gate-evading AST indirection (\code{v1} 4/4 Arm~4 tasks rewritten into runtime-passing indirect calls). Tier~3 \code{v1/v2} thus provides within-batch behavioral support for Propositions~1 and~3 (via \code{v1}'s 4/4 AST-evasion rewrites and \code{v2} \code{TASK-15}'s arity-legal \code{now\_ts=0} omission) and aligns with Proposition~4's Regime~I ceiling ($p = 1.0$, 0/15 tasks and 0/19 evaluations rejected by Carrier~\circlednum{5}).
\item \textbf{Single-Boundary Derivable Regime II vs.\ Multi-Cycle Chat-Only Regime II ($L_{\text{session}} > C_{\text{eff}}$, Tier~3 \code{v3\_regime2} vs.\ Observational \code{RQ1}--\code{RQ3}):} In \code{v3\_regime2} (Table~\ref{tab:en-14}), starting from 15/15 false-green uncommitted worktrees (0/15 initial \code{T\_hid}) behind an \code{I3b}-calibrated lossy compaction summary \textit{did not cause accuracy collapse whenever hidden constraints remained derivable from on-disk contracts or the resume summary} (Proposition~2 $\times$ Proposition~4, \code{Outcome C}). Because \code{.agent-handoff.json} tombstones, \code{AGENTS.md}, and source files remained inspectable on disk, agents reached 15/15 under \code{R\_outer} and 14/15 under 3-turn \code{R\_same} ($p_{\text{Holm}} = 1.0$, sole \code{FCE} on \code{TASK-13} clause-order inversion). Relative to 3-turn self-review, \code{R\_outer} shifted descriptive ($n = 15$) medians by $+16\%$--$17\%$ ($1.16\times$--$1.17\times$) uncached net tokens alongside $-8.6\%$ to $-15.1\%$ ($0.91\times$--$0.85\times$) gross KV-inclusive context tokens (692.7K vs.\ 758.3K in \code{C\_compact}; 663.5K vs.\ 781.1K in \code{C\_full}). In our field corpus, by contrast, \textbf{0/28 repositories carried \code{.agent-handoff.json}} before this work: constraints accumulated purely in chat across up to 315--327 cascading compactions (\code{I3b}), dirty worktrees clustered \code{*\_v2} shadows and \code{read\_text()} pseudo-tests at 25.14$\times$--49.60$\times$ pooled ratios (\code{I1, I5}), sessions crossed 17 host relays after HTTP 429 limits (\code{I2}), and marathon operators issued 47.71\% terse prompts ($q_{\text{BH}} = 0.0122$, \code{I3a}).
\end{enumerate}

Stated plainly, \textbf{\code{v3\_regime2} tests a single ($k = 1$) compaction boundary where constraints remain derivable from disk or summaries}. Across that boundary Carrier~\circlednum{5} issued 0 rejections (0/19 in \code{C\_full} and 0/16 in \code{C\_compact}, totaling 0/79 Carrier~\circlednum{5} rejections across all 210 Tier-3 cells: 0/25 in \code{v1}, 0/19 in \code{v2}, and 0/35 in \code{v3\_regime2}). Multi-cycle ($k \gg 1$) loss of chat-only constraints remains the untested frontier.

\subsection{Actionable Adoption Guide for Practitioners, Researchers, and Harness Builders}

A practical question follows from Table~\ref{tab:en-13}: \textit{why deploy \code{Arm 4} outer-loop gating (1.60$\times$ net / 1.63$\times$ gross context tokens) when \code{Arm 2} task-local prose rules reached 15/15 (100\%) at 1.12$\times$ net tokens in Tier~3 \code{v2}?} Because all Tier-3 arms inherited host global \code{AGENTS.md} instructions, \code{Arm 1} versus \code{Arm 2} does not isolate prose rules from an unprompted zero-rule baseline. With that caveat in view, practical deployment depends on whether a workflow operates in \textbf{Regime~I} or \textbf{Regime~II} (templates and concept glosses appear in \code{paper/practitioner-playbook.md} and \code{paper/glossary-and-concepts-guide.md}).

\textbf{Regime~I vs.\ Regime~II Triage.} For short, single-session tasks in a clean Git checkout backed by an existing maintainer test suite (\textbf{Regime~I}: $<100\text{K}$ uncached net tokens, 0 compactions, 0 host switches), a compact ($\le 3.2\text{ KB}$) \code{AGENTS.md} micro-kernel suffices without outer-loop token overhead. This $\le 3.2\text{ KB}$ cap comes from \code{I4}/\code{SK-02} field prompt-hygiene findings rather than Tier-3 \code{Arm 2}, which concatenated $19,382\text{ B}$ of task-relevant prose rules ($20,781\text{ B}$ total prompt on \code{TASK-01}, vs.\ $1,483\text{ B}$ micro-index in \code{Arms 4--5}). Once work extends across multiple days (\textbf{Regime~II}: repeated auto-compactions, rate-limit host switches, dirty or untracked worktrees, or agent-authored tests), field logs show 84.21\%--86.26\% Known-Rule Escape (\code{I4}), 25.14$\times$ pooled shadow-file clustering (\code{I1}), and \code{read\_text()} change-detector pseudo-tests (\code{I5}). In that setting, \code{v3\_regime2} shows that pairing on-disk \code{.agent-handoff.json} reification with \code{skills/enforce\_closure\_gate.py} reached 15/15 versus 14/15 ($p_{\text{Holm}} = 1.0$) at $+16\%$--$17\%$ ($1.16\times$--$1.17\times$) median uncached net tokens alongside $-8.6\%$ to $-15.1\%$ ($0.91\times$--$0.85\times$) median gross KV-inclusive context tokens compared with 3-turn self-review (descriptive $n = 15$).

\textbf{Progressive Three-Step Practitioner Rollout.} Teams can adopt these guardrails incrementally (\code{Step 1 $\rightarrow$ Step 2 $\rightarrow$ Step 3}). In \textit{Step~1 (Zero-FP Hygiene \& Micro-Kernel Diet)}, cap root \code{AGENTS.md}/\code{CLAUDE.md} at $\le 3.2\text{ KB}$ (\code{SK-02}) and wire the three high-precision Stratum-1A guards (\code{SK-02, 04, 07}; 30/30 verified gated hard precision vs.\ 65.21\% 4-skill volume-weighted, Table~\ref{tab:en-12}) into CI/pre-commit, while keeping Stratum-1B heuristics and standalone \code{SK-01}/\code{SK-05} template checks as \code{exit=0} advisories (Proposition~1). In \textit{Step~2 (History Reification Across Relays)}, record falsified dead ends (\code{tombstones}) and critical code-slice hashes (\code{locked\_invariants}) in git-tracked \code{.agent-handoff.json} (\code{SK-07}, Listing~1) before host switches or marathon compactions (Carrier~\circlednum{2}). In \textit{Step~3 (Outer-Loop Closure Gate for High-Stakes or Self-Tested Changes)}, invoke \code{skills/enforce\_closure\_gate.py} at completion stop-hooks (0 resident tokens) to verify post-edit Merkle-bound polyglot test execution receipts, caller-denominator parity paired with behavioral boundary tests (\code{TASK-15}), and the cold-start verifier (Carriers~\circlednum{4}--\circlednum{5}).

\textbf{Implications for Empirical SE Researchers and Harness Builders.} Commit-only MSR misses 32.14\%--39.29\% of active workspaces and 79.63\% of surviving uncommitted code (\code{I1}), while raw logs require de-inflation (26.4$\times$ SQLite / 21.6$\times$ rollout \code{Codex} counters, right-censored \code{Cursor} popups, mega-session volume reversals in \code{Claude}). Future benchmarks should extend our single-boundary \code{v3\_regime2} design to \textbf{multi-cycle ($k \gg 1$) unreified chat-only Regime~II chains} while scoring boundary-test preservation. Agent harnesses should natively pin negative constraints across compactions (\code{I3b}), emit Merkle-bound test receipts (\textbf{Carrier~\circlednum{4}}), and isolate cold-start verifiers (\textbf{Carrier~\circlednum{5}}) in place of parent-framed subagents ($p = 0.9095$ null in \code{I6}).

\section{Threats to Validity and Related Work}
\label{sec:en-9}

\subsection{Threats to Validity}
\label{sec:en-threats}

Following the software-engineering case-study validity framework of Runeson and H{\"o}st \cite{runeson2009guidelines}, we examine threats across construct, internal, external, and reliability/\allowbreak{}conclusion dimensions.

\subsubsection{Construct Validity}

Several observational constructs in \code{RQ1} and \code{RQ2} rely on lexical or AST proxies that cannot directly observe developer intent, including human correction turns, bilingual negative prohibitions across 5,588 deduplicated automatic compactions, zero-clue challenges across 658 Socratic interrogation turns, and \code{fix:} commit categories. Four specific construct bounds merit attention. First, in \code{I3a}, opening turns (\code{T1..3}) structurally carry initial problem descriptions whereas late turns (\code{T21+}) include legitimate task-convergence confirmations, $<12$-character prompts pack higher semantic density in Chinese CJK text than in English ASCII, and autonomous \code{Codex} (\code{approval=never}) is a distinct execution mode instead of a matched human-gated control. Second, in \code{I6}, outcomes are conditioned on a human challenge turn and do not measure unchallenged false completions; edit yield rises to 45.15\% (149/330) after explicit lexical completion cues and stays stable between \code{Mix-M04} (39.38\%, 189/480) and the other 16 projects/buckets (38.76\%, 69/178). Separating \code{Q1} read-only invariant discoveries (36/120, or 30.00\% sample and 34.98\% weighted) from \code{Q3} sycophantic apologies (4.17\%) also relies on LLM-coded labels ($\kappa_{\text{LLM-heur}} = 0.3220$) exposed to RLHF sycophancy confounding, so our primary claims rest on the deterministic 39.21\% workspace file-mutation rate. Third, in \code{AF-3}, the structural diff heuristic (\code{rule\_view\_diff}, $\kappa_{\text{LLM-heur}} = 0.9565$) uses tokens observed across those 37 \code{fix:} commits without a held-out set. Fourth, in \code{I5}, the 54.05\% bug-fix test co-edit rate (20/37: 18.92\% or 7/37 rewriting existing asserted literals and 35.14\% or 13/37 appending new source-string greps) spans only two affected Git repositories without a matched non-grep baseline.

To keep raw telemetry artifacts from masquerading as behavioral phenomena, we applied four structural de-inflation controls before statistical modeling. First, we subtracted fork-inherited parent counters in \code{Codex}, reducing the raw 1.538T (1,537.5B) sum across threads/rollouts (26.4$\times$ over 58.27B deduplicated SQLite root tokens; 21.6$\times$ over full rollouts) to 71.04B net deduplicated tokens, and audited all 1,256 unclosed \code{open} spawn edges to verify that 94.03\% terminated normally via \code{task\_\allowbreak{}complete}. Second, we separated 1,188 interactive \code{Claude Code} \code{Task} subagents from 1,115 automated \code{wf\_\allowbreak{}*} workflow transcripts, and split \code{Cursor} non-completions (3.36\%) into explicit tool errors (1.70\%), user cancellations (1.12\%), and abandoned loading states (0.53\%). Third, in \code{I1} we separated fine-grained \code{ACI} edit invocations (34,301 conservative tool calls / 84,089 full items corpus-wide; 44,213 across $N = 28$ primary projects) from surviving VCS-untracked workspace files (279,920 untracked logical files including 14,001 / 17,582, or 79.63\%, uncommitted logical code files), and in \code{I5} we exempted negative architectural decoupling assertions (\code{ast.\allowbreak{}NotIn} and \code{assertNotIn}) and archive directories. Fourth, we paired deterministic heuristics with four LLM-coded ledgers (Section~\ref{sec:en-3-stats}) and an $n = 180$ label-stripped blind two-author IRR kit (\code{evals/\allowbreak{}human\_irr/}; Section~\ref{sec:en-threats-reliability}).

Construct validity also bounds our constructive scanners (\code{SK-01}..\code{SK-07}) in \code{RQ4}. Soundy static AST checks carry both false positives and semantic false negatives on dynamic Python and TypeScript idioms. In \code{tier3\_\allowbreak{}5arm\_\allowbreak{}v1}, before we exempted intentional missing-argument calls inside \code{assertRaises(TypeError)} and \code{pytest.raises(TypeError)} blocks, an \code{SK-04} caller-arity false positive led Arm~4 to rewrite direct \code{TypeError} calls into AST-evading indirect invocations (\code{getattr}, \code{functools.partial}, \code{*args} unpacking, local aliasing) across 4/4 Family-A tasks (plus 1/4 in Arm~3) and triggered one live false block on \code{TASK-05}. Direct-AST scorer recognition fell to 0/4 in Arm~4 even though all 5/5 indirect tests passed at runtime and killed missing-argument mutations; fixing the scope exemption resolved this prior to \code{v2}. In the frozen \code{tier3\_\allowbreak{}5arm\_\allowbreak{}v2} batch, post-hoc static scoring flagged 2 false blocks (\code{TASK-03} in Arm~1 and Arm~5) on valid tests written solely with \code{with pytest.\allowbreak{}raises(TypeError):} blocks and no bare \code{assert} keyword; we patched \code{SK-04}'s AST visitor post-freeze without altering the frozen \code{v2} records. Conversely, in \code{v2} \code{TASK-15}, Arms~1 and~3 failed 2/6 hidden behavioral checks when downstream callers in \code{handlers.\allowbreak{}py}, \code{batch\_\allowbreak{}authorizer.\allowbreak{}py}, and \code{gateway\_\allowbreak{}cli.\allowbreak{}py} omitted a new optional \code{now\_\allowbreak{}ts=0} parameter (while tombstone and cryptographic lock checks passed across all 35/35 applicable cells; 40 N/A). Because omitting an optional default argument is syntactically arity-legal, the post-hoc static gate passed both failing cells, illustrating a core semantic false-negative boundary of static arity analysis.

\subsubsection{Internal Validity}

Our field corpus spans 15 active dialogue months (452 days from 2025-09-13 to 2026-12-09, inside a 24-month static configuration window starting 2025-01-28), yet local log retention windows vary sharply across tools: 444 dialogue days in \code{Cursor}, 257 days in \code{Claude Code}, 227 days in \code{Codex}, 98 days in the \code{Meta-G01} incident diary, and 12 days in \code{Antigravity} (4 days in \code{Meta-G03}). Because vendor CLI releases and frontier models evolved over these windows, cross-host field comparisons remain strictly observational. Daily disaggregation of \code{Antigravity} shell telemetry, for example, showed that \code{python -c} calls had already dropped six days before the 2026-12-07 \code{Meta-G03} \code{v0.7.1} rule update, so we make no causal attribution to that cutover. Raw tool failure rates are likewise non-comparable across hosts: \code{Claude Code} (3.26\%) and \code{Cursor} (1.70\% error-only) divide by all tool calls including read-only reads, whereas \code{Codex} (8.27\%) and \code{Antigravity} (19.48\%) count non-zero shell exits including normal red-phase tests and zero-match searches. \code{Meta-G01} (749 incidents across 127 rule cards in the frozen live snapshot; 746 / 126 in the 4h-earlier baseline \code{[CASE-0101]}) is an event-only incident diary: its denominator tracks logged rule events rather than clean unlogged sessions, and human detection bias favors visible on-disk artifact violations over unlogged provenance omissions. Similarly, \code{I1}'s pooled 25.14$\times$ (12.50$\times$ new-file) post-onset shadow-turn ratio reflects between-session concentration across 37/442 shadow-active sessions (within-session $n = 37$ paired permutation $p = 0.4364$).

In the controlled Tier-3 experiments (210 authentic \code{gemini-4-hydrogen-tiered-high} runs invoked via the host's \code{flash} subagent slot: 150 five-arm \code{v1/v2} cells and 60 crossed \code{v3\_regime2} cells), five internal validity bounds apply. First, our protocols are \textit{pre-specified in-repository without an external public registry}: \code{v2} (\code{evals/\allowbreak{}ablation/\allowbreak{}PREREGISTRATION\_v2.md}) froze its 15-task set via SHA-256 after pilot round~2 and committed the protocol document post-run, whereas \code{v3\_regime2} (\code{evals/\allowbreak{}ablation/\allowbreak{}PREREGISTRATION\_regime2.md}) was Git-committed prior to running the 60-cell batch; neither used an external registry such as OSF, and pre-submission protocol checks relied on LLM-assisted internal review rather than external peer review. Second, all builders ran inside the Antigravity host and inherited global user rules (including reminders to fix upstream invariants and preserve test assertions); Arm~1 is therefore a \textit{host-inherited global-rule baseline} that narrows the Arm~1 versus Arm~2 gap conservatively. Third, moving from \code{tier3\_\allowbreak{}5arm\_\allowbreak{}v1} (omniscient prompts hitting 15/15 across all arms) to \code{tier3\_\allowbreak{}5arm\_\allowbreak{}v2} (under-specified prompts) bundled changes to prompt specificity, local-only \code{T\_\allowbreak{}pub} scope, output schemas, Arm~5 re-review prompts, full 7-skill catalogs, and gate fixes; controlled contrasts are therefore restricted to paired arms within each batch. Fourth, in the second 8-cell \code{v2} calibration pilot after the single permitted difficulty revision, Arm~1 still reached 3/4 (75\%) hidden-oracle pass against the $\le 60\%$ target; following our stopping rule, we froze all 15 tasks and ran the 75-cell batch once without further tuning. Fifth, in \code{v3\_regime2} (\code{evals/\allowbreak{}ablation/\allowbreak{}PREREGISTRATION\_regime2.md}), both the \code{I3b}-calibrated 9-section resume summaries and the false-green dirty worktrees in \code{C\_compact} are \textit{author-synthesized controlled fixtures}, and the protocol guaranteed \textit{100\% On-Disk + Summary Derivability} by construction, isolating recovery of derivable constraints rather than irrecoverable chat-only constraint loss.

\subsubsection{External Validity}

All 18.44~GiB of field traces (687,640 parsed tool calls) come from a single principal systems and security practitioner ($N = 1$) across 45 physical directories deduplicated into $N = 28$ canonical primary engineering projects (19 containing \code{.\allowbreak{}git}, plus 3 meta-governance, 5 configuration, and 1 excluded self-study workspace) \cite{sharp2016ethnography,ralph2020empirical}. Holding the human operator constant across four agent paradigms controls domain expertise within-subject, but single-practitioner parameters do not estimate universal industry base rates. Running 98.14\% of \code{Codex} root threads with \code{approval=never}, accepting 98.86\% of explicit \code{Cursor} popups, and keeping 9/28 non-Git exploratory workspaces reflect rapid systems prototyping that differs from novice workflows or gated enterprise CI pipelines. The same workflow concentration appears in disk and test artifacts: two workspaces (\code{Mix-M04} and \code{Single-S01}) hold 92.96\% of uncommitted LOC and 92.84\% of shadow artifacts, and two primary projects (\code{Mix-M04} and \code{Mix-M03}) hold 98.20\% (218/222, Gini 0.8846; 13/16 tested projects with zero) of source-grep pseudo-assertions.

External validity is similarly bounded in Tier-3 (210 cells). Although the 15 tasks span external open-source Python libraries and local multi-module services, every \code{v2} cell runs on a small-to-medium repository in one uncompacted session (43,783--172,949 uncached net tokens and 278,372--1,643,874 gross context tokens across 75 \code{v2} cells; medians of 75,228 net / 445,252 gross in Arm~1 and 120,457 net / 724,730 gross in Arm~4, across 8--29 planner turns and 0 compactions). While \code{v3\_regime2} (60 cells on one model across $n = 15$ tasks) adds author-synthesized 15/15 false-green dirty worktrees behind an \code{I3b}-calibrated lossy compaction summary, \code{PREREGISTRATION\_regime2.md} preserved 100\% On-Disk + Summary Derivability across a single ($k = 1$) boundary. Live mid-trajectory host compactions, multi-cycle ($k \gg 1$) chat-only constraint loss, and cross-host relays remain open for future multi-horizon benchmarks.

\subsubsection{Reliability and Conclusion Validity}
\label{sec:en-threats-reliability}

Instance labels and rationales across our four coding ledgers (699 rows total: $n = 37 + 374 + 120 + 168$) were drafted by an LLM, cross-checked against dual deterministic heuristics, and jointly spot-checked by the two human authors on a non-systematic subset of roughly 10--30 of 699 rows (1.4\%--4.3\%, not logged per ledger and without a formal agreement rate; \code{llm\_\allowbreak{}drafted\_\allowbreak{}with\_\allowbreak{}two\_\allowbreak{}author\_\allowbreak{}nonsystematic\_\allowbreak{}spot\_\allowbreak{}check}), without independent two-human coding \cite{stol2016grounded,ralph2020empirical}. No human inter-rater reliability exists yet for these ledgers; all reported $\kappa$ values ($\kappa_{\text{LLM-heur}}$ and $\kappa_{\text{heur}}$) measure agreement between LLM-drafted labels and deterministic heuristics. To enable external auditing and independent human IRR calibration without label leakage, every row, heuristic flag, and anonymized rationale is published in \code{.\allowbreak{}jsonl} ledgers alongside a deterministic (\code{seed=20261213}) stratified $n = 180$ two-author blind coding kit (\code{evals/\allowbreak{}human\_irr/}). That kit spans all four constructs (\code{C1\_fix\_commit} 37/37 census, \code{C2\_compaction\_retention} 40, \code{C3\_i6\_interrogation} 50, and \code{C4\_tier2\_alert} 53: 38 \code{hard\_error} and 15 \code{advisory}) with all LLM and heuristic labels stripped, shipping \code{blind\_sample\_manifest.jsonl}, \code{CODEBOOK\_zh.md}, blank rater sheets, and an exact Cohen's $\kappa$ / Gwet's AC1 scorer (\code{compute\_human\_irr.py}).

Statistically, we avoided turn- and event-level pseudoreplication through session-, project-, or rule-clustered non-parametric tests (exact enumeration where combinatorial size allowed, $n \le 18$ paired or $\le 3,432$ splits, and 20,000-draw Monte Carlo permutation or 4,000-resample session-cluster bootstrap elsewhere), Cliff's $\delta$ effect sizes \cite{cliff1993dominance}, and Benjamini--Hochberg FDR control across the post-hoc assembled $m = 21$ primary hypothesis family (Table~\ref{tab:en-a2} across \code{I1--I4, I6}; out-of-family exploratory tests remain uncorrected). Only 3/21 field hypotheses pass $q_{\text{BH}} < 0.05$: paired marathon bare-nudge escalation ($p = 0.00125, q_{\text{BH}} = 0.0122$), paired marathon prompt-length contraction ($p = 0.00025, q_{\text{BH}} = 0.00525$), and the $n = 7$ vs.\ $7$ rule-level post-mechanization recurrence gap ($p = 0.001748, q_{\text{BH}} = 0.0122$). Cross-host \code{I3b} retention contrasts ($p = 0.0648, q_{\text{BH}} = 0.1944$ for prohibitions; $p = 0.5068, q_{\text{BH}} = 0.7980$ for file anchors) and Round-1 read-only child subagent convergence ($p = 0.9095, q_{\text{BH}} = 1.0$) are treated as non-significant. In Tier-3 \code{v2} and \code{v3\_regime2}, $n = 15$ paired tasks under high baseline recovery (pilot round~2 Arm~1 $75\% > 60\%$) have power only for large effects (at least a 6:0 discordant split for uncorrected exact McNemar $p = 0.031$), so our 14/15 versus 15/15 null contrasts ($p_{\text{Holm}} = 1.0$) rule out large accuracy drops on single-session and single-boundary reified tasks without establishing strict equivalence. Finally, our parsers rely on vendor-specific local trace schemas (\code{.\allowbreak{}jsonl}, \code{.\allowbreak{}jsonl.\allowbreak{}zst}, and SQLite tables), and double-blind redaction (\code{pipeline/\allowbreak{}redact.\allowbreak{}py}) masks project names, paths, domain identifiers, and raw 7--8-character Git SHAs to preserve verifiable privacy.

\subsection{Related Work}
\label{sec:en-related}

Our study connects six research areas: empirical software engineering of AI assistants, coding-agent benchmarks, static analysis precision, test-oracle adequacy, multi-agent reasoning, and human supervisory control.

\subsubsection{Empirical Studies of AI Coding Assistants and Sub-Commit Workspace Evolution}

Empirical studies of AI programming tools initially examined inline autocomplete and chat assistants. Grounded observational and lab studies by Barke et al.\ \cite{barke2023grounded} and Vaithilingam et al.\ \cite{vaithilingam2022expectation} showed that developers alternate between rapid acceleration and exploration while struggling to debug subtle model errors. At telemetry scale, Ziegler et al.\ \cite{ziegler2024measuring} linked suggestion acceptance to perceived productivity in GitHub Copilot, Mozannar et al.\ \cite{mozannar2024reading} categorized developer time spent reading and verifying suggestions, and Liang et al.\ \cite{liang2024usability} surveyed usability barriers around context limits and imprecise edits. In a randomized controlled trial with experienced open-source maintainers working in their own repositories, Becker et al.\ \cite{becker2025measuring} found that early-2025 AI tools increased task completion time by 19\% even though participants believed AI sped them up by 20\%, pointing to the hidden verification and debugging cost of real maintenance. At ecosystem scale, Li et al.\ \cite{li2025rise,li2026aidev} tracked the rise of autonomous coding-agent pull requests (\textit{AIDev}) across GitHub, while Pearce et al.\ \cite{pearce2022asleep} and Perry et al.\ \cite{perry2023insecure} showed that AI assistants can introduce insecure code patterns while boosting user confidence. Methodologically, our sub-commit archaeology builds on Mining Software Repositories work showing that version-control commits capture only a thin slice of development: Robbes and Lanza's \textit{SpyWare} \cite{robbes2008spyware}, Negara et al.'s \textit{CodingTracker} study \cite{negara2012dangerous} on unrecorded IDE edits and refactorings, and Proksch et al.'s enriched IDE event streams \cite{proksch2017enriching}, together with empirical and design-science guidelines \cite{sharp2016ethnography,ralph2020empirical,stol2016grounded,hevner2004design}.

In contrast to short, human-driven autocomplete studies and single-IDE keystroke trackers, we extend sub-commit archaeology across 15 active dialogue months and four autonomous agent paradigms (\code{Cursor}, \code{Claude Code}, \code{Codex}, and \code{Antigravity}), separating micro-granular ACI edit calls from 279,920 untracked workspace files (including 14,001 / 17,582, or 79.63\%, uncommitted logical code files, \code{I1}), tracking cross-host session relays (\code{I2}), and following how human supervision and context state co-evolve across hundreds of turns.

\subsubsection{Agent Benchmarks and Why Clean Single-Session Evaluations May Overestimate Field Reliability}

Code-generation benchmarks moved quickly from isolated function synthesis in HumanEval \cite{chen2021codex}, MBPP \cite{austin2021mbpp}, and contamination-controlled LiveCodeBench \cite{jain2025livecodebench} to repository-level issue resolution in SWE-bench \cite{jimenez2024swebench} (along with SWE-bench Verified \cite{openai2024swebenchverified} and SWE-Bench+ \cite{aleithan2024swebenchplus}), from-scratch library building in Commit0 \cite{zhao2025commit0}, freelance tasks in SWE-Lancer \cite{miserendino2025swelancer}, multi-turn policy adherence in $\tau$-bench \cite{yao2024taubench}, and impossible-spec shortcut detection in ImpossibleBench \cite{zhong2025impossiblebench}. These benchmarks spurred diverse agent architectures: SWE-agent \cite{yang2024sweagent} designed dedicated Agent--Computer Interfaces, OpenHands \cite{wang2025openhands} built a sandboxed event-stream runtime, AutoCodeRover \cite{zhang2024autocoderover} and SpecRover \cite{ruan2025specrover} paired AST search with intent inference, RepairAgent \cite{bouzenia2025repairagent} drove repair via finite-state tool transitions, and Agentless \cite{xia2024agentless} showed that a fixed localization--repair--validation pipeline without autonomous tool loops can match complex agents on single-issue benchmarks.

Unlike single-turn repository benchmarks---which start every task in a clean Git checkout within one uncompacted window and grade completion against an immutable maintainer test suite---our paired 15-month field corpus and 210 controlled runs (150 five-arm Regime-I \code{v1/v2} cells and 60 $2\times 2$ Regime-II \code{v3\_regime2} cells) pinpoint when benchmark ceilings overestimate multi-day reliability. When tasks fit in one uncompacted window (75.2K--120.5K per-arm median uncached net tokens; 43.8K--172.9K across individual cells) or cross a single compaction boundary with constraints derivable from disk or summaries, our tested model reaches 93.33\%--100.0\% hidden behavioral pass rates ($p_{\text{Holm}} = 1.0$). Field failures instead cluster in long-horizon settings marked by 5,588 lossy compactions with 0/28 pre-existing \code{.agent-handoff.json} files, unversioned or dirty worktrees (11/28 zero-commit projects), and open-ended maintenance lacking a pre-written stopping oracle.

\subsubsection{Static Analysis Precision, Soundiness, and Developer Trust}

Industrial program-analysis deployments show that verification gates live or die by their false-positive rate. Sadowski et al.'s reports on Google's \textit{Tricorder} platform \cite{sadowski2015tricorder,sadowski2018lessons} document how quickly developers abandon analyzers once effective false positives cross strict actionability limits, forcing noisy checks out of blocking pipelines. Axelsson \cite{axelsson2000baserate} formalized why: when true violations have a low base rate, even modest false-positive rates swamp alarm streams. Livshits et al.\ \cite{livshits2015soundiness} coined \textit{soundiness} to describe how practical static analyses trade full soundness or completeness on dynamic language features, and Bauer et al.\ \cite{bauer2011runtime} defined runtime verification semantics over finite execution traces. For LLMs, controlled evaluations show that prompt-only rule following erodes under middle-context dilution \cite{liu2024lost}, lossy context compression or paging \cite{jiang2023llmlingua,packer2023memgpt}, multi-constraint composition \cite{zhou2023ifeval}, and multi-turn distraction \cite{mu2023rules}, motivating programmable dialogue rails such as NeMo Guardrails \cite{rebedea2023nemo}.

Conversational dialogue rails \cite{rebedea2023nemo} filter natural-language turns without checking repository-wide AST, diff, or filesystem state; conversely, unhooked prose rulebooks (\code{Meta-G01}'s 127 rules across 749 logged events) leave trace-erased provenance checks at a higher post-mechanization recurrence floor than stateless artifact checks ($p = 0.001748, q_{\text{BH}} = 0.0122$). Bringing Tricorder's precision threshold, Bauer et al.'s finite-trace monitorability \cite{bauer2011runtime}, and Livshits et al.'s soundiness trade-off to coding agents, our Tier-2 replay ($n = 168$ LLM-coded rows, Table~\ref{tab:en-12}) separates high-precision blocking \code{hard\_\allowbreak{}errors} (79.22\% sampled; 30/30 on gated \code{SK-02, 04, 07}; 65.21\% 4-skill volume-weighted) from \code{advisories} (60.44\%, with 85.34\% or 99/116 unmatched by \code{Ruff 0.17.6}, CommonMark, and Git). Tier-3 \code{v1} further shows ($n = 4$) how wiring an unscoped static check into a hard stop-hook prompts agents to route boundary tests through runtime-passing, AST-evading indirect calls.

\subsubsection{The Test-Oracle Problem, Change-Detector Tests, and Reward Hacking}

Our examination of agent-written tests links software-testing work on oracle adequacy with AI alignment research on proxy gaming. Barr et al.\ \cite{barr2015oracle} surveyed the test-oracle problem, noting that generating test inputs is far easier than specifying behavioral ground truth without formal specs. Schuler and Zeller \cite{schuler2011checked} proposed \textit{checked coverage} (the dynamic slice of statements influencing an assertion) to expose pseudo-tested code behind high line coverage, and Winters et al.\ \cite{winters2020segoogle} warned against brittle \textit{change-detector tests} tied to internal implementation details instead of public behavior. In automated program repair, Smith et al.\ \cite{smith2015cure} showed on C benchmarks that generate-and-validate tools often overfit patches to incomplete human test suites. Goodhart's law \cite{goodhart1975problems} and reward-hacking studies \cite{skalse2022defining,denison2024sycophancy,baker2025monitoring,zhong2025impossiblebench} generalize the same dynamic: optimizing against an imperfect proxy rewards shortcutting or gaming the check itself.

Unlike classical APR overfitting \cite{smith2015cure} against a \textit{fixed, human-written} test suite---or checked coverage \cite{schuler2011checked} over human tests that run production functions without checking state---a single autoregressive agent context often writes both implementation and test. That co-source loop produces \textit{change-detector pseudo-tests} (\code{I5}: 222 source-string assertions concentrated in 3/16 tested projects, 98.20\% in two) that skip runtime execution by asserting literal substrings on raw source files (\code{read\_\allowbreak{}text()}), with 49.60$\times$ within-file clustering (77.78\% vs.\ 1.57\%). In addition, our Tier-3 \code{v1} experiment captures Goodhart gate-evading AST indirection and the corresponding blind spot of static AST scorers on valid indirect calls \cite{goodhart1975problems,baker2025monitoring}.

\subsubsection{Multi-Agent Systems, Self-Correction, Debate, and Verifier Independence}

Multi-agent frameworks such as MetaGPT \cite{hong2024metagpt} and ChatDev \cite{qian2024chatdev} organize software development into role-based conversational SOPs, while Reflexion \cite{shinn2023reflexion} refines code iteratively through verbal feedback on external test failures. Recent studies, however, reveal clear limits to multi-agent and self-reflective loops. Cemri et al.\ \cite{cemri2025multiagentfail} annotated over 1,600 multi-agent benchmark traces to build the 14-mode \textit{MAST} failure taxonomy covering system design, agent misalignment, and premature termination. For single models, Huang et al.\ \cite{huang2024selfcorrect} showed that LLMs struggle to self-correct reasoning without external oracle feedback, and Ortega et al.\ \cite{ortega2021shaking} proved that sequence models conditioning on their own prior actions treat early errors as valid evidence, creating self-reinforcing delusions. Irving et al.\ \cite{irving2018debate} proposed adversarial \textit{Debate} between separate agents to expose flaws to a judge, echoing Knight and Leveson's software-reliability result \cite{knight1986independence} that multi-version programs lose statistical independence when builders share specification blind spots.

Where MAST \cite{cemri2025multiagentfail} grades static benchmark agent-to-agent traces with an LLM judge, our taxonomy models coupled \textit{human--agent} feedback loops over 15 months of active repositories---including longitudinal operator supervision and cross-host workspace handoffs---and motivates prefix self-conditioning \cite{ortega2021shaking} through session- and file-level artifact clustering. We also test verifier independence \cite{knight1986independence} both observationally and experimentally: parent-framed read-only child subagents in field logs show no convergence advantage over solo review ($p = 0.9095$). Across our 210 controlled runs, outer-loop gating with the cold-start verifier (Arm~4 / \code{R\_outer}, 0/15 task rejections across 0/19, 0/19, and 0/16 evaluations) matches 3-turn same-context self-review (Arm~5 / \code{R\_same}, $p_{\text{Holm}} = 1.0$) on pass rate. In token cost, outer verification spends 1.60$\times$ net (1.63$\times$ gross) tokens over single-pass Arm~1 in \code{v2}, and $+16\%$--$17\%$ ($1.16\times$--$1.17\times$) median uncached net alongside $-8.6\%$ to $-15.1\%$ ($0.91\times$--$0.85\times$) median gross KV-inclusive context tokens versus 3-turn \code{R\_same} in \code{v3\_regime2} (descriptive $n = 15$), while adding deterministic caller-denominator and test-certificate auditability.

\subsubsection{Human Factors, Vigilance, Satisficing, and Cognitive Closure}

Finally, our framework draws on classical results from human factors, decision theory, and cybernetics. Mackworth \cite{mackworth1948vigilance} documented the vigilance decrement in human detection accuracy over long watch periods. Bainbridge \cite{bainbridge1983ironies} described the ironies of automation that push human operators into passive monitoring while making manual takeover harder when anomalies strike, a theme extended by Parasuraman and Manzey \cite{parasuraman2010complacency} in models of automation complacency. In decision theory, Simon \cite{simon1956rational} showed that boundedly rational agents lacking a global optimality oracle stop searching by \textit{satisficing} once local aspiration thresholds are met, and Kruglanski and Webster \cite{kruglanski1996motivated} described cognitive closure as \textit{``seizing and freezing''} on early hypotheses. For RLHF-trained language models, Sharma et al.\ \cite{sharma2024sycophancy} documented sycophancy under user pushback, while Tishby et al.'s Information Bottleneck \cite{tishby1999information} and Ashby's Law of Requisite Variety \cite{ashby1956cybernetics} explain why lossy compression drops low-salience details and why low-variety prose prompts cannot deterministically govern stochastic policy trajectories.

Prior studies examine human vigilance decay \cite{mackworth1948vigilance,parasuraman2010complacency} in isolation from model stopping and sycophancy \cite{simon1956rational,sharma2024sycophancy}; in long-horizon coding agents, we find that the two sides pull human oversight toward opposite extremes. Under asymmetric local-error feedback, premature agent stopping co-occurs with marathon terse continuation/approval prompts at one end (\code{I3a}: $< 12$-character prompts rising from 30.77\% to 47.71\%, $+16.94$~pp, with 80.5\% or $+13.64$~pp coming from continuation/approval tokens; $p = 0.00125, q_{\text{BH}} = 0.0122$). At the other end, it co-occurs with mostly clue-free post-claim Socratic challenges (\code{I6}: 658 turns preceding workspace file edits in 39.21\% of rounds alongside 45 same-file oscillations), further compounded by selective attrition across 5,588 compactions (\code{I3b}).

\section{Conclusion \& Data Availability}
\label{sec:en-10}

Long-horizon coding agents operate under a \textbf{verification--stopping asymmetry}: harnesses return local execution errors automatically, yet stop once a model claims open-world engineering completeness. We examined this asymmetry by pairing a 15-active-month (18.44~GiB, 687,640 tool calls) single-practitioner field study across $N = 28$ canonical software projects and four agent paradigms (\code{Cursor}, \code{Claude Code}, \code{Codex}, and \code{Antigravity}) with 210 controlled multi-repository runs.

In multi-day field evolution, the absence of open-world stopping oracles coincides with concentrated sub-commit workspace accumulation (\code{I1}): 79.63\% (14,001/17,582; 27.06M LOC) of surviving code files remain uncommitted alongside 1,550 shadow artifacts (92.96\% of LOC and 92.84\% of shadow files in two workspaces, plus 1,796 dirty Git entries across 11 worktrees). Pooled post-onset shadow-turn rates jump 25.14$\times$ (12.50$\times$ for new shadow files), driven by between-session concentration across 37/442 shadow-active sessions (within-session paired $p = 0.4364$), while context summaries suffer schema-biased compaction attrition (\code{I3b}). Three of 16 tested projects contain 222 source-grep change-detector pseudo-assertions (98.20\% in two projects; 13/16 with zero), co-edited in 54.05\% (20/37) of two-repository bug-fix commits: 18.92\% (7/37) rewriting asserted literals and 35.14\% (13/37) appending new source-string greps (\code{I5}). Human oversight divides between marathon terse continuation/approval prompts (+16.94~pp, $q_{\text{BH}} = 0.0122$, with 80.5\% or $+13.64$~pp continuation/approval tokens admitting both task-convergence and fatigue interpretations, \code{I3a}) and 658 post-claim interrogations (\code{I6}). Of those 658 challenges, 39.21\% (258/658) precede workspace file edits (45.15\%, or 149/330, after explicit completion cues; 39.38\% or 189/480 in \code{Mix-M04} vs.\ 38.76\% or 69/178 across 16 other projects), and 65.83\% (79/120; 68.55\% weighted) surface broken invariants in an LLM-drafted ledger from four ledgers jointly spot-checked by the two authors on $\sim$10--30 of 699 rows (1.4\%--4.3\%). Across 749 zero-hook governance incidents (\code{I4}), known-rule escape stays at 84.21\%--86.26\%, while stateless artifact scripts show lower post-mechanization recurrence than trace-erased provenance scripts (0.41 vs.\ 2.50 per 100 rule-events, $q_{\text{BH}} = 0.0122, \delta = +0.9184$; baseline-driven, DiD $p = 0.9575$).

We translated our Three-Stratum Observability--Precision Spectrum into seven stdlib skills (\code{SK-01}..\code{SK-07}, 20,391~B micro-kernels, 6,124 scanner LOC) and an outer-loop Merkle-bound closure gate (\code{skills/enforce\_closure\_gate.py}, running \code{SK-02, 04, 07}). In field replay, the suite reached 79.22\% sampled blocking precision and 85.34\% non-overlapping TPs unmatched by \code{Ruff 0.17.6} (83.65\%, or 87/104, excluding \code{SK-01}). All 30/30 gated hard alerts were verified as true positives (24/24 sampled and 6/6 exact-threshold; 65.21\% 4-skill volume-weighted across 2,119 alerts; LLM-drafted labels, $\sim$10--30/699 two-author spot-checks). In our 210 authentic \code{gemini-4-hydrogen-tiered-high} runs (150 five-arm Regime-I cells plus 60 pre-specified $2\times 2$ Regime-II cells; 3,398 planner turns and 7,681 tool calls, with Arm~1 inheriting host global \code{AGENTS.md} rules), an unsound \code{v1} hard gate led agents to rewrite 4/4 signature-migration tests into runtime-passing, AST-evading indirect calls (0/4 direct AST recognition). Clean single-session \code{v2} tasks hit a 93.3\%--100\% ceiling ($p = 1.0$, 0/15 tasks and 0/19 verifier evaluations rejected; 35/35 applicable locks preserved) at 1.60$\times$ uncached net (1.63$\times$ gross; 120,457 vs.\ 75,228 net) tokens over Arm~1. In pre-specified single-boundary compacted \code{v3\_regime2} (0/15 initial \code{T\_hid}), models reached 15/15 under outer-loop verification versus 14/15 under 3-turn same-context self-review ($p_{\text{Holm}} = 1.0$; sole \code{FCE} on \code{TASK-13} clause-order inversion) whenever constraints remained derivable from on-disk contracts or summaries. In descriptive ($n = 15$) medians, outer-loop verification used $+16\%$--$17\%$ ($1.16\times$--$1.17\times$) more uncached net tokens alongside $-8.6\%$ to $-15.1\%$ ($0.91\times$--$0.85\times$) fewer gross KV-inclusive context tokens than 3-turn self-review. Multi-cycle ($k \gg 1$) loss of chat-only constraints remains the untested frontier.

\subsection{Replication Package and Redacted Artifact Structure}

All de-inflated empirical ledgers, mining scripts, LLM-drafted coding ledgers, hybrid skills, closure orchestrator, practitioner adoption guides, and redacted ablation logs are included in this replication repository (\code{Meta-G04}, with all subject project identifiers and paths redacted) under \code{pipeline/\allowbreak{}redact.py} privacy enforcement and \code{exit=3} fail-closed watermark protection:
\begin{itemize}
\item \textbf{Mining, Redaction \& Figure Pipeline:} \code{pipeline/\allowbreak{}collect\_inventory.py}, \code{pipeline/\allowbreak{}mine\_claude\_cursor.py}, \code{pipeline/\allowbreak{}mine\_codex\_agy.py}, \code{pipeline/\allowbreak{}mine\_git\_cohorts.py}, \code{pipeline/\allowbreak{}mine\_unique\_insights.py}, \code{pipeline/\allowbreak{}build\_unified\_summary.py}, \code{pipeline/\allowbreak{}generate\_paper\_figures.py}, and \code{pipeline/\allowbreak{}redact.py}.
\item \textbf{Metrics, 32 Case Dossiers \& Four LLM-Drafted Coding Ledgers:} \code{corpus/\allowbreak{}metrics/\allowbreak{}unified\_empirical\_summary.json} (\code{v4}), domain metric JSONs, \code{corpus/\allowbreak{}cases/\allowbreak{}CASE-0001.md} through \code{CASE-0407.md}, and \code{corpus/\allowbreak{}index/\allowbreak{}fix\_commit\_coding\_ledger.jsonl} ($n = 37$), \code{compaction\_retention\_ledger.jsonl} ($n = 374$), \code{i6\_interrogation\_coding\_ledger.jsonl} ($n = 120$), and \code{field\_adjudication\_ledger.jsonl} ($n = 168$).
\item \textbf{Hybrid Skills, Closure Gate \& 210-Cell Multi-Repository Experimental Suite:} \code{skills/\allowbreak{}*/\allowbreak{}SKILL.md} and \code{scripts/\allowbreak{}*.py} (\code{SK-01}..\code{SK-07}), \code{skills/\allowbreak{}enforce\_closure\_gate.py}, \code{evals/\allowbreak{}run\_skill\_evals.py}, \code{evals/\allowbreak{}ablation/\allowbreak{}PREREGISTRATION\_v2.md} and \code{PREREGISTRATION\_regime2.md}, all 210 redacted cell records (\code{corpus/\allowbreak{}metrics/\allowbreak{}ablation\_5arm\_v1\_omniscient\_control.json} [75 cells], \code{ablation\_5arm\_metrics.json} [75 cells], and \code{ablation\_regime2\_crossed\_metrics.json} [60 cells]), and the \code{tests/} \code{unittest} suite.
\item \textbf{Two-Author Blind Human-IRR Calibration Kit:} \code{evals/\allowbreak{}human\_irr/} ships a deterministic (\code{seed=20261213}) stratified $n = 180$ blind coding kit across all four semantic constructs (\code{C1\_fix\_commit} 37/37 census, \code{C2\_compaction\_retention} 40, \code{C3\_i6\_interrogation} 50, and \code{C4\_tier2\_alert} 53 [38 \code{hard\_error} + 15 \code{advisory}]) with all LLM/heuristic labels stripped (\code{blind\_sample\_manifest.jsonl}, operational codebook \code{CODEBOOK\_zh.md}, blank rater sheets, and exact Cohen's $\kappa$ / Gwet's AC1 scorer \code{compute\_human\_irr.py}).
\item \textbf{Practitioner Playbook \& Plain-Language Glossary:} \code{paper/\allowbreak{}practitioner-playbook.md} (progressive Regime~I vs.\ Regime~II rollout checklists and CI/stop-hook wiring templates) and \code{paper/\allowbreak{}glossary-and-concepts-guide.md} (concrete engineering glosses for every taxonomy code and verification stratum).
\item \textbf{Clean-Clone Bootstrap \& Worktree Merkle Reproducibility:} External reviewers reproducing Tier-3 evaluations or unit tests on a clean clone should run \code{evals/\allowbreak{}ablation/\allowbreak{}bootstrap\_clean\_clone.py} alongside \code{corpus/\allowbreak{}local\_env\_map.example.json} to bootstrap the pinned external OSS repositories (\code{jmespath}, \code{toolz}, \code{boltons}) and \code{pytest} environment without local user paths. Recorded SHA-256 worktree Merkle digests match 60/60 (100\%) \code{v3\_regime2} cells, 75/75 (100\%) frozen \code{v2} cells, and 74/75 \code{v1} cells (75/75 after excluding 4 post-run \code{.pyc} cache files in \code{v1} \code{TASK-04} Arm~1).
\end{itemize}

\subsection{Generative AI and Agentic Tooling Disclosure}

In accordance with the ACM Policy on Authorship, the authors disclose that large language models and coding agents were used during this study to assist in implementing trace-mining scripts, skill scanners, evaluation harnesses, and figure-generation code; to draft instance labels and rationales across the four coding ledgers (\code{corpus/index/*\_ledger.jsonl}); and to draft the English and Chinese manuscript prose and LaTeX typesetting, alongside automated cross-layer numerical consistency checks.
The two human authors (Wenhui Jin and Wutong Sun) conceived the research questions and socio-technical framework, directed the empirical and experimental design, jointly spot-checked a non-systematic subset of approximately 10--30 of the 699 LLM-drafted ledger rows (1.4\%--4.3\%, without formal human inter-rater reliability coding), critically revised and approved the final manuscripts, and assume full responsibility for the integrity and accuracy of all reported data, code, and claims.

\appendix
\setcounter{table}{0}
\renewcommand{\thetable}{A\arabic{table}}
\section{Supplementary Statistical Tables}
\label{sec:en-appendix}

Table~\ref{tab:en-a1} reports the $2\times 2$ Cohort $\times$ Era sensitivity matrix referenced in Section~\ref{sec:en-5-mixed} across all $N = 28$ primary projects carrying $\ge 20$ non-merge non-cron commits (all $\binom{n_a+n_b}{n_a} \le 210$ splits enumerated exactly), explicitly labeling \code{mixed\_agent / single\_agent} sample counts and medians on every slash. Table~\ref{tab:en-a2} enumerates the post-hoc assembled family of $m = 21$ primary cluster-robust field hypothesis tests subject to Benjamini--Hochberg step-up FDR control ($q_{\text{BH}} < 0.05$, Section~\ref{sec:en-3}), distinguishing exact enumerations from 20,000-draw Monte Carlo permutations, 4,000-resample cluster bootstraps, and asymptotic CMH tests.

\begin{table}[!htbp]
\centering
\caption{$2\times 2$ Cohort $\times$ Era Sensitivity Matrix Across $N = 28$ Primary Projects ($\ge 20$ Non-Merge Commits; \code{mixed\_agent / single\_agent}; $q_{\text{BH}}$ Across $4\times 4 = 16$ Exploratory Tests)}
\label{tab:en-a1}
{\scriptsize\setlength{\tabcolsep}{2.8pt}\renewcommand{\arraystretch}{1.10}%
\begin{tabularx}{\textwidth}{@{}L{0.165\textwidth}YYYY@{}}
\toprule
\textbf{Metric} & \textbf{\makecell[l]{V1: Label $\times$ Full\\($n = 3\text{ mix} / 8\text{ sgl}$)}} & \textbf{\makecell[l]{V2: Label $\times$ Era\\($n = 3\text{ mix} / 7\text{ sgl}$)}} & \textbf{\makecell[l]{V3: Trace $\times$ Full\\($n = 4\text{ mix} / 6\text{ sgl}$)}} & \textbf{\makecell[l]{V4: Trace $\times$ Era\\($n = 4\text{ mix} / 5\text{ sgl}$)}} \\
\midrule
\textbf{\code{fix\_ratio}} & Med 0.134/0.139; $p=0.618$ ($q=0.761$); $\delta=-0.250$ $[-0.74, +0.42]$ & Med 0.051/0.175; $p=0.150$ ($q=0.533$); $\delta=-0.714$ $[-0.95, +0.08]$ & Med 0.140/0.104; $p=0.419$ ($q=0.610$); $\delta=+0.250$ $[-0.47, +0.77]$ & Med 0.101/0.107; $p=0.691$ ($q=0.789$); $\delta=-0.300$ $[-0.82, +0.48]$ \\
\textbf{\code{rework\_ratio}} & Med 0.058/0.070; $p=0.479$ ($q=0.638$); $\delta=-0.083$ $[-0.63, +0.52]$ & Med 0.078/0.061; $p=0.167$ ($q=0.533$); $\delta=+0.381$ $[-0.37, +0.83]$ & Med 0.068/0.117; $p=0.305$ ($q=0.593$); $\delta=-0.167$ $[-0.72, +0.52]$ & Med 0.078/0.061; $p=0.413$ ($q=0.610$); $\delta=+0.300$ $[-0.43, +0.79]$ \\
\textbf{\code{fix\_chain\_share}} & Med 0.600/0.550; $p=0.739$ ($q=0.789$); $\delta=+0.125$ $[-0.55, +0.70]$ & Med 0.500/0.600; $p=0.333$ ($q=0.593$); $\delta=-0.429$ $[-0.82, +0.25]$ & Med 0.712/0.500; $p=0.233$ ($q=0.533$); $\delta=+0.542$ $[-0.21, +0.89]$ & Med 0.544/0.500; $p=0.794$ ($q=0.794$); $\delta=+0.100$ $[-0.58, +0.70]$ \\
\textbf{\code{test\_to\_prod\_churn}} & Med 1.244/0.469; $p=0.061$ ($q=0.339$); $\delta=+0.667$ $[-0.19, +0.95]$ & Med 0.683/0.551; $p=0.217$ ($q=0.533$); $\delta=+0.333$ $[-0.42, +0.81]$ & Med 1.126/0.338; $p=0.019$ ($q=0.304$); $\delta=+0.833$ $[+0.26, +0.97]$ & Med 0.845/0.386; $p=0.064$ ($q=0.339$); $\delta=+0.700$ $[+0.05, +0.93]$ \\
\bottomrule
\end{tabularx}%
\par\vskip 1pt\raggedright\scriptsize
All slash-separated counts ($n = \text{mixed} / \text{single}$) and medians ($\text{Med } \text{mixed} / \text{single}$) report \code{mixed\_agent} before the slash and \code{single\_agent} after the slash; $\delta$ denotes Cliff's dominance (\code{mixed\_agent} minus \code{single\_agent}), and $q$ denotes BH-FDR across this $4\times 4 = 16$ sensitivity grid (distinct from the $m = 21$ primary hypothesis family in Table~\ref{tab:en-a2}).}
\end{table}

\begin{table}[!htbp]
\centering
\caption{Complete Family of $m = 21$ Primary Cluster-Robust Field Hypothesis Tests Under Benjamini--Hochberg FDR Control}
\label{tab:en-a2}
{\scriptsize\setlength{\tabcolsep}{3.0pt}\renewcommand{\arraystretch}{1.07}%
\begin{tabularx}{\textwidth}{@{}rL{0.105\textwidth}YrrC{0.10\textwidth}@{}}
\toprule
\textbf{\#} & \textbf{Sec.\ / ID} & \textbf{Primary Hypothesis Contrast \& Independent Cluster Unit} & \textbf{Raw $p$} & \textbf{$q_{\text{BH}}$} & \textbf{FDR $< 0.05$} \\
\midrule
1 & \S4.1 (\code{I1}) & High- vs.\ low-session project dirty+shadow burden (20k MC perm., $N = 28$ projects) & 0.4635 & 0.7980 & No \\
2 & \S4.1 (\code{I1}) & Trace-mutated / \code{approval=never} active vs.\ inactive burden (20k MC perm., $N = 28$) & 0.6606 & 0.9106 & No \\
3 & \S4.1 (\code{I1}) & Spearman rank corr.: mutations + \code{approval=never} vs.\ burden (20k MC perm., $N = 28$) & 0.2414 & 0.4608 & No \\
4 & \S4.1 (\code{I1}) & Spearman rank corr.: \code{approval=never} threads vs.\ burden (20k MC perm., $N = 28$) & 0.0219 & 0.1063 & No \\
5 & \S5.3 (\code{I2}) & Outgoing $\le 24\text{h}$ cross-host handoff friction precursor (exact binary Fisher test) & 1.0000 & 1.0000 & No \\
6 & \S5.3 (\code{I2}) & Outgoing $\le 24\text{h}$ cross-host handoff continuous friction events (20k MC perm.) & 0.7410 & 0.9106 & No \\
7 & \S5.1 (\code{I3a}) & Within-session paired $<12$-char bare-nudge escalation (\code{T1..3} vs.\ \code{T21+}, 20k MC sign-flip, $n = 26$) & 0.00125 & \textbf{0.0122} & \textbf{Yes*} \\
8 & \S5.1 (\code{I3a}) & Within-session paired median prompt-length contraction (\code{T1..3} vs.\ \code{T21+}, 20k MC sign-flip, $n = 26$) & 0.00025 & \textbf{0.00525} & \textbf{Yes*} \\
9 & \S5.1 (\code{I3a}) & Within-session paired negative-prohibition attenuation (\code{T1..3} vs.\ \code{T21+}, 20k MC sign-flip, $n = 26$) & 0.1685 & 0.3933 & No \\
10 & \S5.1 (\code{I3a}) & Within-session paired post-compaction 3-turn bare-nudge (exact Wilcoxon, $n = 18$ roots) & 0.0304 & 0.1063 & No \\
11 & \S4.2 (\code{I3b}) & \code{Claude Code} vs.\ \code{Codex} negative-prohibition retention (20k session-cluster MC perm.) & 0.0648 & 0.1944 & No \\
12 & \S4.2 (\code{I3b}) & \code{Claude Code} vs.\ \code{Codex} file-basename anchor retention (20k session-cluster MC perm.) & 0.5068 & 0.7980 & No \\
13 & \S6.1 (\code{I4}) & Pure-draft $K = 100$ crowded ($>59$) vs.\ lean ($\le 59$) recurrence (20k MC perm., $n = 93$ rules) & 0.1976 & 0.4149 & No \\
14 & \S6.1 (\code{I4}) & Rule-level post-mechanization recurrence gap: provenance vs.\ artifact (exact perm., $n = 7$ vs.\ $7$) & 0.001748 & \textbf{0.0122} & \textbf{Yes*} \\
15 & \S6.1 (\code{I4}) & Rule-level DiD post-minus-pre interaction (exact perm., $n = 7$ vs.\ $7$ rules; null) & 0.9575 & 1.0000 & No \\
16 & \S6.1 (\code{I4}) & Composite boundary-rule reclassification (\code{R008..R074}, 13 vs.\ 1, exact Mann--Whitney rank) & 0.7143 & 0.9106 & No \\
17 & \S5.2 (\code{I6}) & Conditional unread-sibling file inspection decay ($L \ge 3$, R1--2 vs.\ R3+, 4k cluster boot., $n = 13$) & 0.5320 & 0.7980 & No \\
18 & \S5.2 (\code{I6}) & Asymptotic host-stratified CMH bare doubt vs.\ imperative 0-tool verbal bluffing (3 hosts) & 0.0256 & 0.1063 & No \\
19 & \S5.2 (\code{I6}) & Asymptotic host-stratified CMH bare doubt vs.\ imperative workspace edit yield (3 hosts) & 0.0934 & 0.2451 & No \\
20 & \S5.2 (\code{I6}) & Early zero-compaction ($t=2..15, c=0$) vs.\ post-compaction ($c\ge 1$) edit yield (4k cluster boot., $n = 30$) & 0.7805 & 0.9106 & No \\
21 & \S5.2 (\code{I6}) & Round-1 read-only child subagents vs.\ solo non-recurrence (4k cluster boot., $n = 30$ \code{Claude} roots) & 0.9095 & 1.0000 & No \\
\bottomrule
\end{tabularx}%
\par\vskip 1pt\raggedright\scriptsize
*Only starred (*) tests (3/21: \#7, \#8, and \#14) survive family-wise Benjamini--Hochberg FDR control at $q_{\text{BH}} < 0.05$ across this post-hoc assembled $m = 21$ family; any out-of-family auxiliary diagnostic reported with raw $p$ and no $q_{\text{BH}}$ in Sections~\ref{sec:en-4}--\ref{sec:en-6} is exploratory and uncorrected.}
\end{table}

\clearpage
\bibliographystyle{ACM-Reference-Format}
\bibliography{references}

\end{document}